\documentclass[PAPER, atlasdraft=false, texlive=2025, UKenglish, cernpreprint, texmf, orcidlogo]{atlasdoc}
\usepackage[subcaption]{atlaspackage}
\usepackage{atlasbiblatex}

\usepackage{rotating}
\usepackage{longtable}
\usepackage{graphicx}
\usepackage{comment}
\usepackage{float}

\usepackage{atlasphysics}
\graphicspath{{logos/}{figures/}}

\AtlasTitle{Differential cross-section measurements of the low mass Drell--Yan process in $pp$ collisions at $\sqrt{s} = 13$ TeV using the ATLAS detector at the LHC}
\AtlasAbstract{%
The process $pp \rightarrow Z/\gamma^{*} \rightarrow \mu^+\mu^-$ is measured for events with muon pseudorapidity $|\eta^{\mu}|<2.4$ and transverse momentum $p_{\mathrm{T}}^{\mu}>4.5$ GeV in proton--proton collisions at $\sqrt{s}=13$ TeV using the ATLAS detector at the LHC and an integrated luminosity of $1.29$ fb$^{-1}$ collected in 2015.
The results are reported for dimuon rapidity $|y|<2.4$ and invariant mass ranges $7.3<m<8.7$ GeV and $12<m<56$ GeV in terms of single-differential cross sections, $d\sigma/dm$, and double differential cross sections in mass and rapidity, $d^{2}\sigma/(dm\,d|y|)$, and in mass and transverse momentum, $d^{2}\sigma/(dm\,dp_{\mathrm{T}})$.
The measurements are compared with state-of-the-art perturbative predictions including resummation and using recent parton distribution functions. The sensitivity of these data to proton parton density is investigated in a next-to-next-to-leading-order QCD analysis.
}

\author{The ATLAS Collaboration}

\AtlasRefCode{STDM-2019-05}

\AtlasJournal{\EPJC}
\PreprintIdNumber{CERN-EP-2026-313}

\hypersetup{pdftitle={ATLAS document},pdfauthor={The ATLAS Collaboration}}

\begin{document}

\maketitle

\tableofcontents

%
%


%
\section{Introduction}

The Drell--Yan (DY) process of dilepton production in hadronic interactions~\cite{Drell:1970wh} can be studied with high accuracy because of the purely leptonic final state. It is  very well known theoretically and calculations are available at $O(\alphas^2)$ (next-to-next-to-leading-order, NNLO)~\cite{Catani:2007vq,Catani:2009sm,Catani:2012qa,} and at $O(\alphas^3)$ (N$^3$LO)~\cite{Duhr:2020sdp,Duhr:2021vwj,Baglio:2022wzu,Camarda:2021ict,Chen:2022cgv,Neumann:2022lft,Campbell:2023lcy}.
Due to high theoretical and experimental accuracy, the DY process has been exploited for the measurement of  Standard Model parameters such as the strong coupling constant $\alphas$~\cite{STDM-2023-01} and the weak mixing angle $\sin^2{\theta_W}$~\cite{CMS-SMP-22-010,LHCb:2024ygc}. The measurement of the dilepton transverse momentum ($p_{\text{T}}$) distribution also plays a key role in the determination of the $W$-boson mass~\cite{STDM-2019-24,CMS-SMP-23-002}, since it makes it possible to verify and tune the modelling of the $W$-boson transverse momentum based on that of the $Z$-boson results.
Measurements of the DY process contribute to the determination of parton distribution functions (PDFs) as they probe combinations of partons and energy scales that are complementary to those probed by deep inelastic lepton--hadron scattering (DIS) experiments.

DY production cross sections have been measured in proton-proton ($pp$) collisions at the LHC at centre-of-mass energies from $\sqrt{s}=5.02$ to 13.6~TeV, covering different ranges of the dilepton mass $m$.
ATLAS measured $Z/\gamma^*$ production around the $Z$ pole~\cite{STDM-2012-20,STDM-2014-12,STDM-2016-04},
at high mass~\cite{STDM-2012-10,STDM-2014-06} and at low mass ($12<m<66$~\GeV)~\cite{STDM-2011-41} at $\sqrt{s}=7$ and 8~TeV, and measured inclusive $W$ and $Z$ cross sections at $\sqrt{s}=2.76$, 5.02, 13 and 13.6~TeV~\cite{STDM-2018-06,STDM-2015-03,STDM-2023-16}, followed by high-mass measurements at 13~TeV~\cite{STDM-2018-41}. CMS measured the DY spectrum from $m=15$~\GeV\ upwards at $\sqrt{s}=7$, 8 and 13~TeV~\cite{CMS-SMP-13-003,CMS-SMP-14-003,CMS-SMP-17-001}, and inclusive $W$ and $Z$ cross sections at 5.02, 7, 13 and 13.6~TeV~\cite{CMS-EWK-10-010,CMS-SMP-20-004,CMS-SMP-22-017}, and LHCb measured forward $Z$ production at $\sqrt{s}=7$, 8 and 13~TeV~\cite{LHCb:2012vzf,LHCb:2012cwa,LHCb:2015okr,LHCb:2015cxm,LHCb:2015mad,LHCb:2016fbk}.
The $p_{\text{T}}$ distributions in $pp$ collisions at the LHC were measured in
the $Z$ pole mass region by the ATLAS~\cite{STDM-2018-14,STDM-2018-05,STDM-2018-17},
CMS~\cite{CMS-SMP-17-010,CMS-SMP-20-003,CMS-SMP-13-013} and LHCb~\cite{LHCb:2021huf} collaborations.

Calculations of the $p_\text{T}$ distribution complement fixed-order with the resummation of logarithms of $p_\text{T}/m$ to all orders~\cite{Dokshitzer:1978yd,Parisi:1979se,Collins:1981va,Collins:1984kg}, together with a parameterisation of the non-perturbative intrinsic transverse momentum of the partons inside the protons~\cite{Landry:2002ix,Konychev:2005iy,Bertone:2019nxa,Bacchetta:2019sam}. The perturbative resummation is known up to next-to-next-to-next-to-next-to-leading-logarithmic (N$^4$LL) accuracy~\cite{Camarda:2023dqn,Neumann:2022lft,Billis:2024dqz}.
PDFs of partons with small fractions of the proton momentum, $x<10^{-4}$, are not very well measured yet. A better understanding of low-$x$ PDF dynamics would be essential for reliable predictions for Higgs boson production at future hadron colliders~\cite{Bonvini:2018iwt}.
Small values of $x\lesssim 10^{-4}$ were accessible in DIS measurements at the HERA $ep$ collider but only at small four-momentum transfer $Q$ values less than about 3~\GeV~\cite{0904.0929,Breitweg_2000}. When measurements at low $Q$ are included in a NNLO PDF fit, a tension with other DIS data was observed~\cite{Abramowicz:2015mha}, showing that standard NNLO fixed-order theory did not describe the HERA data down to the lowest accessible $x$ and $Q$. The reason for this tension is at the moment unclear; several explanations have been proposed: missing higher-order terms, the onset of low-$x$ resummation~\cite{Ball:2017otu,Abdolmaleki:2018jln}, or gluon recombination at high densities~\cite{Abt:2016vjh,Motyka:2017xgk}. DY measurements at the LHC explore a similar $x$ range but at larger $Q$ and could thus shed light on this puzzle.

This article presents the first measurement of DY cross sections extending to masses below $15$~\GeV in $pp$ collisions at $\sqrt{s}=13$~\TeV. It is based on data collected in 2015 with dedicated dimuon triggers. Cross sections are reported for the low dimuon mass range $12<m<56$~\GeV and in the dimuon rapidity range $|y|<2.4$, including the measurement of the dimuon $p_{\text{T}}$  distribution. An extended measurement is also provided for $7.3<m<8.7$~\GeV but only for dimuon $p_{\text{T}}>10$~\GeV. Assuming leading-order kinematics, this measurement probes partons with fractions of the proton momentum as low as $x = 10^{-4}$ at a scale $Q=m=13$~\GeV. The experimental measurements are unfolded to ``Born-level'' leptons, i.e. after correcting for
final-state photon emission, using QED final-state radiation calculations (FSR)~\cite{Golonka:2005pn} and reported as differential cross sections as a function of $m$, and as double differential cross sections in ($m, |y|$) and in  ($m, p_{\text{T}}$).

The experimental apparatus is described in Section~\ref{sec:detector}, data and simulation samples are introduced in Section~\ref{sec:MC}. The methods used to measure the differential cross sections are reported in Section~\ref{sec:analysis}. Theoretical calculations used in comparisons with data are described in Section~\ref{sec:theory} and the results are presented and compared with state-of-the-art theory in Section~\ref{sec:results}. Studies showing the impact of these data on PDF fits are presented in Section~\ref{sec:pdf}.


%
%
%


%
\section{ATLAS detector}
\label{sec:detector}

The ATLAS experiment~\cite{PERF-2007-01,ATLAS-TDR-19,PIX-2018-001} at the LHC is a multipurpose particle detector with a forward–backward symmetric cylindrical geometry and a near 4$\pi$ coverage in solid angle.\footnote{ATLAS uses a right-handed coordinate system with its origin at the nominal interaction point (IP) in the centre of the detector and the $z$-axis along the beam pipe. The $x$-axis points from the IP to the centre of the LHC ring, and the $y$-axis points upwards.
Polar coordinates ($r, \phi$) are used in the transverse plane, $\phi$ being the azimuthal angle around the $z$-axis. The pseudorapidity is defined in terms of the polar angle $\theta$ as $\eta=-\ln\tan(\theta/2)$ and is equal to the rapidity $y=\dfrac{1}{2}\ln\left(\dfrac{E+p_{z}}{E-p_{z}}\right)$ in the relativistic limit. Angular distance is measured in units of $\Delta R \equiv\sqrt{(\Delta y)^{2}+(\Delta\phi)^{2}}$} It consists of an inner tracking detector (ID) surrounded by a thin superconducting solenoid providing a 2T axial magnetic field, electromagnetic and hadronic calorimeters, and a muon spectrometer (MS). The ID covers the pseudorapidity range $|\eta| <$ 2.5. It consists of silicon pixel, silicon microstrip, and transition radiation tracking detectors. Lead/liquid-argon (LAr) sampling calorimeters provide electromagnetic (EM) energy measurements with high granularity. A steel/scintillator-tile sampling hadron calorimeter covers the central pseudorapidity range ($|\eta| <$ 1.7). The endcap and forward regions are instrumented with LAr calorimeters for EM and hadronic energy measurements up to $|\eta| <$ 4.9. The MS surrounds the calorimeters and is based on three concentrical layers of muon chambers and large air-core toroidal superconducting magnets. Monitored Drift Tubes (for $|\eta|<2.7$) and Cathode Strip Chambers (for the innermost layer at $2<|\eta|<2.7$) were used for the precise measurement of the muon trajectory in the bending plane. Resistive Plate Chambers (for $|\eta|<1.05$) and Thin-Gap Chambers (for $1.05<|\eta|<2.4$) were used for triggering and for the measurement of the muon track in the non-bending plane. A two-level trigger system was used to select events to be recorded~\cite{TRIG-2016-01,TRIG-2018-01}. The first-level trigger (L1) is implemented in hardware and uses a subset of the detector information to accept events  at a rate of 100~kHz. This is followed by a software-based high-level trigger (HLT) that reduces the accepted event rate to 1~kHz on average depending on the data-taking conditions. An extensive software suite~\cite{ATL-SOFT-PUB-2021-001} is used for real and simulated data reconstruction and analysis, for operation and in the trigger and data acquisition systems of the experiment.


%

%
%
%


\section{Data and simulation event samples}
\label{sec:MC}
\subsection{Data and online selection}
Because of the high rate of DY and background events, the analysis uses a special dataset collected at low instantaneous luminosity.
The data sample used in this analysis corresponds to an integrated luminosity of $1.293 \pm 0.015 $ \ifb collected at \sqs=13~\TeV in 2015~\cite{DAPR-2021-01}. Four dedicated triggers are used. The first two require two muons with transverse momentum exceeding a threshold of $p_{\mathrm{T},{\mathrm{min}}}^{\mu}=6$~\GeV at the L1 trigger and at the HLT\@. Further HLT requirements, namely that the two muon tracks are compatible with a common vertex (two-track vertex fit with $\chi^2_{\mathrm{vtx}}<20$) and that at least one of the two muons passes the {\texttt{iloose}} track-based isolation requirement~\cite{TRIG-2016-01}, are applied. These two triggers require a dimuon invariant mass in the range of $11 < m < 24$~\GeV and $24 \le m < 60$~\GeV, respectively. The third and fourth triggers are similar but with $p_{\mathrm{T},{\mathrm{min}}}^{\mu}$ lowered to $4$~\GeV, and cover the mass ranges $7 < m < 9$~\GeV and $11 < m < 60$~\GeV, respectively. Because of rate limitations, the four triggers could not be active at high instantaneous luminosity, but they were activated when the instantaneous luminosity was below $3\times 10^{33}$~cm$^{-2}$s$^{-1}$. They were therefore mostly active in the luminosity ramp-up phase at the beginning of the data-taking period or at the end of long LHC fills. In addition,
the two triggers with lower $p_{\mathrm{T},{\mathrm{min}}}^{\mu}$ were prescaled to record one in every four events, collecting an effective luminosity of $0.316\pm 0.004$ \ifb. A summary of the four triggers is given in Table~\ref{tab:chains}. The prescale factor was constant over the data-taking period.
\begin{table}[ht]
\centering
\caption{The muon transverse momentum threshold, the dimuon invariant mass range and the prescale factor for each of the four triggers used in this analysis.}
\begin{tabular}{ccc} \hline
$p_{\mathrm{T},\mathrm{min}}^{\mu}$ &  $m$ range & prescale \\
(\GeV) & (\GeV) & \\ \hline
6 & 11 -- 24 & 1 \\
6 & 24 -- 60 & 1 \\
4 & 7 -- 9 & 4 \\
4 & 11 -- 60 & 4 \\ \hline
\end{tabular}
\label{tab:chains}
\end{table}

\subsection{Monte Carlo simulation samples}
Monte Carlo (MC) samples are used to model the properties of signals and background processes and to calculate acceptance and efficiency corrections for the extraction of cross sections.
The Drell--Yan $\mu^+\mu^-$ samples were generated with \POWHEG~\cite{Nason:2004rx,Frixione:2007vw,Alioli:2010xd,Alioli:2008gx} using $O(\alphas)$ (next-to-leading-order, NLO) matrix elements interfaced with \PYTHIA[8.1]~\cite{Sjostrand:2007gs} for the parton showering (PS) and the underlying event modelling and with \PHOTOSpp for QED FSR~\cite{Golonka:2005pn}. The samples were generated with the CT10 PDFs~\cite{Lai:2010vv} and the AZNLO CTEQ6L1 tune for \POWPY~\cite{STDM-2012-23}. Mass dependent $k$-factors are applied to simulated samples to correct the cross section to approximate NNLO QCD accuracy using {\texttt{VRAP 0.9}}~\cite{Anastasiou:2003ds} and for NLO electroweak (EW) and virtual EW corrections~\cite{Bondarenko:2013nu} in addition to the final state photon radiation that is already included. Since the \POWPY simulation does not reproduce the observed dimuon $p_{\text{T}}$ spectrum, the simulation is reweighted to match the data as a function of $p_{\text{T}}$, using a smooth function fitted to the signal data/MC ratio obtained after extracting the DY signal as described in Sec.~\ref{subsec:SignalExtraction}. This procedure improves the MC estimates of acceptances of the fiducial cuts and of bin migrations due to the experimental resolution, and thereby improves the related unfolding uncertainties.

An alternative Drell--Yan sample was generated with \SHERPA[2.2.1]~\cite{Bothmann:2019yzt} using NLO matrix elements for final states with up to two extra partons, and LO matrix elements beyond (up to four partons), matched with the \SHERPA parton shower~\cite{Schumann:2007mg} using the \MEPSatNLO prescription~\cite{Hoeche:2011fd,Hoeche:2012yf,Catani:2001cc,Hoeche:2009rj}. The \NNPDF[3.0nnlo] set of PDFs~\cite{Ball:2014uwa} was used.  The mass dependence is corrected to NNLO QCD plus NLO EW accuracy as in the aforementioned \POWPY sample.

Backgrounds originating from $W$ boson production,
from DY  $\tau^+\tau^-$ production
and from diboson ($WW$, $WZ$ and $ZZ$) production were also generated with \POWPY.
The $t\bar{t}$ sample was generated at NLO using the \POWHEGBOX[v2] generator~\cite{Frixione:2007nw} and \PYTHIA[8.1]~\cite{Sjostrand:2007gs} (A14 tune~\cite{ATL-PHYS-PUB-2014-021}).

Exclusive dilepton production through $\gamma\gamma\rightarrow\ell^{+}\ell^{-}$ were simulated using \HERWIGpp[2.5.1]~\cite{Bahr:2008pv}. Single-dissociative dilepton production samples were simulated using {\textsc{Lpair~v4.0}}~\cite{Vermaseren:1982cz,Baranov:1991yq}.
For the double dissociative processes, \PYTHIA[8.212]~\cite{Sjostrand:2014zea} was used with the NNPDF2.3QED~\cite{Ball:2013hta} photon PDFs.
Additional interactions due to the finite size of the proton~\cite{Dyndal:2014yea} were neglected in exclusive and single-dissociative processes, while for double dissociative events they were taken into account by the multi-parton interactions model implemented in \PYTHIA[8]~\cite{Corke:2009pm}.

MC samples of $b\bar{b}$, $c\bar{c}$, $J/\psi$ and $\Upsilon$(nS) production, with $n=1,2,3$, were simulated using \PYTHIA[8.1]~\cite{Sjostrand:2007gs} (A14 tune~\cite{ATL-PHYS-PUB-2014-021}) interfaced to \EVTGEN~\cite{Lange:2001uf} for the simulation of $b$-hadron decays and with \PHOTOSpp[3.52]~\cite{Davidson:2010ew} for photon radiation in $\Upsilon$ decays. The samples were filtered at generator level to select events with at least two muons. The normalisation of these samples is obtained from data: for $c\bar{c}$ and $b\bar{b}$ samples it is derived from the signal-extraction method explained in Sec.~\ref{subsec:signalExtraction}. The normalisation for the $\Upsilon$(nS) samples is obtained from a fit to the dimuon invariant mass distribution in data, in  the range $9<m<12$~\GeV. The $J/\psi$ sample is only used for trigger efficiency studies.

The MC samples were processed through the full ATLAS detector simulation~\cite{SOFT-2010-01} based on \GEANT~\cite{GEANT4:2002zbu} for the detector response to final-state particles, and then reconstructed using the same
algorithms as the data. To account for pile-up, multiple overlaid
inelastic $pp$ collisions were simulated with \PYTHIA{8.185}~\cite{Sjostrand:2007gs} using the A2 tune~\cite{ATL-PHYS-PUB-2012-003}
and the MSTW2008LO PDF set~\cite{Martin:2009iq}. The distribution of the average number of interactions per bunch crossing, $\langle\mu\rangle$, in the simulations is weighted to reflect the one in data. The value of $\langle\mu\rangle$ in the data sample is approximately 13.

\subsection{Objects reconstruction and corrections}
\label{sub:corrections}
Charged particles trajectories for $p_{\text{T}}>0.4$~\GeV and $|\eta|<2.5$ are reconstructed using information from the ID\@. The primary vertex is selected as the vertex obtained from of at least two tracks compatible with the beamline that has the highest scalar $p_{\text{T}}$ sum over all the associated tracks~\cite{ATL-PHYS-PUB-2015-026}.

The muon reconstruction is performed independently in the ID and in the MS, and a muon candidate is formed from the combination of a muon spectrometer track with an ID track. The muon parameters are reconstructed from a combined fit to ID and MS hits. The muon candidates are required to satisfy the \texttt{medium} identification criteria~\cite{MUON-2022-01}.

The muon transverse impact parameter $d_0$, defined as the distance of closest approach (DCA) in the transverse plane between the muon and the beamline, and the muon longitudinal impact parameter $z_0$, defined as the $z$ coordinate of the muon track at DCA, as well as the corresponding uncertainties $\sigma_{d_{0}}$ and $\sigma_{z_{0}}$, are obtained from a track fit using ID information only. The dimuon longitudinal impact parameter difference and its uncertainty are evaluated as $\Delta z_{0} = z_{0}(\mu_1)-z_{0}(\mu_2)$ and
$\sigma_{\Delta z_{0}}=\sqrt{\sigma_{z_{0}}^2(\mu_{1})+\sigma_{z_{0}}^2(\mu_{2})}$, respectively.

The reconstructed objects in the MC samples are further corrected to reproduce the detector performance observed in the data:
\begin{itemize}
\item The muon trigger efficiency is measured with the ``tag-and-probe'' method~\cite{TRIG-2018-01}. Two data control samples, collected  simultaneously to the Drell--Yan data, are used to measure the trigger efficiency: a $Z\rightarrow \mu^+\mu^-$ sample collected with a single-muon trigger requiring $p_{\text{T}}^{\mu}>20$~\GeV and a $\jpsi \rightarrow \mu^+\mu^-$ sample collected with two triggers requiring $p_{\text{T}}^{\mu}>4$ and $>6$~\GeV, respectively, and requring that the triggering muon, once combined with a nearby ID track, corresponds to a dimuon invariant mass compatible with a \jpsi. About one million $Z$ and 163,000 \jpsi events are used to measure trigger efficiencies and produce an $\eta-p_{\text{T}}$  map of efficiency scale factors used to correct the MC samples.
\item The muon reconstruction, identification and isolation efficiencies are also estimated with the ``tag-and-probe'' method~\cite{PERF-2015-10}. The muon momentum scale and resolution are corrected in simulation to reproduce the data~\cite{MUON-2018-03}.
\item An additional  $\pt^{\mu}$-dependent isolation efficiency correction is applied to DY samples generated with \SHERPA{2.2.1}, since muon isolation depends significantly on the parton shower and hadronisation model used. This correction is obtained as the isolation efficiency ratio of \POWPY over \SHERPA{2.2.1}, to adjust their isolation efficiency to match that of \POWPY.
\item A dedicated study is performed to assess the resolution on the muon impact parameters $d_0$ and $z_0$ using the $Z\rightarrow \mu^+\mu^-$ control sample described above and a $\Upsilon (nS) \rightarrow \mu^+\mu^-$ control sample selected by requiring two muons with $9<m<12$~GeV, recorded simultaneously to the Drell--Yan data. The simulation is corrected by applying a Gaussian smearing on $d_0$ and $z_0$ as a function of $\eta^{\mu}$ and $\pt^{\mu}$, to reproduce the distribution of the $d_0$ and $\Delta z_0$ significances ${d_0/\sigma_{d_0}}$ and $\Delta z_0/\sigma_{\Delta z_0}$, observed in data. The $\Upsilon$ sample is used to derive the corrections in the range $4.5<\pt^{\mu}<15$~GeV and the $Z$ sample for $\pt^{\mu}>15$~GeV. After this correction the standard deviation of the distribution of the $d_0$ and $\Delta z_0$ significances in simulation agrees with data within 2\% in the full $\pt^{\mu}$ range. A further reweighting is applied to the signal MC for tracks with $d_0$ significance larger than 2.5 to improve the data/MC agreement in the tails.

\end{itemize}
%


%

%
%
%

\section{Experimental procedure}
\label{sec:analysis}

\subsection{Event selection}
Events are selected by requiring at least two reconstructed muons with $p_{\mathrm{T}}^{\mu}>4.5$~\GeV and $|\eta^{\mu}|<2.4$, with the additional requirement to contain at least one reconstructed primary vertex.

Events are required to satisfy at least one of the dimuon triggers reported in Table~\ref{tab:chains}. Each selected muon must be matched to a corresponding trigger candidate and satisfy an offline $p_{\mathrm{T}}$ requirement $0.5$~GeV above the corresponding trigger threshold, placing the selection on the trigger-efficiency plateau.

The calorimeter-based isolation $\Sigma E_{\text{T}}^{0.2}$ is defined as the sum of the transverse energy of calorimeter energy clusters in a cone of radius $R=0.2$ in $\eta-\phi$ around the muon candidate, after subtracting the contribution
from the energy deposit of the muon itself and correcting for pileup and underlying-event contributions using the ambient energy density~\cite{Cacciari:2008gn,Cacciari:2009dp}. The track-based isolation $\Sigma p_{\text{T}}^{0.3}$ is defined as the scalar sum of transverse momenta of tracks originating from the primary vertex in a cone of radius $R=0.3$ around the muon, excluding the muon track itself. Isolated muons are selected as those with both isolation variables less than 6\% of the muon transverse momentum: $\Sigma E_{\text{T}}^{0.2}/p_{\text{T}}<0.06$ and $\Sigma p_{\text{T}}^{0.3}/p_{\text{T}}<0.06$. Events are classified as isolated--isolated ($ii$), isolated--nonisolated ($in$) or nonisolated--nonisolated ($nn$) if both, one or none of the two highest-$p_{\text{T}}$ muons are isolated.

The variable $\chi^2_{\mathrm{prompt}}$ is used to assess whether the muon pair is compatible with a common vertex located on the beamline, it is defined from the impact parameters of the two muons and their uncertainties as
\begin{equation*}
\chi^{2}_{\mathrm{prompt}} = \left(\dfrac{d_{0}(\mu_{1})}{\sigma_{d_{0}}(\mu_{1})}\right)^{2} + \left(\dfrac{d_{0}(\mu_{2})}{\sigma_{d_{0}}(\mu_{2})}\right)^{2} + \left(\dfrac{\Delta z_{0}}{\sigma_{\Delta z_{0}}}\right)^{2}.
\end{equation*}
In practice, the $\chi^2$-probability with three degrees of freedom $P_{\mathrm{prompt}}=\textrm{Prob}(\chi^{2}_{\mathrm{prompt}}, \textrm{n.d.f.} = 3)$ is used to distinguish muon pairs originating from the interaction vertex (prompt pairs), which are expected to be uniformly distributed between zero and one, from pairs in which at least one muon originates from displaced decays (non-prompt), as in the case of $\tau$-leptons or heavy quark decays, which are expected to be peaked at zero.

The DY event selection requires that the two muons with highest $p_{\text{T}}$ have opposite-sign (OS) charge, an invariant mass in the ranges of $7.3 < m < 8.7$~\GeV or $12 < m < 56$~\GeV, and $P_{\mathrm{prompt}}>0.0018$.
Samples in which the two highest-$p_{\text{T}}$ muons have the same-sign (SS) charge are also retained for background estimates.

\subsection{Signal extraction and background estimate}
\label{subsec:SignalExtraction}
Events containing a SS pair are subtracted from events containing an OS pair, in data and simulated samples, to remove charge-symmetric background contributions, including muons originating from $\pi$ and $K$ decays or muons produced in hadronic showers.
The following backgrounds are considered after OS-SS subtraction:
\begin{itemize}
\item Backgrounds from $\tau^+\tau^-$ ($0.77\%$ of the OS-SS sample), $t\bar{t}$ ($0.29\%$), dibosons ($0.04\%$) and $\Upsilon(nS)$ ($0.9\%$), which can produce dimuon final states, are estimated by using simulated data and then subtracted.
\item  $W$-boson production contributes to the OS background (0.07\%) mostly through $W$+jets events with one muon from $W$ decay and one from heavy quarks decays. This background is estimated and subtracted using the $W$-boson MC;
\item The  $\gamma\gamma \rightarrow \mu\mu$ process ($1.5\%$) is treated as a background and subtracted using MC even though it results in the same final state as the DY signal. Its contribution is made available in HEPData for all the differential cross sections presented in Section~\ref{sec:results};
\begin{figure}[t]
\centering
\captionsetup[subfigure]{skip=0pt}

\begin{subfigure}[b]{0.32\columnwidth}
\centering
\includegraphics[width=\linewidth]{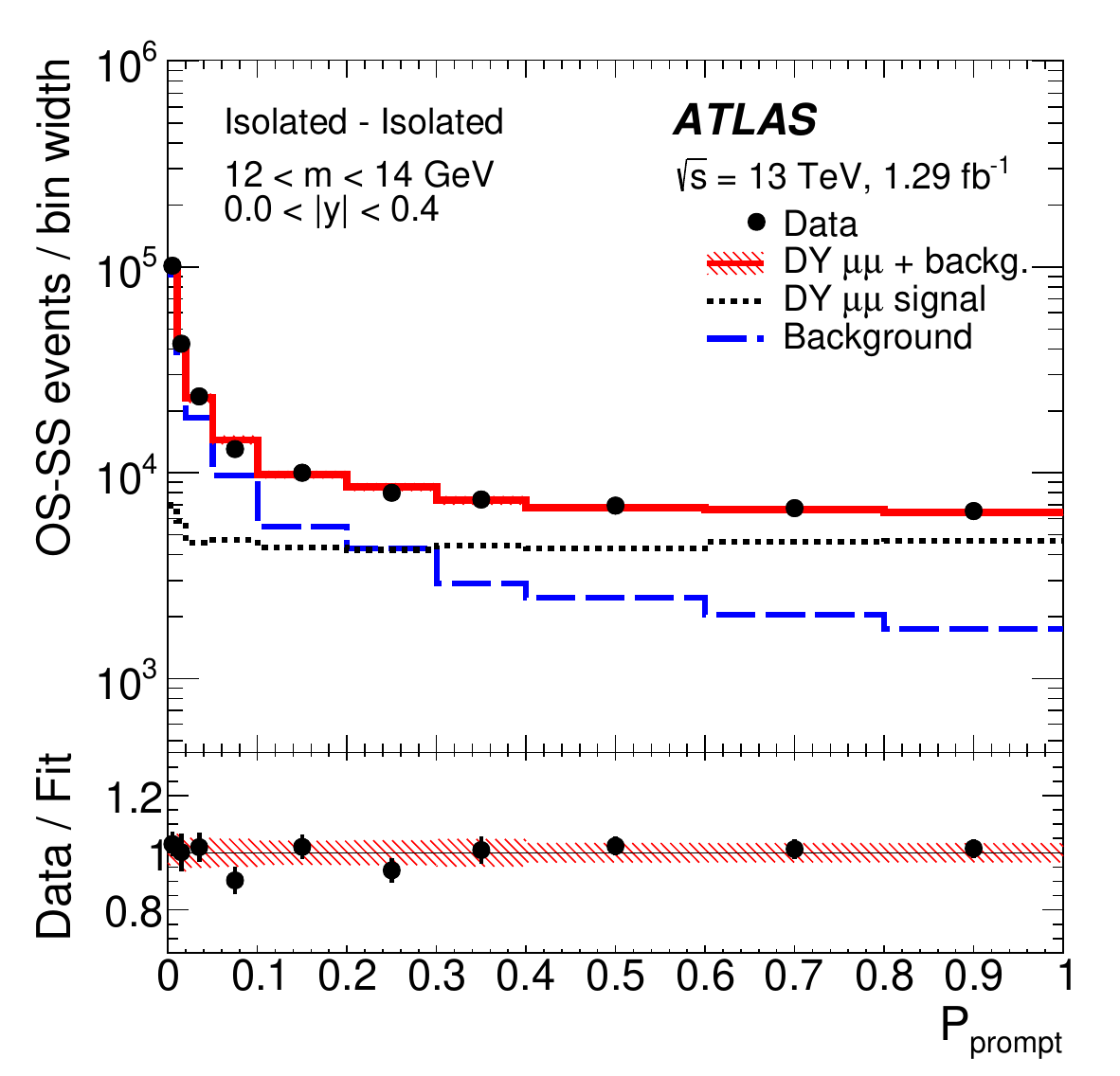}
\end{subfigure}
\hfill
\begin{subfigure}[b]{0.32\columnwidth}
\centering
\includegraphics[width=\linewidth]{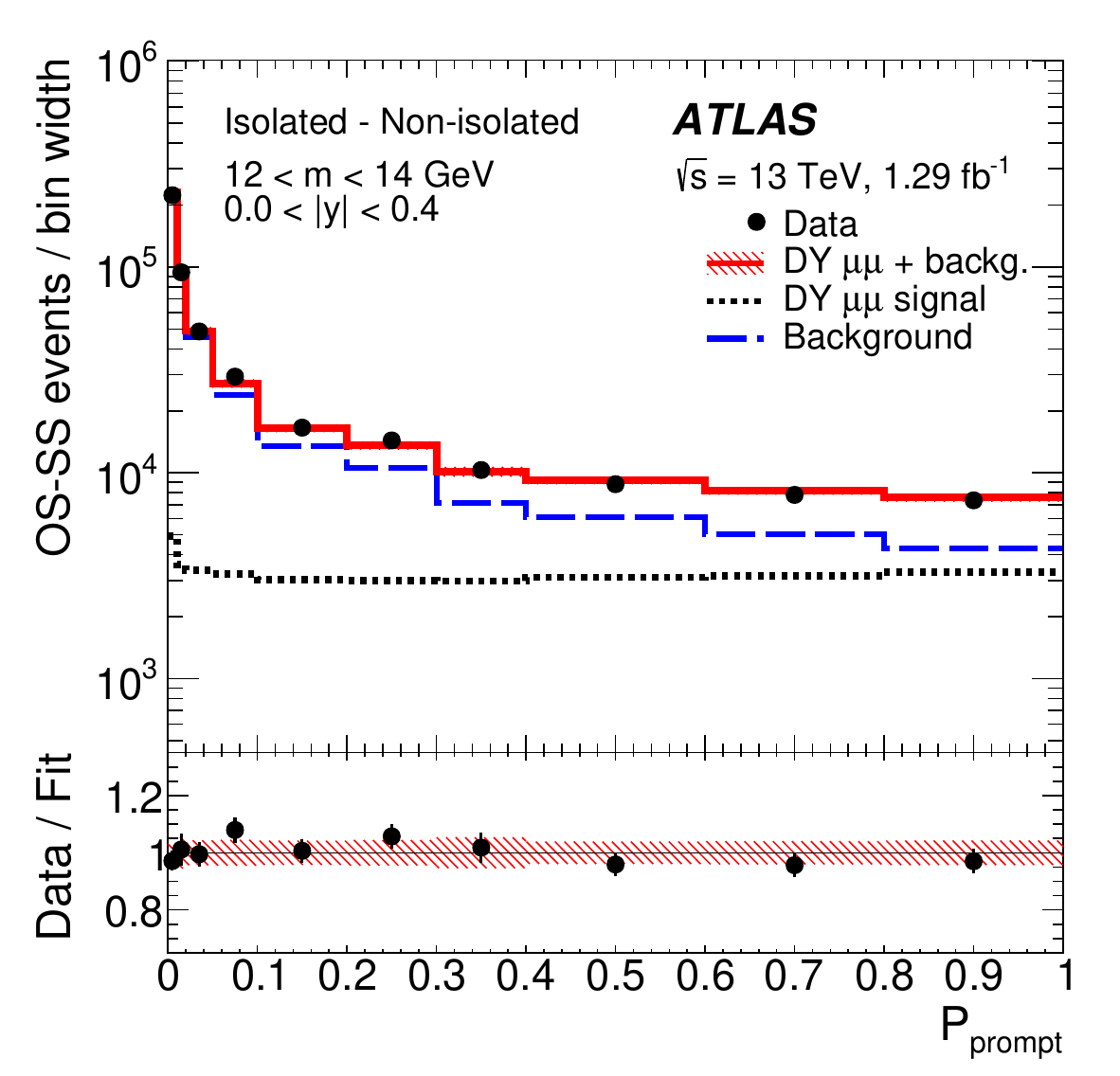}
\end{subfigure}
\hfill
\begin{subfigure}[b]{0.32\columnwidth}
\centering
\includegraphics[width=\linewidth]{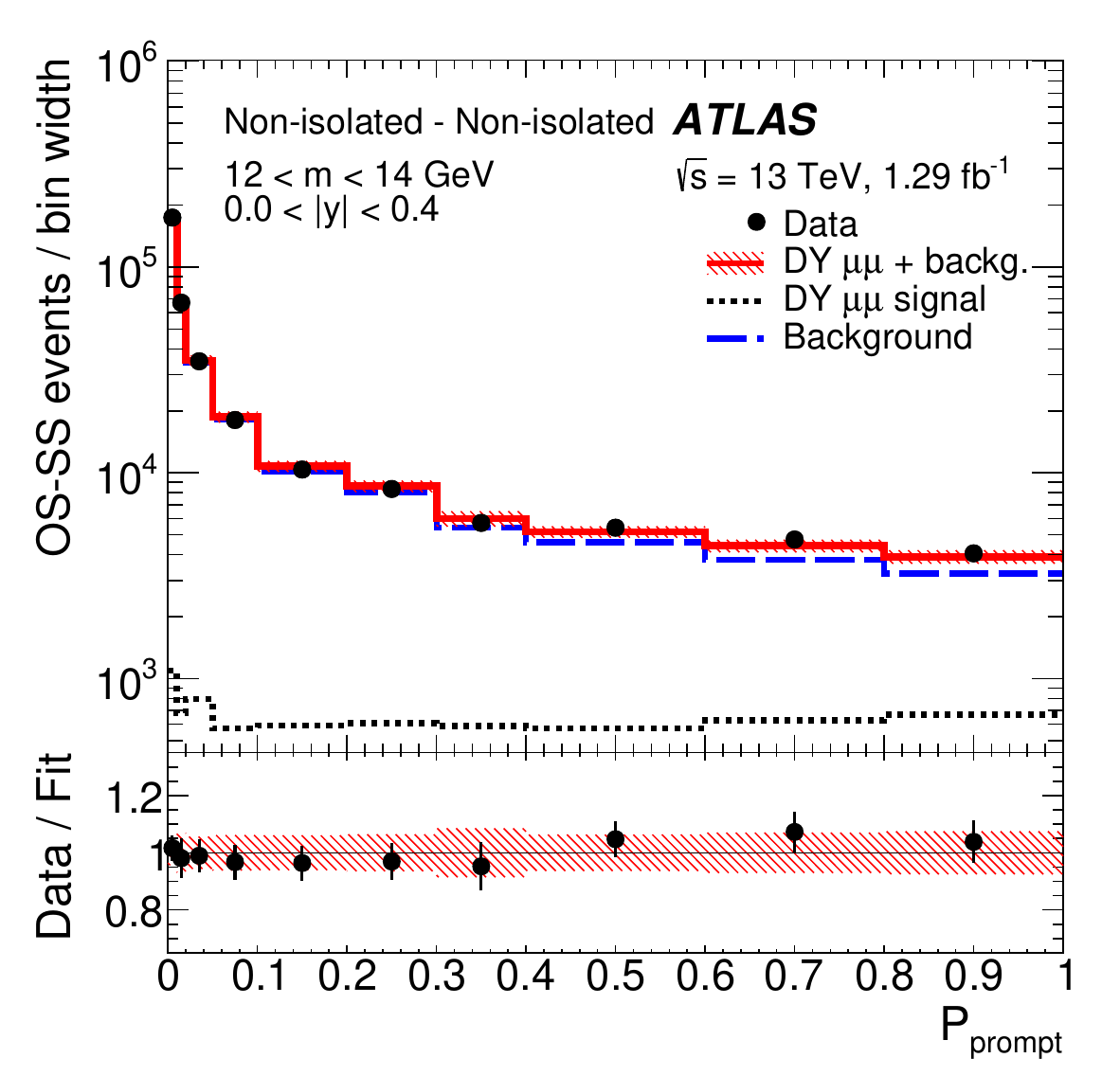}
\end{subfigure}

\medskip

\begin{subfigure}[b]{0.32\columnwidth}
\centering
\includegraphics[width=\linewidth]{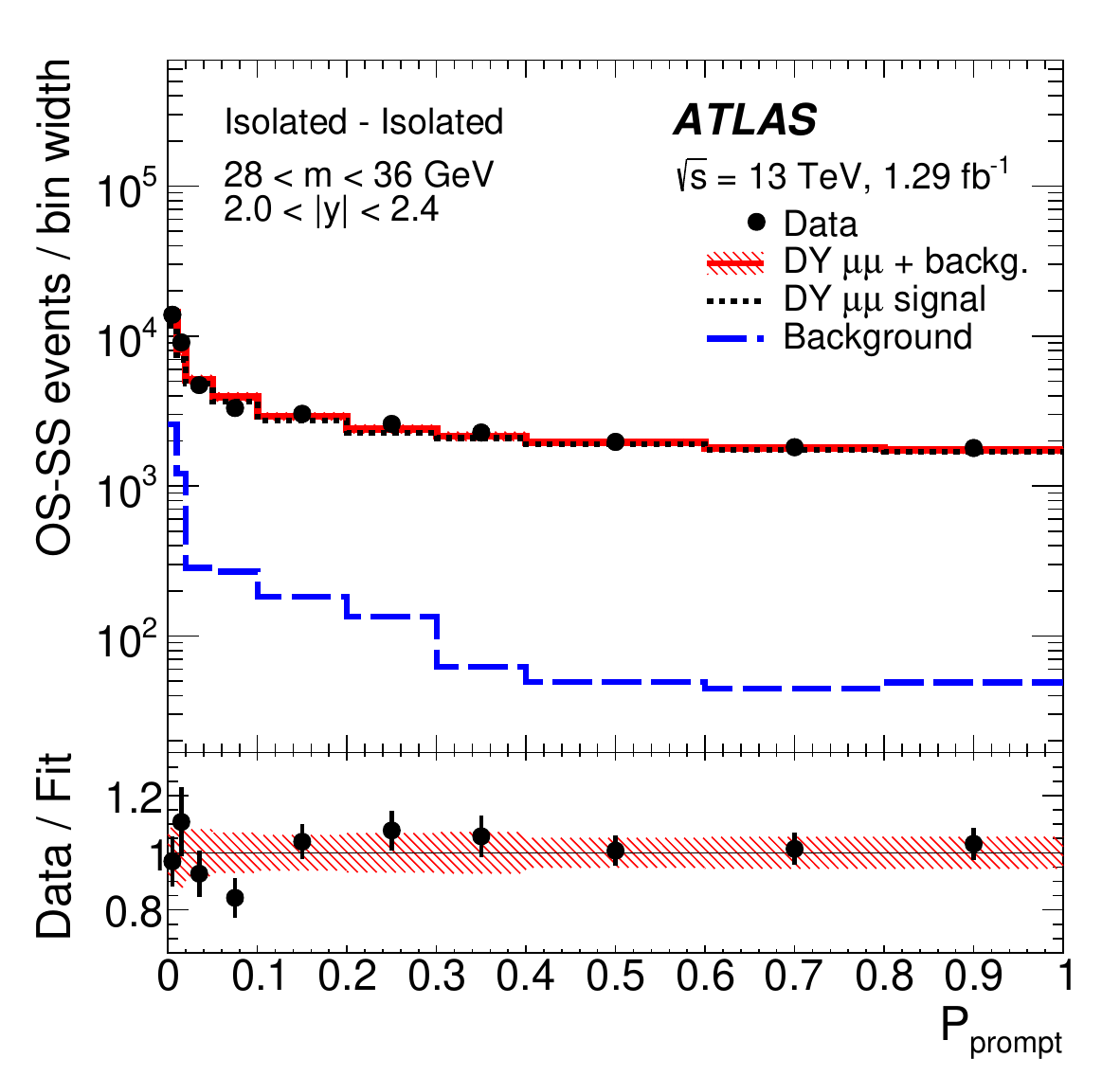}
\end{subfigure}
\hfill
\begin{subfigure}[b]{0.32\columnwidth}
\centering
\includegraphics[width=\linewidth]{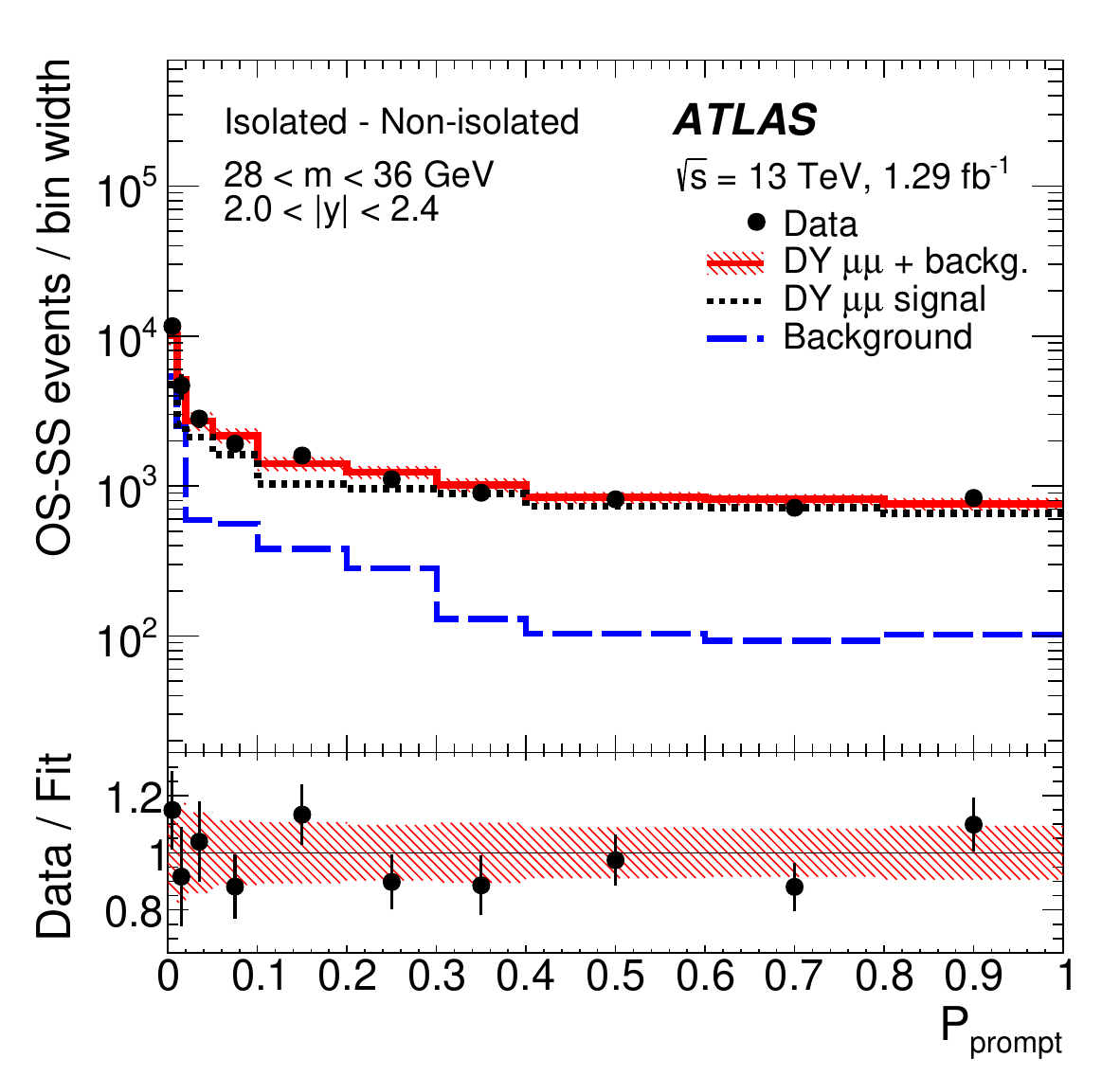}
\end{subfigure}
\hfill
\begin{subfigure}[b]{0.32\columnwidth}
\centering
\includegraphics[width=\linewidth]{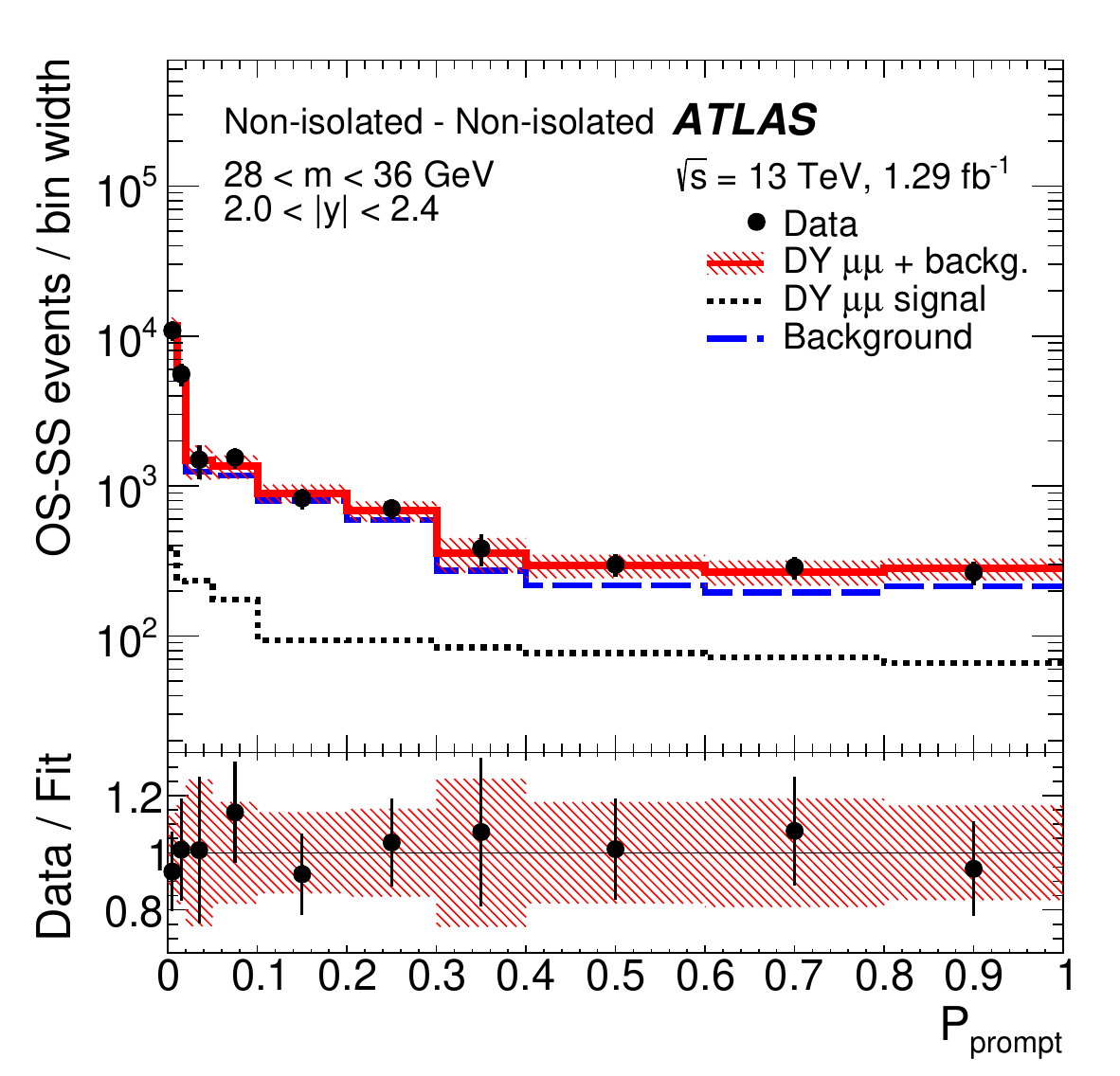}
\end{subfigure}
\caption{
Global fit to the $P_{\mathrm{prompt}}$ distribution after
OS-SS subtraction and after the MC-based subtraction of all
backgrounds except QCD-multijet events.
The results are shown for two $(m, y)$ bins: (a--c)
$12<m<14$~\GeV and $0.0<|y|<0.4$, and (d--f)
$28<m<36$~\GeV and $2.0<|y|<2.4$.
The fits are compared with data for (a, d) isolated--isolated,
(b, e) isolated--nonisolated, and (c, f) nonisolated--nonisolated
samples.
The solid line represents the fit result with the statistical uncertainty associated with the DY and background templates shown as a hatched band, the dotted line represents the DY component and the dashed line the QCD-multijet background. The distributions are shown for $P_{\mathrm{prompt}}>0.0018$.
}
\label{fig:superfitter_example}
\end{figure}
\item Non-fiducial DY events ($1.0\%$) originating at Born level at larger mass ($m>56$~\GeV) are also subtracted using simulated data normalised to the $Z$ peak measurement in the range of $66 < m < 116$~\GeV~\cite{STDM-2018-17};
\item The remaining background originates from the OS excess of QCD-multijet events ($26\%$), mainly from $b\bar{b}$ and $c\bar{c}$ production with subsequent decay into muons. This background is estimated directly from data as described below.
\end{itemize}

About $30\%$ the QCD-multijet background is removed by the $P_{\mathrm{prompt}}>0.0018$ cut described before, which has a signal efficiency of $99.4$\%.
The rest of the QCD-multijet background is estimated exploiting two discriminating variables: muon isolation and $P_{\mathrm{prompt}}$.
The method assumes that the background $P_{\mathrm{prompt}}$ shape is the same for $ii$,  $in$ and $nn$ pairs, a hypothesis validated using simulations. The distribution of $P_{\mathrm{prompt}}$, after the subtraction of SS pairs and the other backgrounds listed above, can be therefore decomposed, for each bin in $(m,y)$ or $(m,\pt)$, as:
\begin{equation}
\begin{split}
N_{ii}^j &= k \cdot \epsilon_i^2 \cdot DY^{j} + b_{ii}\cdot B_{nn}^{j} \\
N_{in}^j &= k \cdot 2\,\epsilon_i\,(1\!-\!\epsilon_i) \cdot DY^{j} + b_{in}\cdot B_{nn}^{j} \\
N_{nn}^j &= k \cdot (1\!-\!\epsilon_i)^2 \cdot DY^{j} + B_{nn}^{j} ,
\end{split}
\label{eq:DYstrenght}
\end{equation}
where $N_{ii}^j$, $N_{in}^j$ and $N_{nn}^j$ are the number of $ii$,  $in$ and $nn$ events in the bin $j$ in $P_{\mathrm{prompt}}$, $DY^{j}$ is the number of DY events expected from simulation, $k$ is the DY signal strength, $\epsilon_i$ is the isolation efficiency for DY events, $B_{nn}^j$ is the number of background events from $nn$ pairs in bin $j$, and $b_{ii}$ and $b_{in}$ normalise the $ii$ and $in$ background contributions.
The isolation efficiency $\epsilon_i$ is modelled as $\epsilon_i = \epsilon_i^{\mathrm{MC}} \cdot s_i(\{\theta\})$, where $\epsilon_i^{\mathrm{MC}}$ is the isolation efficiency taken from simulation, and $s_i(\{\theta\})$ is the average isolation scale factor for the considered $(m,y)$ or $(m,\pt)$ bin. The isolation scale factor $s_i(\{\theta\})$ depends linearly on a set of nine global parameters $\{\theta\}$ representing the muon isolation scale factor in bins of $p_{\text{T}}^{\mu}$ and $\eta^{\mu}$. The correlation of isolation among the two muons is negligible.

A global fit, involving all the $(m,y)$ bins is performed to simultaneously extract the free parameters of the fit: $\{k\}, \{b_{ii}\}, \{b_{in}\}$ (one for each of the 48 $(m,y)$ bins), $\{B^{j}_{nn}\}$ (10 for each of the 48 $(m,y)$ bins), and $\{\theta\}$ (one for each of the 9 $(\eta^{\mu}, p_{\text{T}}^{\mu})$ bins). The fit yields reasonable agreement between data and expectations, with a $\chi^2$ of $828$ with $807$ degrees of freedom. As an example, the fit results in two particular $(m,y)$ bins are shown in Figure~\ref{fig:superfitter_example}.
The number of signal events in each bin is estimated as the simulation expectation scaled by $k$: $N^{\mathrm{sig}} = k \cdot \sum_j DY^j$.
\label{subsec:signalExtraction}

A similar fit is performed in $(m,p_{\text{T}})$ bins, with the isolation parameters $\{\theta\}$ fixed to the result obtained from the global $(m,y)$ fit. The isolated--nonisolated distribution, which is needed only to constrain the isolation parameters, is not used in the $(m,p_{\text{T}})$ fit.

Figure~\ref{fig:dataMC} shows a comparison of the data to the sum of MC signal and all backgrounds for several observables. The data and simulation agree to 5--10\% over most of the phase space. The data yields in the various mass bins are reported in Table \ref{tab:event_counts}, for OS and OS-SS pairs. Also shown are the yields after the subtraction of the non-QCD-multijet backgrounds and after full background subtraction.
\begin{figure}[H]
\centering
\captionsetup[subfigure]{skip=0pt}

\begin{subfigure}[b]{0.45\columnwidth}
\centering
\includegraphics[width=\linewidth]{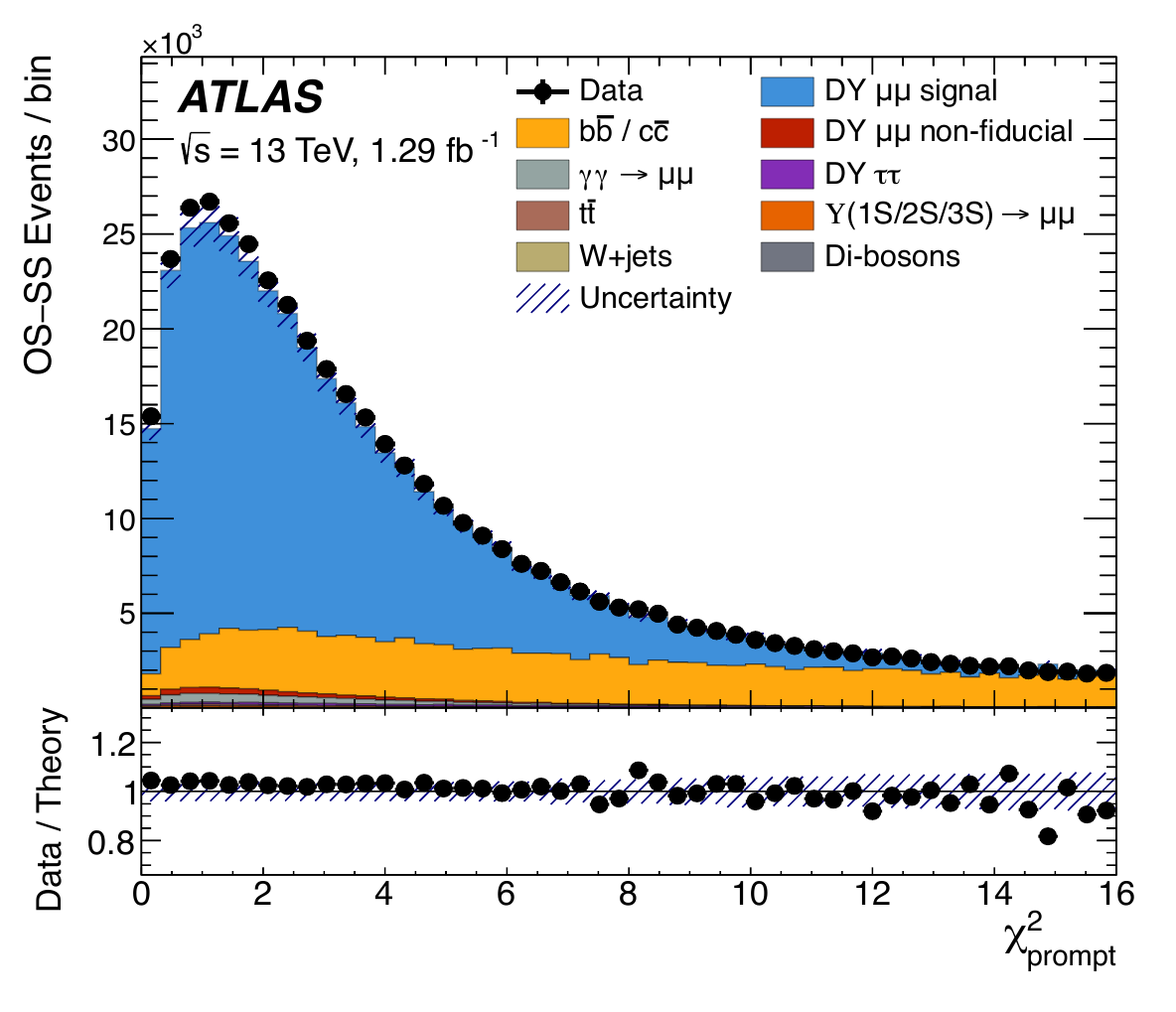}
\end{subfigure}
\hfill
\begin{subfigure}[b]{0.45\columnwidth}
\centering
\includegraphics[width=\linewidth]{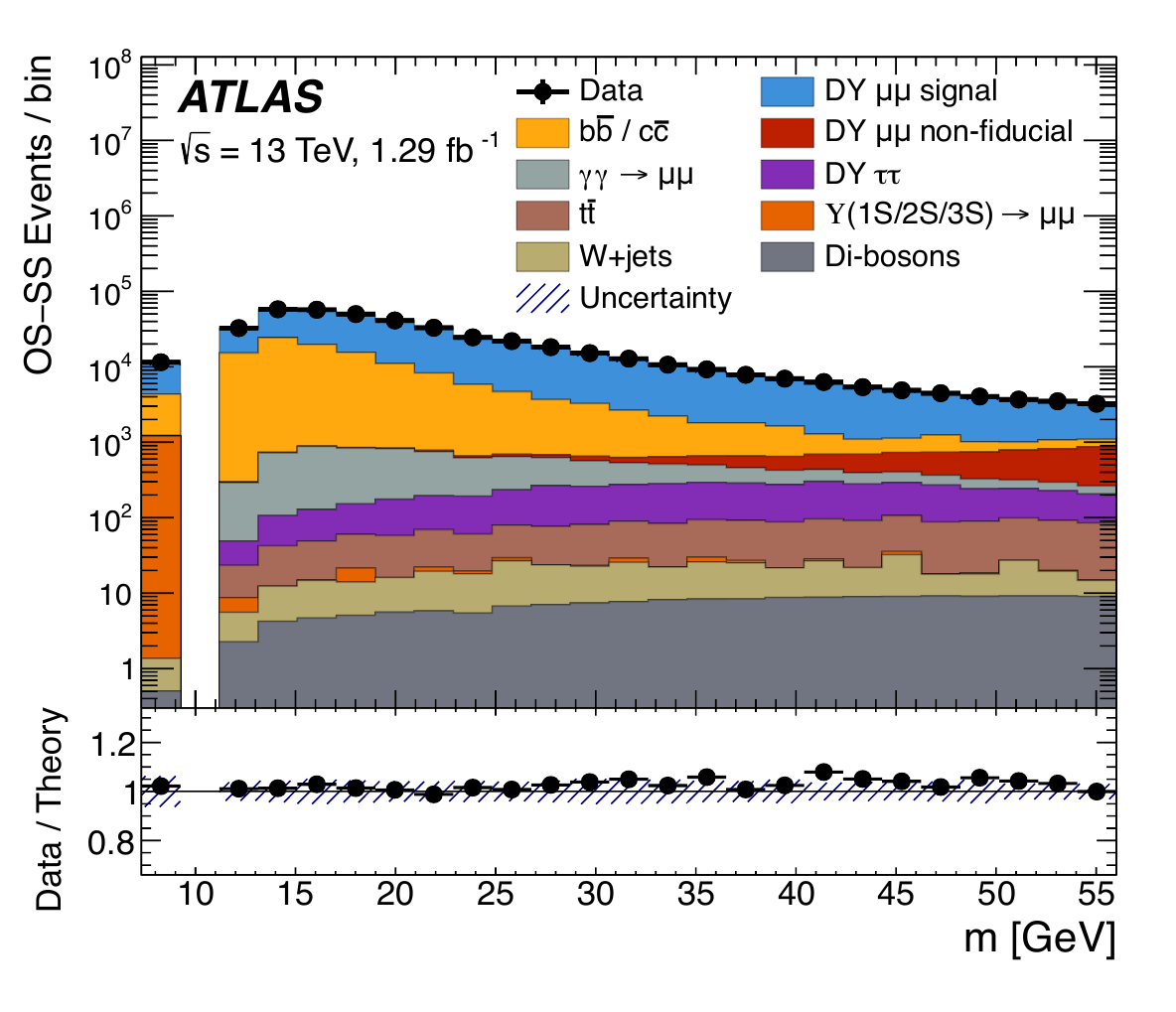}
\end{subfigure}

\medskip

\begin{subfigure}[b]{0.45\columnwidth}
\centering
\includegraphics[width=\linewidth]{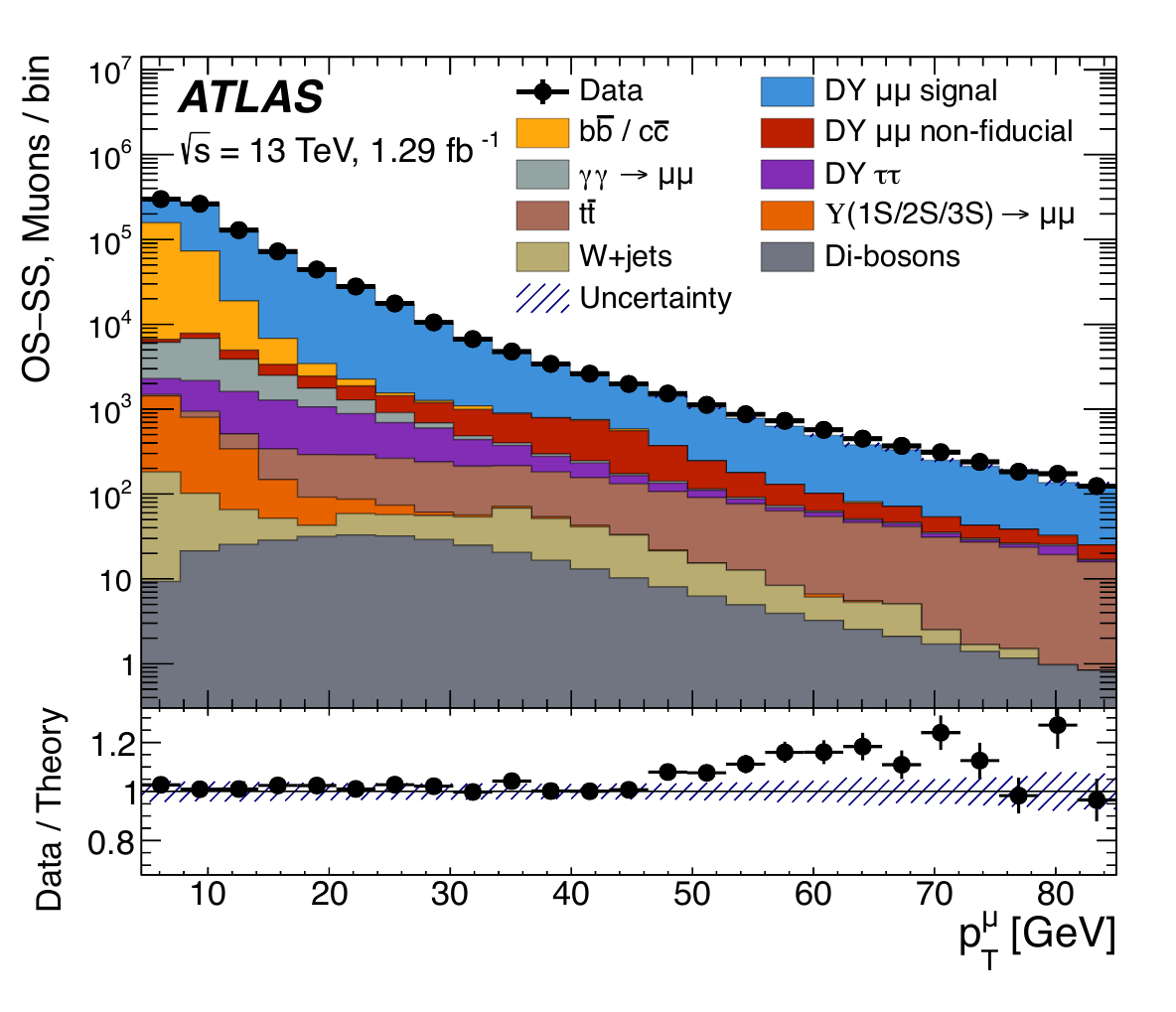}
\end{subfigure}
\hfill
\begin{subfigure}[b]{0.45\columnwidth}
\centering
\includegraphics[width=\linewidth]{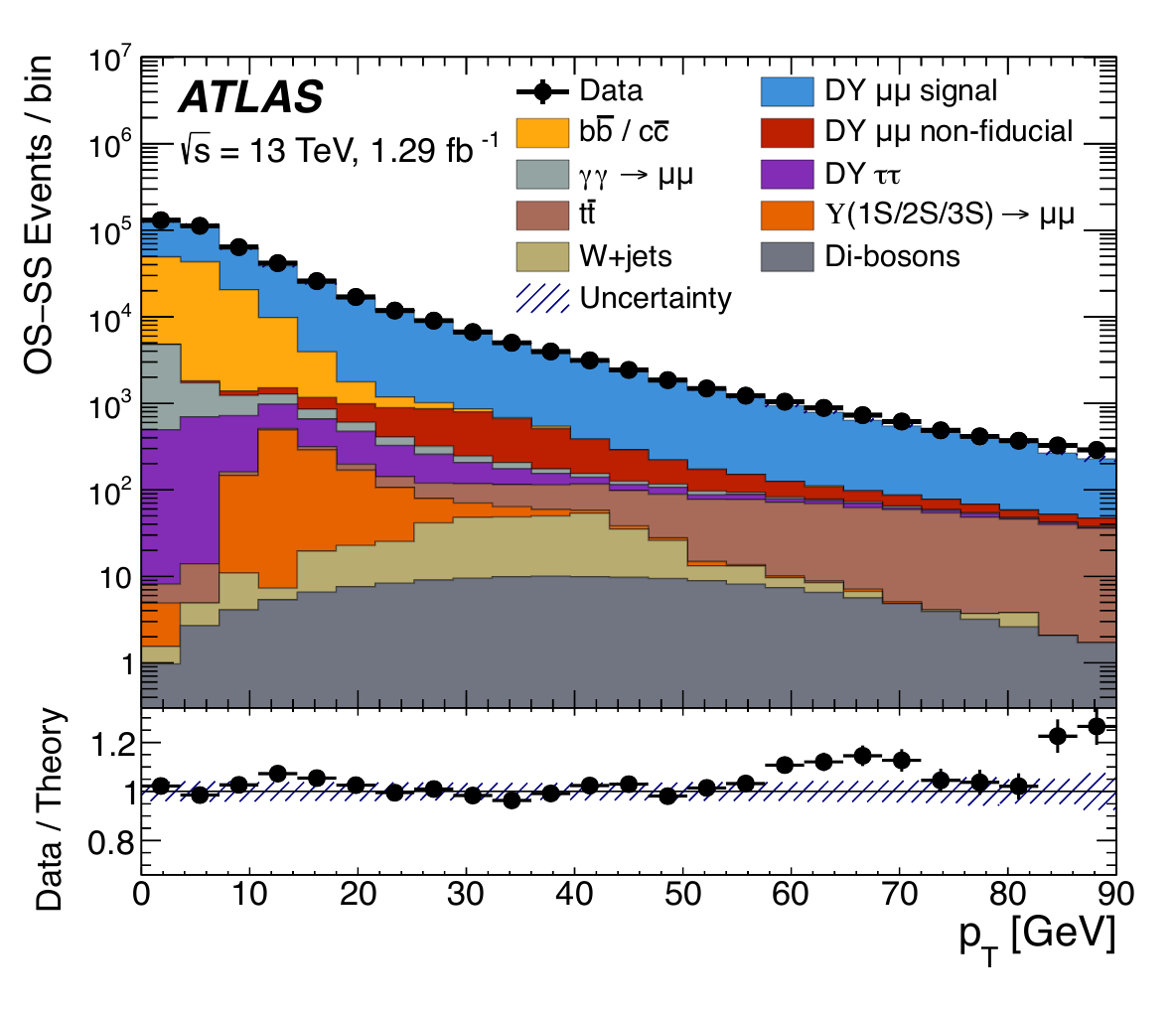}
\end{subfigure}

\medskip

\begin{subfigure}[b]{0.45\columnwidth}
\centering
\includegraphics[width=\linewidth]{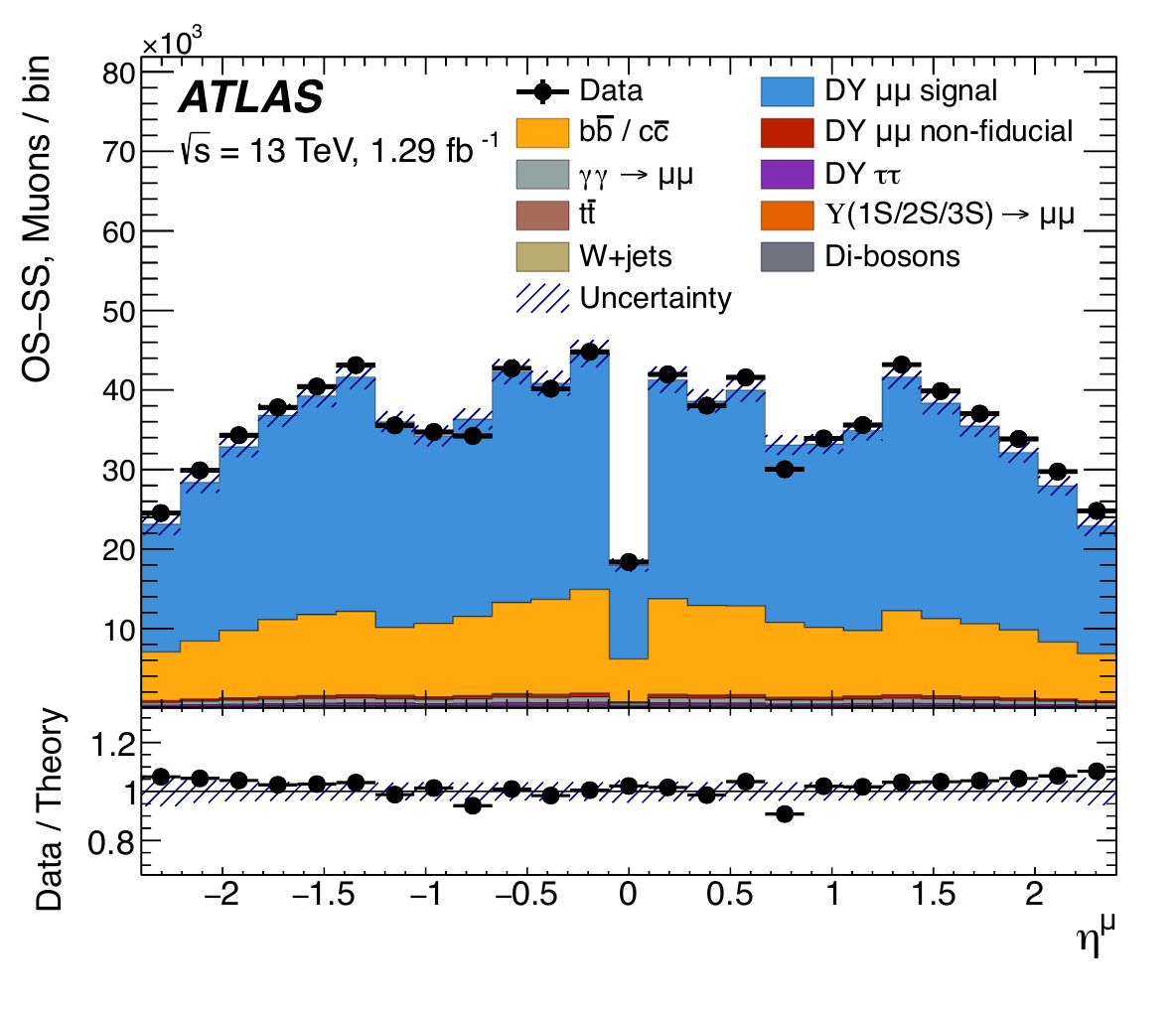}
\end{subfigure}
\hfill
\begin{subfigure}[b]{0.45\columnwidth}
\centering
\includegraphics[width=\linewidth]{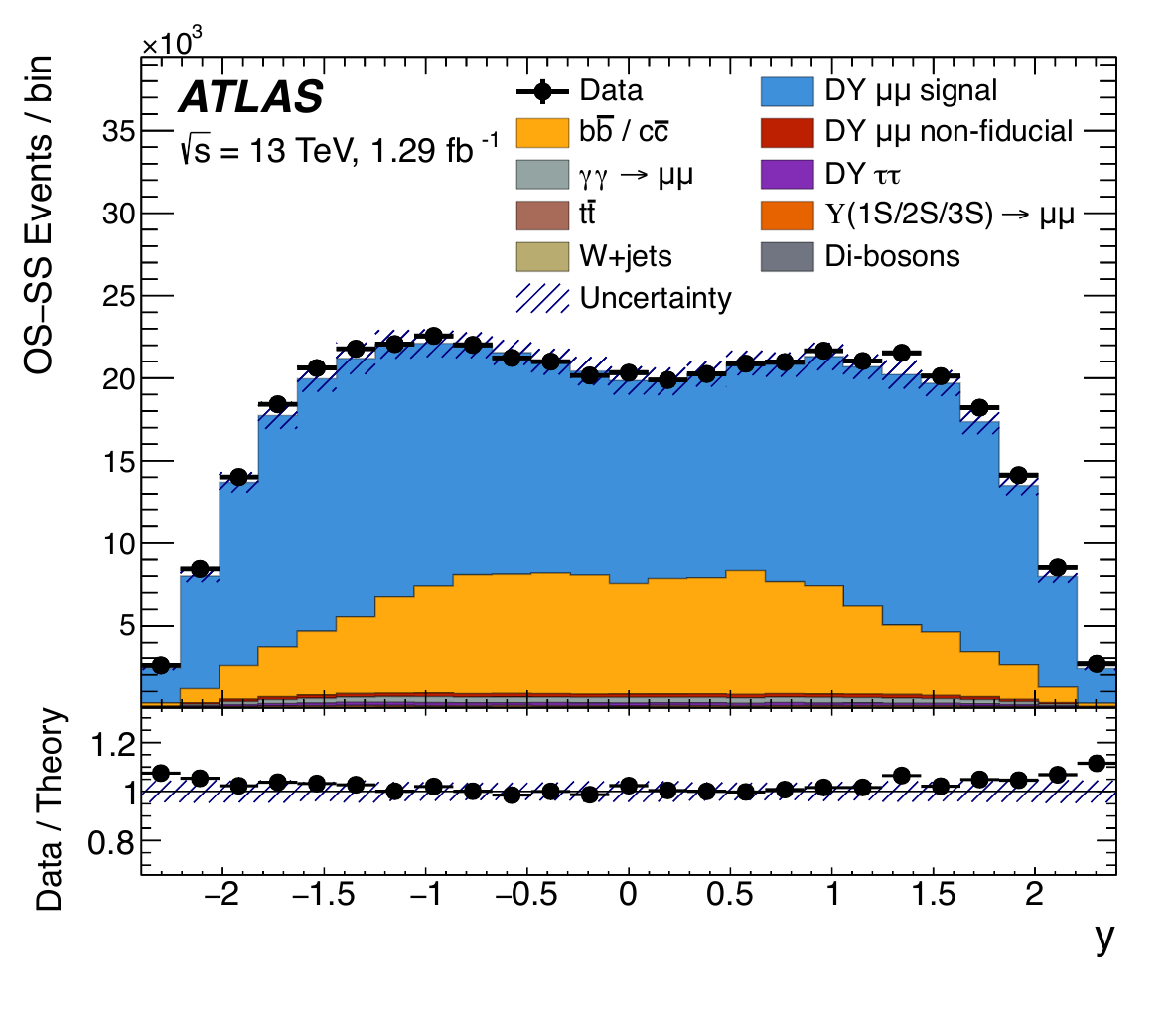}
\end{subfigure}

\caption{
Distributions of (a) $\chi^2_{\mathrm{prompt}}$,
(b) dimuon invariant mass,
(c) muon transverse momentum $p_{\mathrm{T}}^{\mu}$,
(d) dimuon $p_{\text{T}}$,
(e) muon pseudo-rapidity $\eta^{\mu}$, and
(f) dimuon rapidity $y$.
The OS-SS difference is shown for data (points) and MC
(stacked histograms). The lower inserts show the ratio of the data over the prediction.
The error bars are statistical uncertainties while the dashed
band shows the statistical and normalisation uncertainty of the
MC samples. The DY MC is reweighted as a function of
$p_{\text{T}}$ to reproduce the shape in data and the
$b\bar{b}/c\bar{c}$ MC is normalised in invariant mass bins
using the normalisation extracted with the data-driven method
described in Section~\ref{sec:analysis}.
}
\label{fig:dataMC}
\end{figure}

\begin{table}[t!]
\caption{Number of events observed in each mass bin. The second and third columns report the number of opposite-sign (OS) and the difference between opposite- and same-sign (OS-SS) events in the data. The last two columns show the OS-SS difference after the subtraction of all backgrounds except for QCD multijets and of all backgrounds, respectively. Uncertainties are only statistical.}
\centering
\renewcommand{\arraystretch}{1.2}
\begin{tabular}{ccccc}
\hline\hline
Mass [\GeV] & OS &  OS$-$SS &  OS$-$SS & OS$-$SS \\
&         &              & non-QCD multijet bkg. sub. & all bkg. sub. \\
\hline
$7.3$ -- $8.7$ & $13305$ & $11473$ & $10325 \pm 124$ & $7140 \pm 179$ \\
$12$ -- $14$ & $72186$ & $57350$ & $56801 \pm 295$ & $31002 \pm 488$ \\
$14$ -- $17$ & $105983$ & $88737$ & $87496 \pm 351$ & $55476 \pm 598$ \\
$17$ -- $22$ & $127654$ & $110993$ & $108983 \pm 380$ & $79100 \pm 534$ \\
$22$ -- $28$ & $81774$ & $72043$ & $70068 \pm 303$ & $55717 \pm 375$ \\
$28$ -- $36$ & $58524$ & $51916$ & $49408 \pm 256$ & $41158 \pm 328$ \\
$36$ -- $46$ & $36658$ & $33004$ & $29662 \pm 203$ & $25890 \pm 243$ \\
$46$ -- $56$ & $20869$ & $19528$ & $15615 \pm 152$ & $14114 \pm 181$ \\
\hline\hline
\end{tabular}
\label{tab:event_counts}
\end{table}

\subsection{Cross-section measurement}
\label{sub:measurement}
Single and double-differential cross sections are measured as functions of dimuon mass $m$, mass and rapidity ($m$, $y$), and mass and transverse momentum ($m$, $p_{\text{T}}$). The differential cross sections are extracted for Born-level dimuons from the measured number of signal events $N^{\mathrm{sig}}$ in each analysis bin, using an iterative Bayesian unfolding method~\cite{DAgostini:1994fjx} with three iterations to take into account detector acceptance and resolution.
The detector acceptance and migration matrices are estimated using simulated DY events. In each mass bin, the acceptance is defined as the ratio of the number of events reconstructed in that bin to the number of events generated in the same bin within the fiducial phase space at particle level, as defined in Section~\ref{sec:results}. The acceptance increases increases from 32\% for $7.3<m<8.7$~\GeV to 41\% for $m>46$~\GeV, and it is integrated over the dimuon rapidity and transverse momentum.
The binning of the differential cross-section measurements are chosen to give high purity typically close to 90\%, where the purity defines the fraction of events reconstructed in a bin that was also generated at Born level in the same bin.

\subsection{Systematic uncertainties}
In addition to the statistical uncertainty, the following sources of systematic uncertainty are considered.
\begin{description}
\item[Trigger efficiency:] The statistical uncertainty in the trigger efficiency maps is propagated to the cross-section measurements using Monte Carlo pseudo--experiments. The two main sources of systematic uncertainty in trigger efficiency (namely background in the \jpsi tag-and-probe analysis and azimuthal correlations between the two muons) are also included ($\sim$1\%).
The efficiency of HLT requirements for isolation and vertex compatibility is estimated by using an independent dimuon trigger, without these requirements and in the same mass range. A correction of $2.1 \pm 2.1\%$ is obtained, without significant further kinematic dependencies, and applied to simulation.
\item[Muon reconstruction:] Uncertainties in muon reconstruction and identification efficiency, and in momentum scale and resolution are estimated following Ref.~\cite{PERF-2015-10} and are overall negligible.
\item[Muon isolation:] The uncertainty in the muon isolation parameters $\{\theta\}$ is obtained from the global fit described in Section~\ref{subsec:signalExtraction}, and amounts to an uncertainty in the cross sections from 2\% to up to 7\% at low mass and low $p_{\text{T}}$.
\item[MC-based backgrounds:] For backgrounds subtracted using simulation, the normalisation of each sample is varied according to the uncertainty in the process cross section, or to cover a possible data/MC disagreement in shape. A 10\% variation is used for all samples, except for double-dissociative $\gamma\gamma \rightarrow \mu^+\mu^-$ and $W$+jets, for which 30\% is used based on data/MC comparisons~\cite{STDM-2016-13,ATL-PHYS-PUB-2017-006}.
\item[Impact parameter:] This uncertainty affects mostly the data-driven subtraction of $b\bar{b}$ and $c\bar{c}$ backgrounds. The uncertainty in the transverse and longitudinal impact parameter resolution is estimated by varying the MC smearing (Section~\ref{sub:corrections}) to cover residual data/MC differences and varying the $d_0$ tail reweighting correction (effect of about $3\%$ on the cross sections).
\item[Background $P_{\mathrm{prompt}}$ shape:]
The assumption that the $P_{\mathrm{prompt}}$ shape of the background is independent from isolation is verified using the $b\bar{b}$ and $c\bar{c}$ simulation. The shape of the $P_{\mathrm{prompt}}$ distributions for the three categories ($ii$, $in$ and $nn$) are found in agreement within the MC statistical uncertainty. To evaluate the associated uncertainty, the background $P_{\mathrm{prompt}}$  distribution for the $ii$ (and $in$) samples in the fit (Eq.~\ref{eq:DYstrenght}) are modified: $b_{ii(in)} \, B_{nn}^j \rightarrow b_{ii(in)}\, B_{nn}^j \,  C_{ii(in)}^{\mathrm{MC}}$, where $C_{ii(in)}^{\mathrm{MC}}$ is obtained from  the ratio of the $ii$ ($in$) to the $nn$ distributions in the simulation. The fit is repeated after varying $C_{ii(in)}^{MC}$ in the range allowed by MC statistical uncertainties, resulting in an uncertainty in the DY cross section  of about 2\%.
\item[Unfolding method:] Systematic biases in the unfolding procedure are tested by applying the same unfolding method used for data to a \POWPY sample.
The bias is then estimated by comparing the unfolded results to particle-level predictions. Different unfolding methods and different choices of unfolding iterations are also compared. The uncertainties related to the unfolding method are negligible, as expected since the experimental resolution is much better than the bin size for all variables.
\item[Model dependence:] The dependence on the MC model is estimated by unfolding pseudo-data generated with \SHERPA[2.2.1] and comparing the result with the particle-level \SHERPA[2.2.1] distribution, resulting in a cross-section uncertainty typically below 2\%.
\item[Luminosity:] The luminosity measurement introduces a fully correlated uncertainty of 1.13\%.
\end{description}
All the previous uncertainties are correlated among different bins.
Figure~\ref{fig:syst_breakdown} shows the relative size of the uncertainties, grouped by categories, on the single-differential cross section $d\sigma/dm$ and in two mass bins of the double-differential cross sections $d^2\sigma/(dmd|y|)$ and $d^2\sigma/(dmdp_{\text{T}})$.
\begin{figure}[!t]
\centering
\captionsetup[subfigure]{skip=0pt}

\begin{subfigure}[b]{0.45\columnwidth}
\centering
\includegraphics[width=\linewidth]{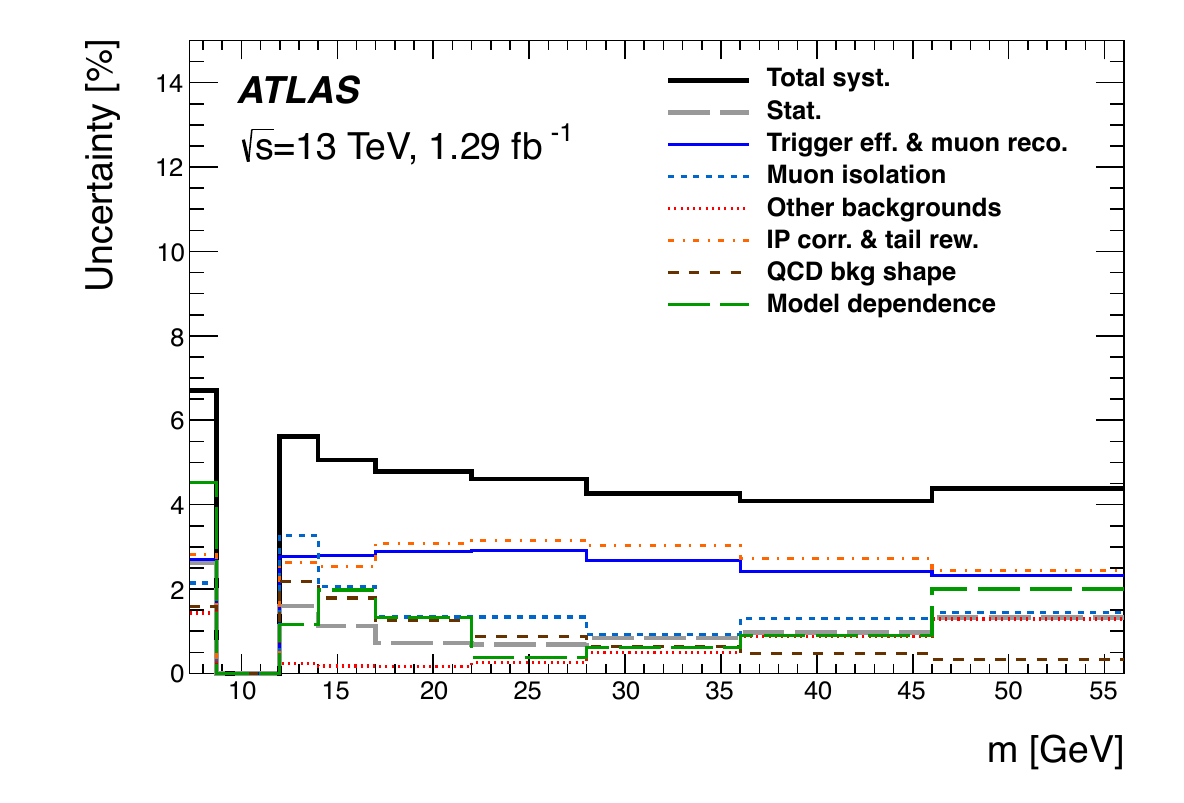}
\end{subfigure}
\hfill
\begin{subfigure}[b]{0.45\columnwidth}
\centering
\includegraphics[width=\linewidth]{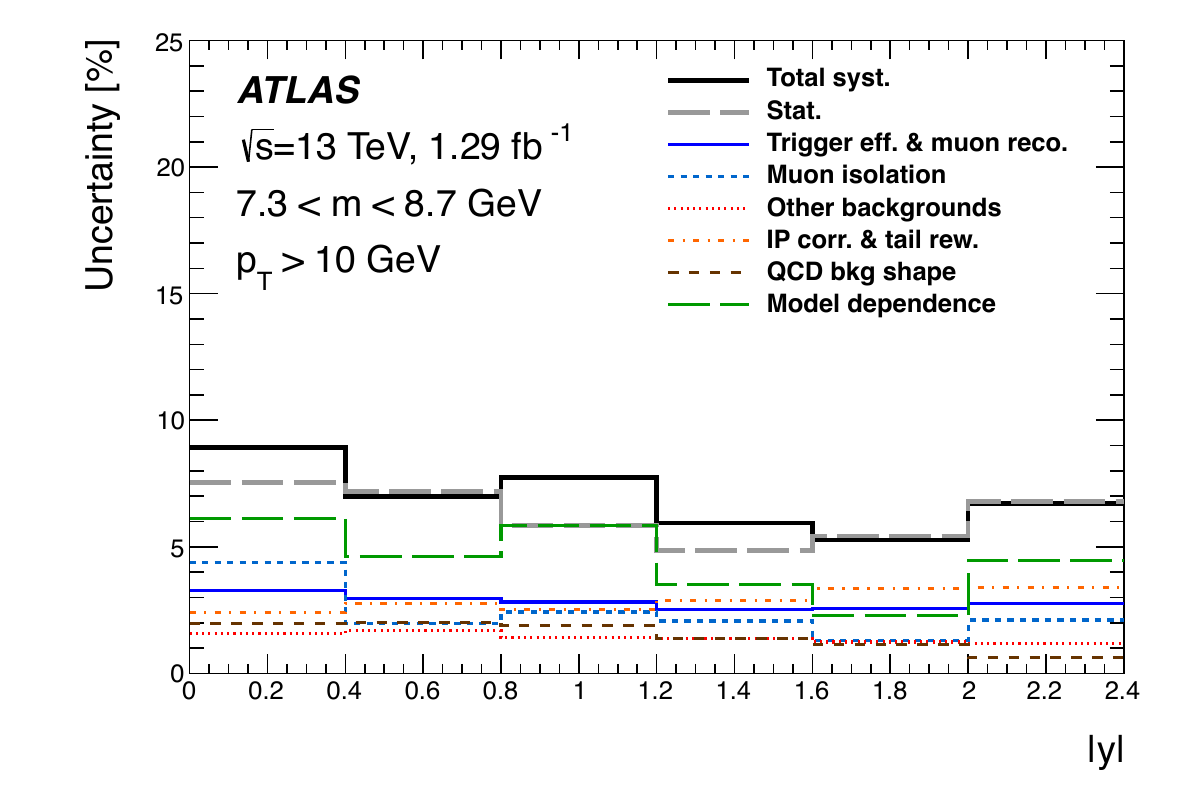}
\end{subfigure}

\medskip

\begin{subfigure}[b]{0.45\columnwidth}
\centering
\includegraphics[width=\linewidth]{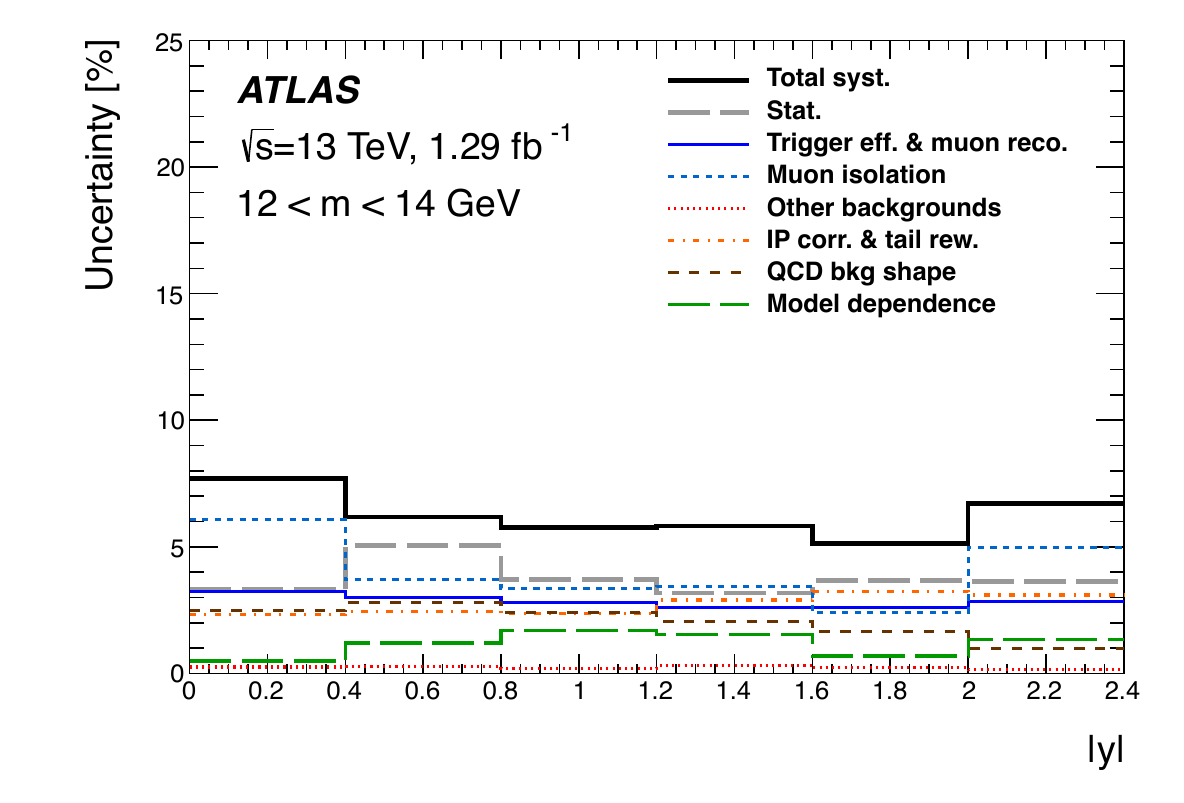}
\end{subfigure}
\hfill
\begin{subfigure}[b]{0.45\columnwidth}
\centering
\includegraphics[width=\linewidth]{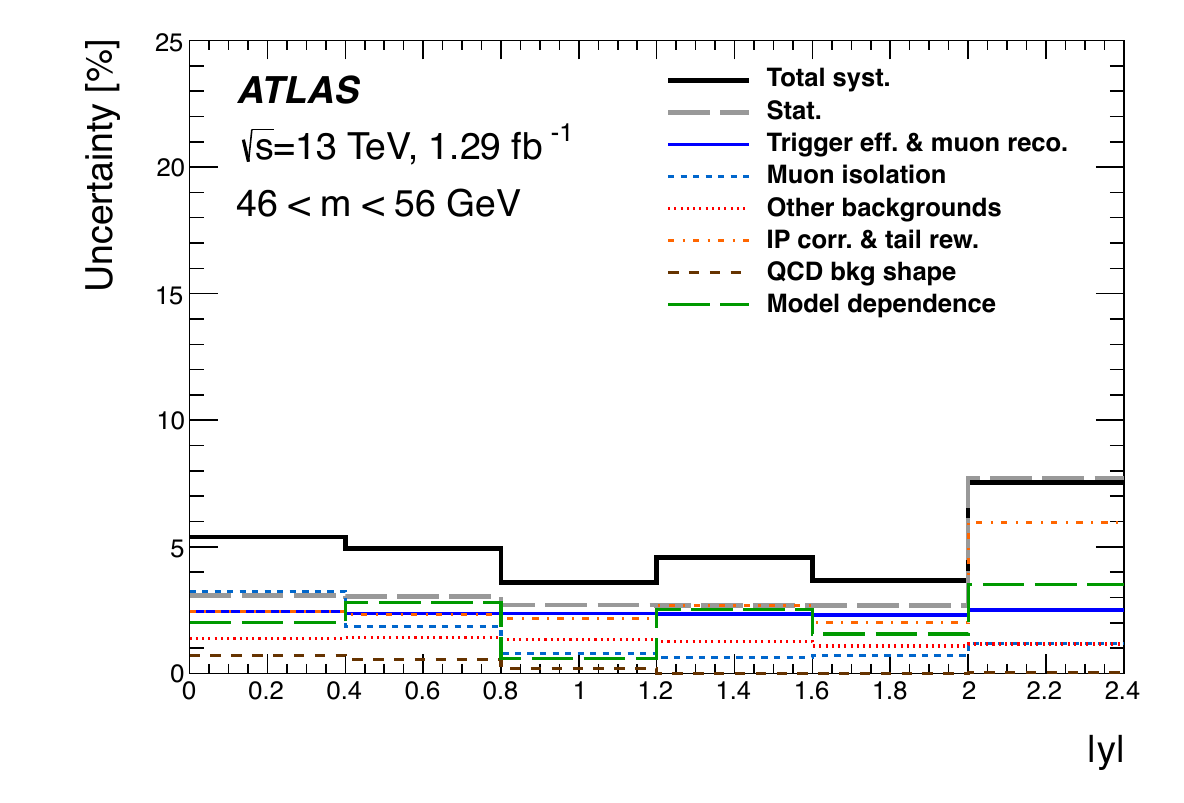}
\end{subfigure}

\medskip

\begin{subfigure}[b]{0.45\columnwidth}
\centering
\includegraphics[width=\linewidth]{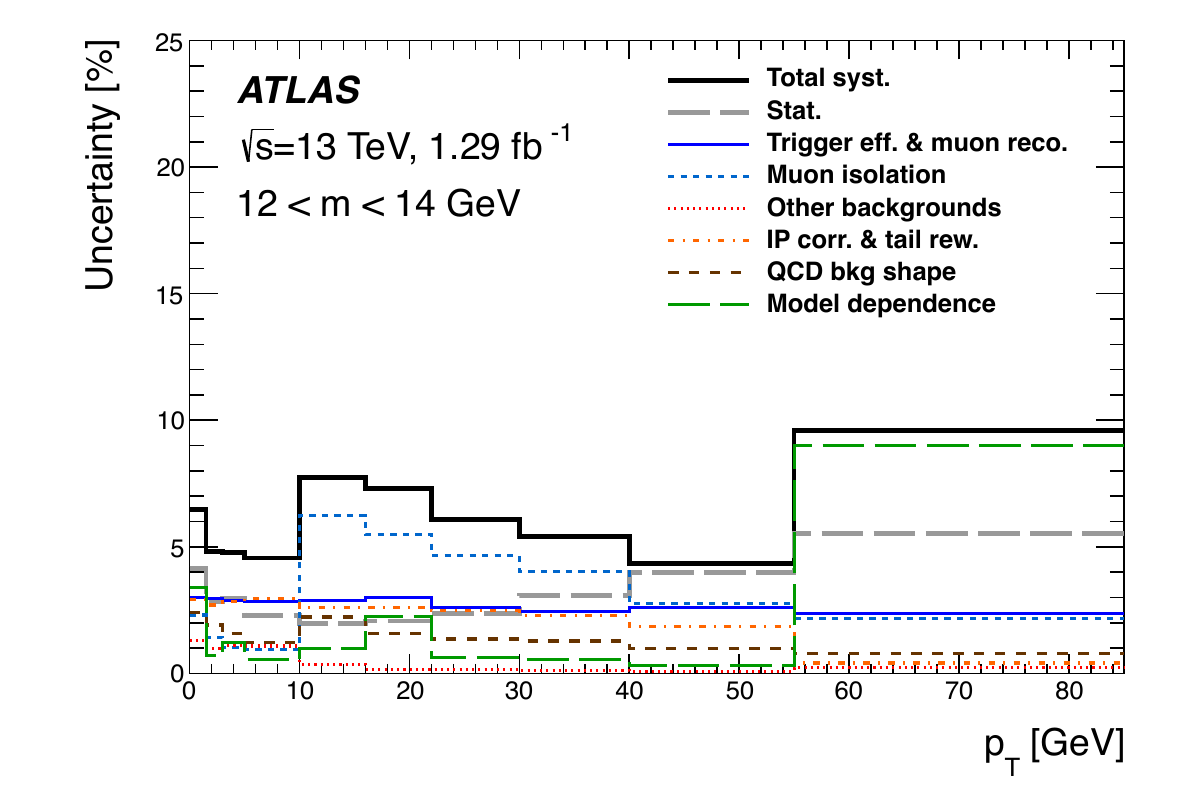}
\end{subfigure}
\hfill
\begin{subfigure}[b]{0.45\columnwidth}
\centering
\includegraphics[width=\linewidth]{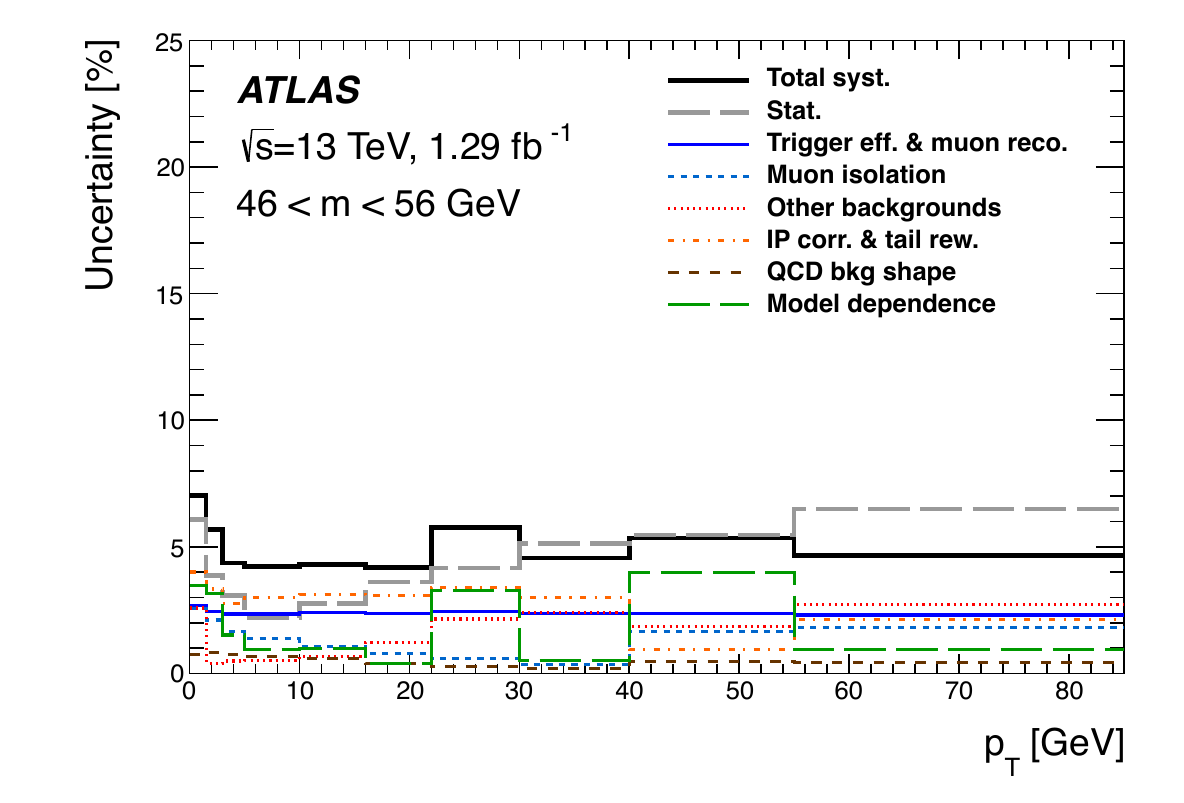}
\end{subfigure}

\caption{
Percentage uncertainties for
(a) the differential cross section in the dimuon mass, $d\sigma/dm$;
(b, c, d) the double-differential cross section in dimuon mass and rapidity,
$d^2\sigma/(dmd|y|)$, in the mass bins $7.3<m<8.7$~\GeV, $12<m<14$~\GeV and $46<m<56$~\GeV;
and (e, f) the double-differential cross section in dimuon mass and transverse momentum
$d^2\sigma/(dmdp_{\text{T}})$ in the same two mass bins.
Sources of uncertainty are grouped by categories with
their total shown as a solid line. The statistical
uncertainty is shown as a dashed line. An additional costant 1.13\% uncertainty on luminosity is not shown.
}
\label{fig:syst_breakdown}
\end{figure}


%

%
%
%


%
\section{Theoretical calculations}
\label{sec:theory}

A set of theoretical predictions is computed with the \textsc{DYTurbo 1.3.1} programme~\cite{Camarda:2019zyx,Camarda:2021ict,Camarda:2021jsw,Camarda:2023dqn,Camarda:2025lbt} with loga\-rithmically enhanced contributions at small-$p_{\mathrm{T}}$ resummed at next-to-next-to-next-to-leading-logarithmic (N$^3$LL) accuracy, and matched to fixed order at $O(\alphas^2)$. Non-perturbative effects are included using a non-perturbative form factor~\cite{Collins:1984kg,Collins:2014jpa}. The $G_{\mu}$ EW parameter scheme~\cite{STDM-2012-20} is used. The MSHT20~\cite{Bailey:2020ooq} PDFs are used unless specified otherwise. The uncertainties in the theoretical predictions are obtained by independently varying the renormalisation and factorisation scales $\mu_R$ and $\mu_F$ up and down by a factor two, excluding the extreme cases in which the two values are varied in opposite directions.

The data are also compared with higher-order predictions at $O(\alphas^3)$ complemented with small-$p_{\mathrm{T}}$ resummation at approximate N$^4$LL, based on \textsc{CuTe-MCFM}~\cite{Campbell:2019dru,Neumann:2022lft,Becher:2020ugp,Campbell:2023lcy}.

For the \pt distributions, calculations at $O(\alphas^2)$ with N$^3$LL resummation, provided by different authors, are also compared with the data: \textsc{NangaParbat}~\cite{Bacchetta:2019sam}, \textsc{SCETlib}~\cite{Billis:2021ecs}, \textsc{MATRIX+RadISH}~\cite{Monni:2016ktx,Bizon:2017rah,Re:2021con}, \textsc{CuTe-MCFM}, all based on MSHT20 PDFs. All these calculations differ from each other, at a given order, through different implementations of the resummation, of the matching between the resummed and the fixed-order at high \pt and of the non-perturbative scheme used. Each calculation uses its own methodology for defining the total uncertainty of the predictions. They are all matched at high \pt to the \textsc{DYTurbo} fixed-order $O(\alphas^2)$ calculation, except for the higher-order \textsc{CuTe-MCFM} calculation.

Higher order EW corrections, except the contributions due to QED final state radiation (FSR), are evaluated with the {\texttt{MC}} {\texttt{SANC}}~\cite{Andonov:2004hi,Bondarenko:2013nu,Arbuzov:2012dx} programme using CT14 PDFs~\cite{Dulat:2015mca} %
and the $G_{\mu}$ EW parameter scheme~\cite{STDM-2012-20}. %
QED FSR is not included in the correction since it is accounted for in the MC simulation when data are unfolded to Born level. Specifically, the following EW corrections are included: virtual QED and weak corrections, real initial-state radiation (ISR), interference between ISR and real final-state radiation %
and two-loop EW corrections.
The NLO EW (except QED FSR) corrections vary from $+2$\% at $m=13$~\GeV to $+5.5$\%  at $m= 50$~\GeV while the two-loop corrections contribute at $-0.8$\% to $-0.6$\% in the same mass range.  The higher order EW corrections are applied as multiplicative corrections in bins of $m$.
The corrections are found to be rather independent of rapidity in each mass bin, and their dependence on $p_{\text{T}}$ is known to be small  in the range covered by this measurement.

The differential cross-section measurements are also compared for reference to \POWPY and \SHERPA{2.2.1} (Section~\ref{sec:MC}), without applying NNLO $k$-factors nor $p_{\text{T}}$ reweighting.

%
%
%
%
%
%

%
%
%
%
%
%
%
%
%
%
%
%
%
%
%
%


%

%
%


%
\section{Results and comparison with theory}
\label{sec:results}
\renewcommand{\arraystretch}{1.2}
\begin{table}[t!]
\caption{Single-differential cross section
$\frac{d\sigma}{dm}$ for $|y|<2.4$, $p_\mathrm{T}^{\mu}>4.5$~\GeV and $|\eta^{\mu}|<2.4$. The extended measurement in the mass bin, $7.3<m<8.7$~\GeV, has the additional cut $p_\mathrm{T}>10$~\GeV. }
\label{tab:xsec-m}
\centering
\begin{tabular}{c|c|ccc}
\hline
\hline
$m$ bin $[\text{\GeV}]$ & $\frac{\text{d}\sigma}{\text{d}m}$ $\left[\frac{\text{pb}}{\text{\GeV}}\right]$ & $\delta_{\text{stat}}$ $[\%]$ & $\delta_{\text{syst}}$ $[\%]$ & $\delta_{\text{tot}}$ $[\%]$\\ \hline
7.3 -- 8.7 ($p_{\text{T}}>10$~\GeV)& 50.0& 2.6& 6.8& 7.3\\
12.0 -- 14.0& 102.9& 1.6& 5.7& 5.9\\
14.0 -- 17.0& 82.6& 1.1& 5.2& 5.3\\
17.0 -- 22.0& 48.59& 0.7& 4.9& 5.0\\
22.0 -- 28.0& 24.10& 0.7& 4.7& 4.8\\
28.0 -- 36.0& 11.38& 0.8& 4.4& 4.5\\
36.0 -- 46.0& 5.23& 1.0& 4.2& 4.4\\
46.0 -- 56.0& 2.672& 1.3& 4.5& 4.7\\
\hline\hline
\end{tabular}
\end{table}
The differential cross sections for $pp \rightarrow Z/\gamma^* \rightarrow \mu^+ \mu^-$ for pairs of muons with $12 < m< 56$~\GeV and $|y|<2.4$ in the fiducial region $|\eta^{\mu}|<2.4$ and  $p_\mathrm{T}^{\mu}>4.5$~\GeV, are given in Tables~\ref{tab:xsec-m}, \ref{tab:xsec-my} and \ref{tab:xsec-mpt}.
An extended measurement is provided in the mass range $7.3 < m < 8.7$~\GeV for $|y|<2.4$ with the  cut $p_\mathrm{T}>10$~\GeV.
The measurements are given at Born level.

Figure~\ref{fig:dsdm} shows the single-differential cross section $\frac{d\sigma}{dm}$ as a function of the dimuon mass. The measurement is compared with the predictions from the \POWPY $O(\alphas)$+PS and \SHERPA MEPS@NLO MC, \textsc{DYTurbo} calculated  at $O(\alphas^2)$+N$^3$LL and \textsc{CuTe-MCFM} calculated at $O(\alphas^3)$+N$^4$LL. The resummed predictions use the MHST20 PDF set at NNLO and aN$^{3}$LO~\cite{Cridge:2025oel} respectively.

\begin{table}[p]
\centering
\caption{Double-differential cross section
$\frac{d^2\sigma}{dm\, d|y|}$ for $|y|<2.4$, $p_{\text{T}}^{\mu}>4.5$~\GeV and $|\eta^{\mu}|<2.4$. The extended measurement in mass bin, $7.3<m<8.7$~\GeV, has the additional cut $p_{\text{T}}>10$~\GeV. }
\label{tab:xsec-my}
\scriptsize
\begin{tabular}{c|c|c|ccc}
\hline\hline
$m$ bin $[\text{\GeV}]$ & $|y|$ bin  & $\frac{\text{d}^2\sigma}{\text{d}m\,\text{d}|y|}$ $\left[\frac{\text{pb}}{\text{\GeV}}\right]$  & $\delta_{\text{stat}}$ $[\%]$ & $\delta_{\text{syst}}$ $[\%]$ & $\delta_{\text{tot}}$ $[\%]$ \\
\hline
& 0.0 -- 0.4& 23.6& 7.5& 9.0& 11.7\\
& 0.4 -- 0.8& 21.4& 7.2& 7.1& 10.1\\
7.3 -- 8.7 & 0.8 -- 1.2& 24.6& 5.8& 7.8& 9.8\\
($p_{\text{T}}>10$~\GeV) & 1.2 -- 1.6& 24.5& 4.9& 6.0& 7.8\\
& 1.6 -- 2.0& 21.1& 5.4& 5.4& 7.6\\
& 2.0 -- 2.4& 9.9& 6.8& 6.8& 9.6\\
\hline
& 0.0 -- 0.4& 50.8& 3.3& 7.8& 8.5\\
& 0.4 -- 0.8& 44.9& 5.0& 6.3& 8.1\\
12 -- 14 & 0.8 -- 1.2& 51.3& 3.7& 5.9& 7.0\\
& 1.2 -- 1.6& 50.7& 3.2& 5.9& 6.7\\
& 1.6 -- 2.0& 41.8& 3.7& 5.3& 6.4\\
& 2.0 -- 2.4& 17.7& 3.6& 6.8& 7.7\\
\hline
& 0.0 -- 0.4& 44.1& 2.5& 6.4& 6.9\\
& 0.4 -- 0.8& 40.4& 3.1& 5.6& 6.4\\
14 -- 17 & 0.8 -- 1.2& 39.2& 2.8& 5.1& 5.8\\
& 1.2 -- 1.6& 40.0& 2.3& 4.9& 5.4\\
& 1.6 -- 2.0& 30.6& 2.3& 5.0& 5.5\\
& 2.0 -- 2.4& 12.15& 2.5& 5.8& 6.3\\
\hline
& 0.0 -- 0.4& 25.0& 1.8& 5.8& 6.1\\
& 0.4 -- 0.8& 24.9& 2.1& 5.0& 5.4\\
17 -- 22 & 0.8 -- 1.2& 25.7& 1.5& 4.7& 5.0\\
& 1.2 -- 1.6& 23.46& 1.2& 4.7& 4.9\\
& 1.6 -- 2.0& 16.18& 1.4& 5.4& 5.6\\
& 2.0 -- 2.4& 6.23& 2.1& 6.5& 6.9\\
\hline
& 0.0 -- 0.4& 12.50& 1.1& 5.6& 5.7\\
& 0.4 -- 0.8& 13.01& 1.9& 4.9& 5.2\\
22 -- 28 & 0.8 -- 1.2& 13.21& 1.6& 4.7& 4.9\\
& 1.2 -- 1.6& 11.22& 1.4& 4.9& 5.1\\
& 1.6 -- 2.0& 7.53& 1.6& 5.4& 5.6\\
& 2.0 -- 2.4& 2.77& 2.4& 5.4& 5.9\\
\hline
& 0.0 -- 0.4& 6.38& 2.3& 4.8& 5.3\\
& 0.4 -- 0.8& 6.39& 2.0& 4.4& 4.8\\
28 -- 36 & 0.8 -- 1.2& 5.97& 1.7& 4.4& 4.7\\
& 1.2 -- 1.6& 5.10& 1.5& 4.7& 4.9\\
& 1.6 -- 2.0& 3.41& 1.7& 4.4& 4.7\\
& 2.0 -- 2.4& 1.18& 3.4& 5.6& 6.6\\
\hline
& 0.0 -- 0.4& 3.12& 2.2& 5.7& 6.1\\
& 0.4 -- 0.8& 3.02& 2.4& 4.1& 4.7\\
36 -- 46 & 0.8 -- 1.2& 2.67& 2.1& 4.3& 4.7\\
& 1.2 -- 1.6& 2.27& 1.9& 4.0& 4.5\\
& 1.6 -- 2.0& 1.475& 2.2& 4.4& 4.9\\
& 2.0 -- 2.4& 0.529& 3.7& 4.7& 5.9\\
\hline
& 0.0 -- 0.4& 1.64& 3.1& 5.5& 6.3\\
& 0.4 -- 0.8& 1.55& 3.0& 5.1& 5.9\\
46 -- 56 & 0.8 -- 1.2& 1.35& 2.7& 3.8& 4.6\\
& 1.2 -- 1.6& 1.164& 2.7& 4.7& 5.4\\
& 1.6 -- 2.0& 0.729& 2.7& 3.8& 4.7\\
& 2.0 -- 2.4& 0.245& 7.7& 7.6& 10.8\\
\hline\hline
\end{tabular}
\end{table}

\begin{table}[p]
\centering
\caption{Double-differential cross section
$\frac{d^2\sigma}{dm\, dp_{\text{T}}}$ for $|y|<2.4$, $p_{\text{T}}^{\mu}>4.5$~\GeV and $|\eta^{\mu}|<2.4$.}
\label{tab:xsec-mpt}
\begin{subtable}[t]{0.48\textwidth}
\centering
\scriptsize
\begin{tabular}{c|c|c|ccc}
\hline\hline
$m$ bin  & $p_{\text{T}}$ bin & $\frac{\text{d}^2\sigma}{\text{d}m\, \text{d}p_{\text{T}}}$  & $\delta_{\text{stat}}$  & $\delta_{\text{syst}}$& $\delta_{\text{tot}}$  \\
$[\text{\GeV}]$ & $[\text{\GeV}]$ & $\left[\frac{\text{pb}}{\text{\GeV}^2}\right]$ &  $[\%]$ &  $[\%]$ &  $[\%]$ \\
\hline
& 10.0 -- 16.0& 4.22& 2.8& 5.0& 5.7\\
& 16.0 -- 22.0& 2.06& 2.6& 5.6& 6.2\\
7.3 -- 8.7  & 22.0 -- 30.0& 0.888& 2.9& 4.3& 5.2\\
& 30.0 -- 40.0& 0.337& 4.0& 3.9& 5.6\\
& 40.0 -- 55.0& 0.112& 5.9& 6.9& 9.1\\
& 55.0 -- 85.0& 0.0270& 7.7& 7.5& 10.8\\
\hline
& 0.0 -- 1.5& 7.2& 3.7& 6.8& 7.8\\
& 1.5 -- 3.0& 15.2& 2.6& 5.4& 6.0\\
& 3.0 -- 5.0& 10.92& 2.6& 5.4& 6.0\\
& 5.0 -- 10.0& 4.82& 2.0& 5.2& 5.5\\
12 -- 14 & 10.0 -- 16.0& 2.19& 1.8& 8.4& 8.6\\
& 16.0 -- 22.0& 1.036& 1.9& 7.3& 7.5\\
& 22.0 -- 30.0& 0.428& 2.1& 6.0& 6.3\\
& 30.0 -- 40.0& 0.171& 2.8& 5.2& 5.9\\
& 40.0 -- 55.0& 0.0660& 3.7& 4.3& 5.7\\
& 55.0 -- 85.0& 0.0140& 5.4& 10.0& 11.4\\
\hline
& 0.0 -- 1.5& 5.701& 1.7& 9.7& 9.9\\
& 1.5 -- 3.0& 9.99& 1.4& 7.2& 7.4\\
& 3.0 -- 5.0& 8.16& 1.5& 6.0& 6.2\\
& 5.0 -- 10.0& 4.567& 1.3& 5.6& 5.7\\
14 -- 17 & 10.0 -- 16.0& 1.700& 1.6& 5.6& 5.9\\
& 16.0 -- 22.0& 0.769& 1.7& 4.6& 4.9\\
& 22.0 -- 30.0& 0.3428& 2.0& 4.2& 4.6\\
& 30.0 -- 40.0& 0.1418& 2.6& 4.1& 4.9\\
& 40.0 -- 55.0& 0.0513& 3.4& 6.3& 7.1\\
& 55.0 -- 85.0& 0.01408& 4.7& 5.7& 7.4\\
\hline
& 0.0 -- 1.5& 2.81& 1.5& 6.0& 6.2\\
& 1.5 -- 3.0& 5.36& 1.1& 5.4& 5.5\\
& 3.0 -- 5.0& 4.85& 1.0& 7.4& 7.5\\
& 5.0 -- 10.0& 2.828& 0.9& 6.8& 6.9\\
17 -- 22 & 10.0 -- 16.0& 1.199& 1.3& 6.3& 6.5\\
& 16.0 -- 22.0& 0.509& 1.6& 5.5& 5.7\\
& 22.0 -- 30.0& 0.234& 1.8& 5.0& 5.3\\
& 30.0 -- 40.0& 0.0951& 2.4& 4.1& 4.7\\
& 40.0 -- 55.0& 0.0373& 3.1& 3.6& 4.7\\
& 55.0 -- 85.0& 0.0105& 4.1& 4.4& 6.0\\
\hline\hline
\end{tabular}
\end{subtable}
\hfill
\begin{subtable}[H]{0.48\textwidth}
\centering
\scriptsize
\begin{tabular}{c|c|c|ccc}
\hline\hline
$m$ bin  & $p_{\text{T}}$ bin & $\frac{\text{d}^2\sigma}{\text{d}m\, \text{d}p_{\text{T}}}$  & $\delta_{\text{stat}}$  & $\delta_{\text{syst}}$& $\delta_{\text{tot}}$  \\
$[\text{\GeV}]$ & $[\text{\GeV}]$ & $\left[\frac{\text{pb}}{\text{\GeV}^2}\right]$ &  $[\%]$ &  $[\%]$ &  $[\%]$  \\  \hline
& 0.0 -- 1.5& 0.955& 2.3& 6.9& 7.3\\
& 1.5 -- 3.0& 1.981& 1.5& 5.8& 6.0\\
& 3.0 -- 5.0& 2.161& 1.3& 5.5& 5.6\\
& 5.0 -- 10.0& 1.435& 1.0& 5.3& 5.4\\
22 -- 28 & 10.0 -- 16.0& 0.726& 1.3& 4.7& 4.8\\
& 16.0 -- 22.0& 0.364& 1.7& 4.4& 4.7\\
& 22.0 -- 30.0& 0.1541& 2.1& 4.5& 4.9\\
& 30.0 -- 40.0& 0.0602& 2.8& 4.0& 4.9\\
& 40.0 -- 55.0& 0.0262& 3.4& 4.1& 5.3\\
& 55.0 -- 85.0& 0.00739& 4.5& 4.4& 6.3\\
\hline
& 0.0 -- 1.5& 0.391& 2.9& 6.0& 6.7\\
& 1.5 -- 3.0& 0.776& 2.0& 6.1& 6.4\\
& 3.0 -- 5.0& 0.815& 1.6& 6.0& 6.2\\
& 5.0 -- 10.0& 0.613& 1.2& 5.4& 5.6\\
28 -- 36 & 10.0 -- 16.0& 0.316& 1.5& 5.0& 5.2\\
& 16.0 -- 22.0& 0.1737& 1.9& 4.4& 4.8\\
& 22.0 -- 30.0& 0.0954& 2.2& 4.2& 4.7\\
& 30.0 -- 40.0& 0.0468& 2.9& 4.3& 5.2\\
& 40.0 -- 55.0& 0.0185& 3.7& 3.6& 5.1\\
& 55.0 -- 85.0& 0.00572& 4.6& 4.1& 6.1\\
\hline
& 0.0 -- 1.5& 0.135& 4.3& 5.7& 7.2\\
& 1.5 -- 3.0& 0.315& 2.7& 4.8& 5.5\\
& 3.0 -- 5.0& 0.364& 2.1& 5.0& 5.4\\
& 5.0 -- 10.0& 0.276& 1.5& 4.7& 5.0\\
36 -- 46 & 10.0 -- 16.0& 0.1364& 2.0& 5.1& 5.4\\
& 16.0 -- 22.0& 0.0800& 2.4& 5.3& 5.8\\
& 22.0 -- 30.0& 0.0488& 2.7& 4.7& 5.4\\
& 30.0 -- 40.0& 0.0249& 3.6& 3.9& 5.4\\
& 40.0 -- 55.0& 0.0112& 4.3& 6.5& 7.8\\
& 55.0 -- 85.0& 0.00383& 5.2& 3.7& 6.4\\
\hline
& 0.0 -- 1.5& 0.060& 5.9& 7.1& 9.2\\
& 1.5 -- 3.0& 0.129& 3.8& 5.9& 7.0\\
& 3.0 -- 5.0& 0.152& 3.0& 4.6& 5.5\\
& 5.0 -- 10.0& 0.1253& 2.1& 4.5& 4.9\\
46 -- 56 & 10.0 -- 16.0& 0.0755& 2.7& 4.6& 5.3\\
& 16.0 -- 22.0& 0.0457& 3.4& 4.5& 5.7\\
& 22.0 -- 30.0& 0.0294& 4.0& 6.0& 7.2\\
& 30.0 -- 40.0& 0.0165& 5.0& 4.9& 7.0\\
& 40.0 -- 55.0& 0.0079& 5.4& 5.5& 7.7\\
& 55.0 -- 85.0& 0.00276& 6.4& 4.8& 8.0\\
\hline\hline
\end{tabular}
\end{subtable}
\end{table}
\renewcommand{\arraystretch}{1}

\begin{figure}[H]
\centering
\includegraphics[width=0.6\columnwidth]{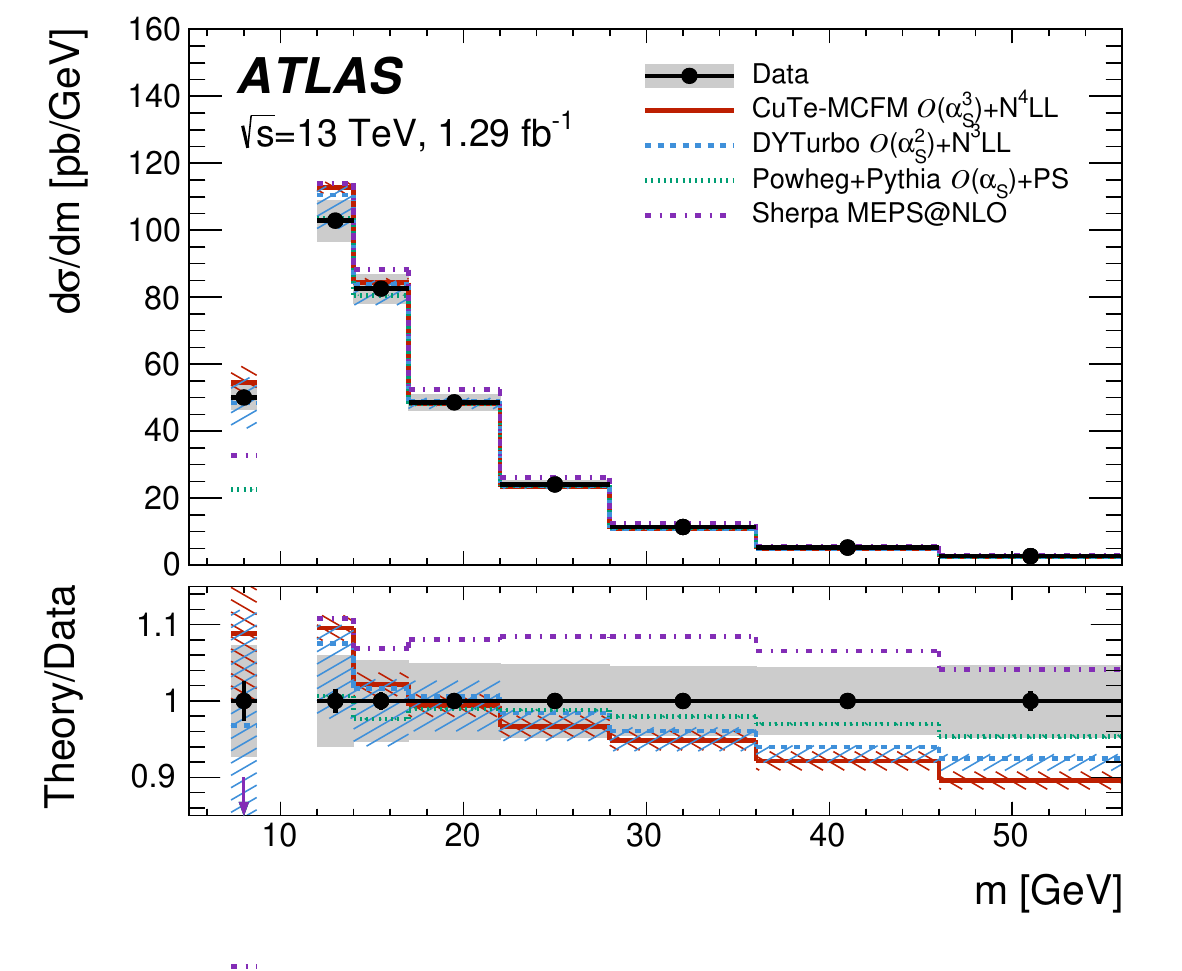}
\caption{Single-differential cross section in dimuon mass,
$\frac{d\sigma}{dm}$, for dimuon rapidity $|y|<2.4$, muons momentum $p_{\text{T}}^{\mu}>4.5$~\GeV and muons pseudorapidity $|\eta^{\mu}|<2.4$, compared to predictions from the \POWPY at $O(\alphas)$+PS, \SHERPA MEPS@NLO, \textsc{DYTurbo} at  $O(\alphas^2)$+N$^3$LL and \textsc{CuTe+MCFM} at $O(\alphas^3)$+N$^4$LL\@.  The resummed predictions use the MHST20 PDF set at NNLO and aN$^{3}$LO respectively. The lower panel shows the ratios of the predictions to data. For data, the error bars show the statistical uncertainty while the solid band is the sum in quadrature of statistical and systematic uncertainties. The dashed bands show the theoretical uncertainty in the predictions. The extended measurement in bin, $7.3<m<8.7$~\GeV, has an additional cut $p_{\text{T}}>10$~\GeV.}
\label{fig:dsdm}
\end{figure}

Figure~\ref{fig:dsdmdy} shows the double-differential cross section $\frac{d^2\sigma}{dm\, d|y|}$  as a function of the dimuon mass and rapidity. The measurement is compared with the predictions from \textsc{DYTurbo} at $O(\alphas^2)$+N$^3$LL and from \textsc{CuTe-MCFM} at $O(\alphas^3)$+N$^4$LL using the NNLO and aN$^{3}$LO MSHT20 PDF set respectively. The theoretical uncertainty band is also shown.
The compatibility between measurements and predictions obtained from \textsc{DYTurbo} using various PDF sets is investigated by computing the $\chi^2$ taking into account
the full correlation matrix of the measurement and of the PDF uncertainties. The scale uncertainties are not considered. The results are reported in Table~\ref{tab:chi2_PDFs}.
The $\chi^{2}$ for 42 data points ranges between 58.3 for the CT18 global fit and 48.0 for its CT18A variant, which includes ATLAS $W/Z$ 7 TeV data, corresponding to probabilities of 4.9\% and 24.1\%, respectively. The other PDF sets have similar levels of agreement. The $\chi^{2}$ per degree of freedom is also computed for predictions from \textsc{CuTe-MCFM} at $O(\alphas^3)$+N$^4$LL using the aN$^{3}$LO MSHT20 PDF set. The level of agreement with unfolded data is at the same level as in $O(\alphas^2)$+N$^3$LL predictions using the NNLO PDF set.

Figure~\ref{fig:dsdmdpt} shows the double-differential cross section $\frac{d^2\sigma}{dm\, dp_{\text{T}}}$  as a function of the dimuon mass and transverse momentum. The measurement is compared with  \POWPY MC.
Theory uncertainties are not considered. %
The $p_{\text{T}}$ distribution in data is significantly harder than the prediction, showing more than a factor two excess in the tails. This is understood as the effect of missing higher orders in \POWPY, which is $O(\alphas)$. As explained in Section~\ref{sub:measurement}, this discrepancy was corrected in the MC samples used for data unfolding.
The measurement is also compared with the \SHERPA[2.2.1] MC. Sherpa describes the shape of the $p_{\text{T}}$ distribution significantly better than \POWPY in all mass bins, including the $p_{\text{T}}$ tail. The improved description is attributed to the higher-multiplicity ME, which model hard QCD radiation better than the \POWPY calculation, where the tail is modelled at LO QCD and the parton shower. Residual differences of up to 30\% remain at low $p_{\text{T}}$ in the lowest invariant mass bins.
\begin{figure}[p]
\centering
\includegraphics[width=0.35\columnwidth]{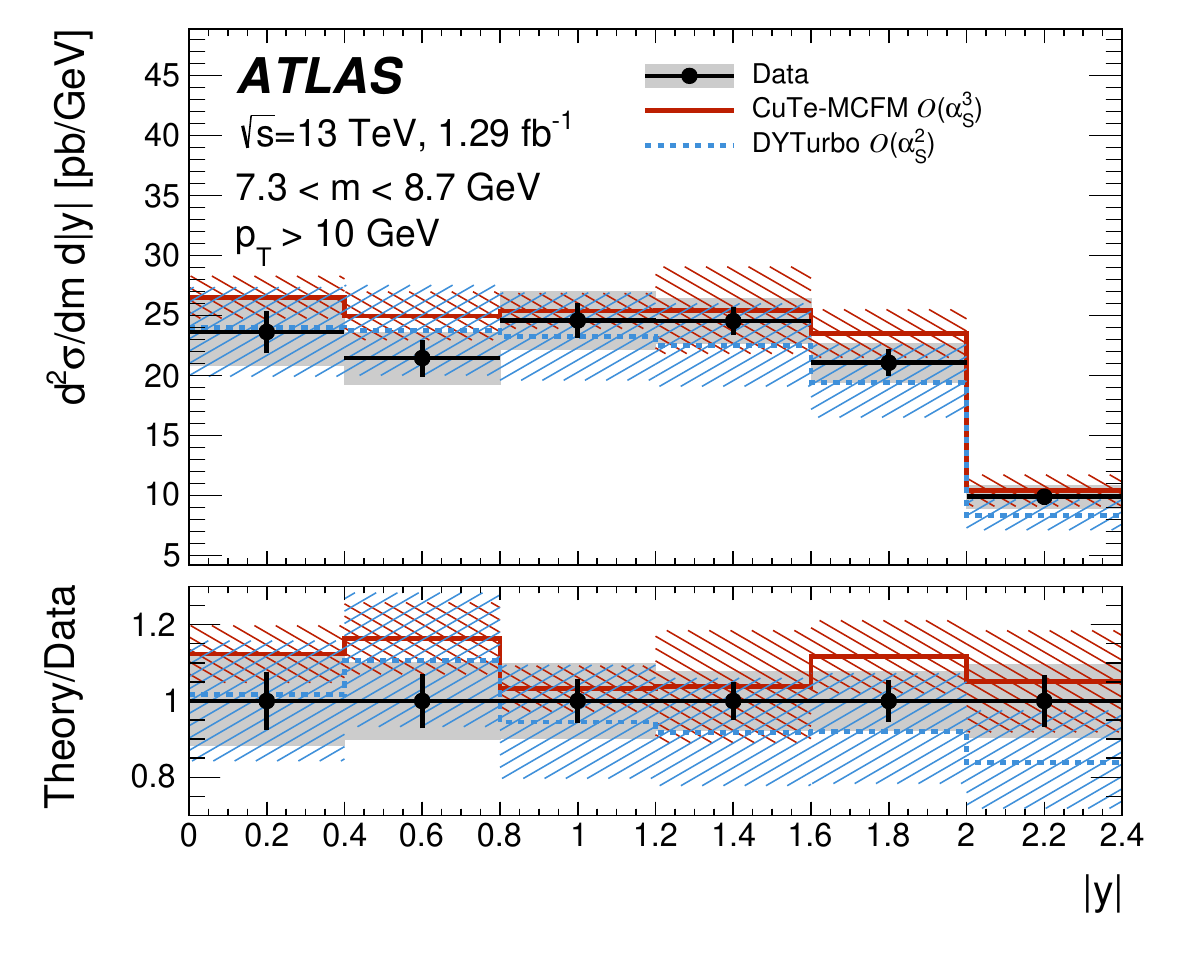}
\includegraphics[width=0.35\columnwidth]{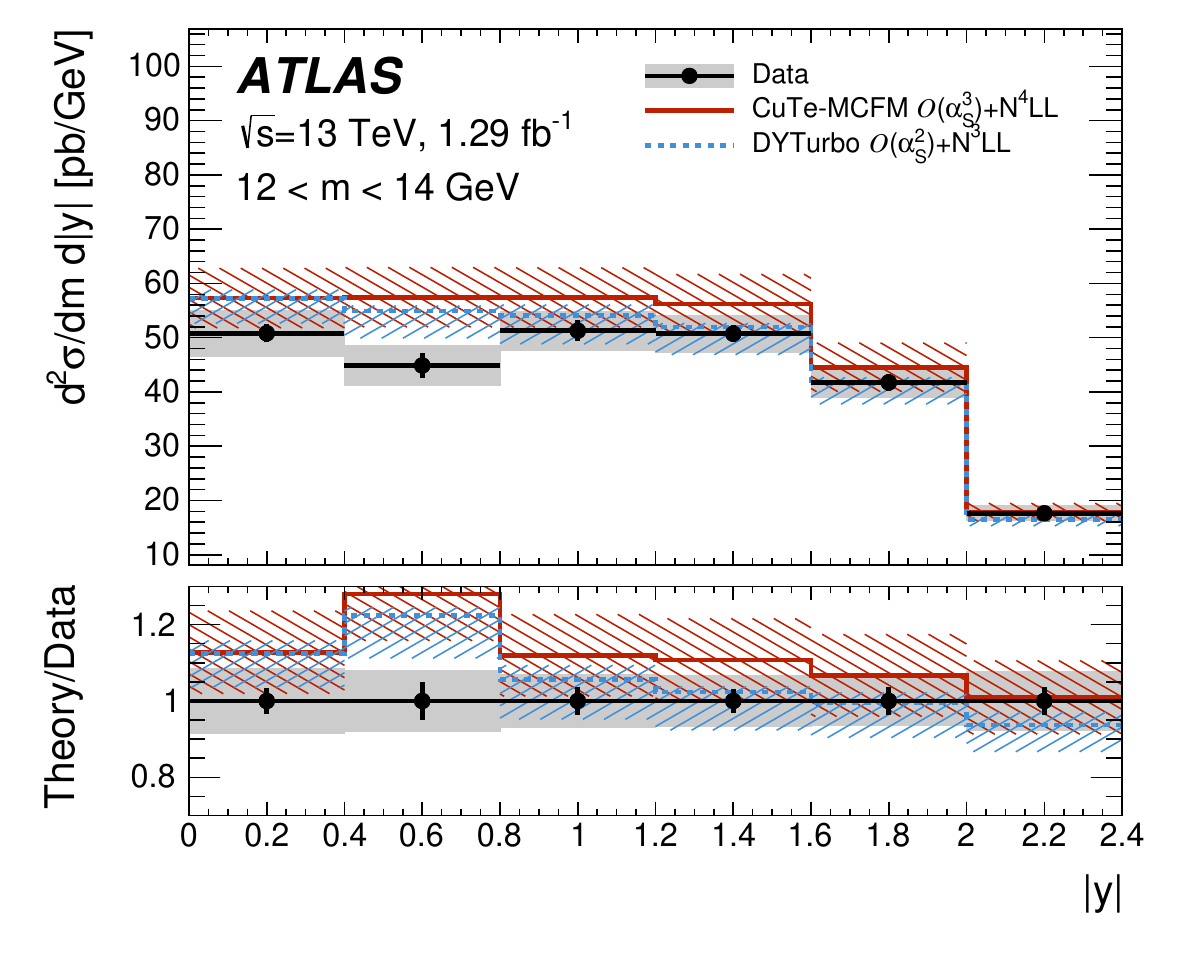}\\
\includegraphics[width=0.35\columnwidth]{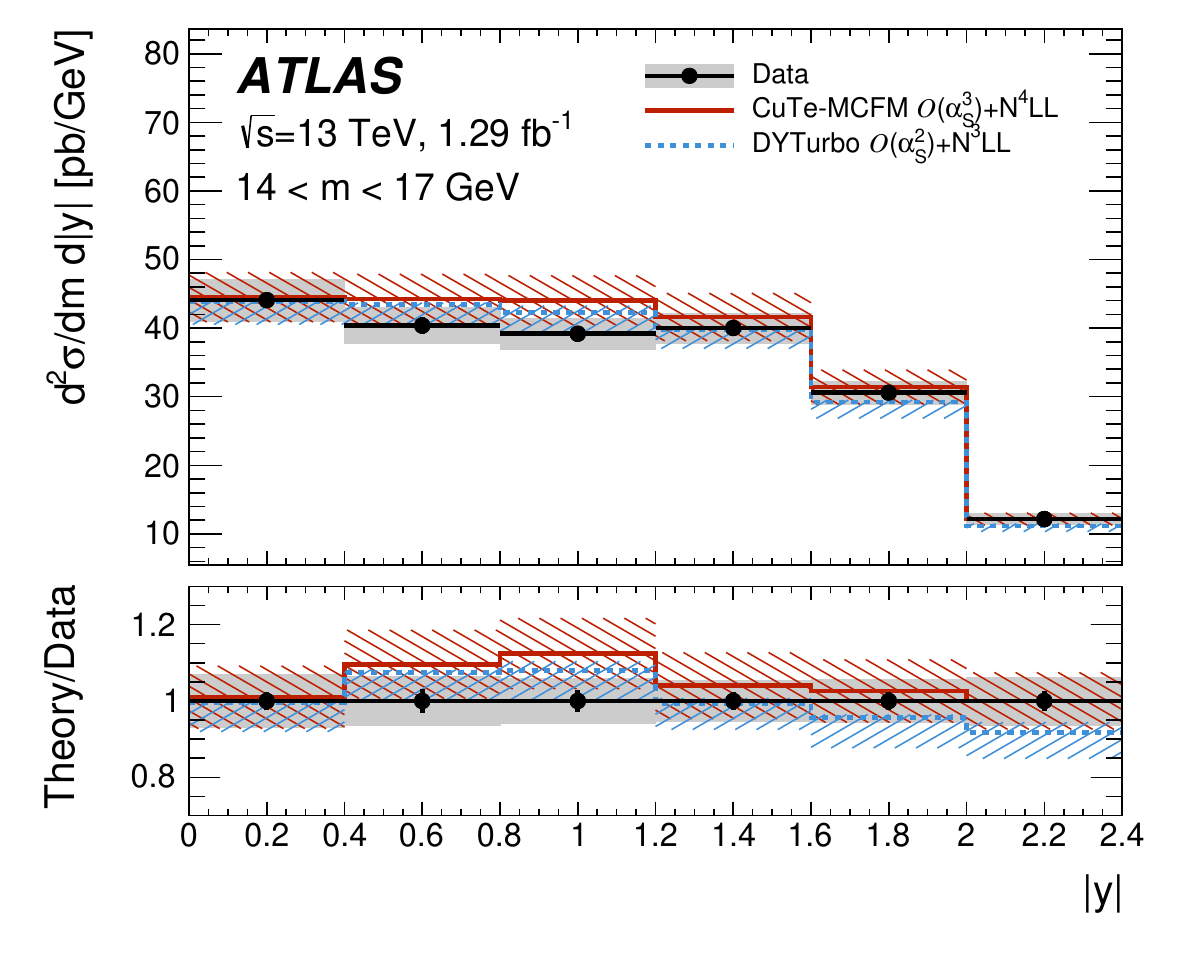}
\includegraphics[width=0.35\columnwidth]{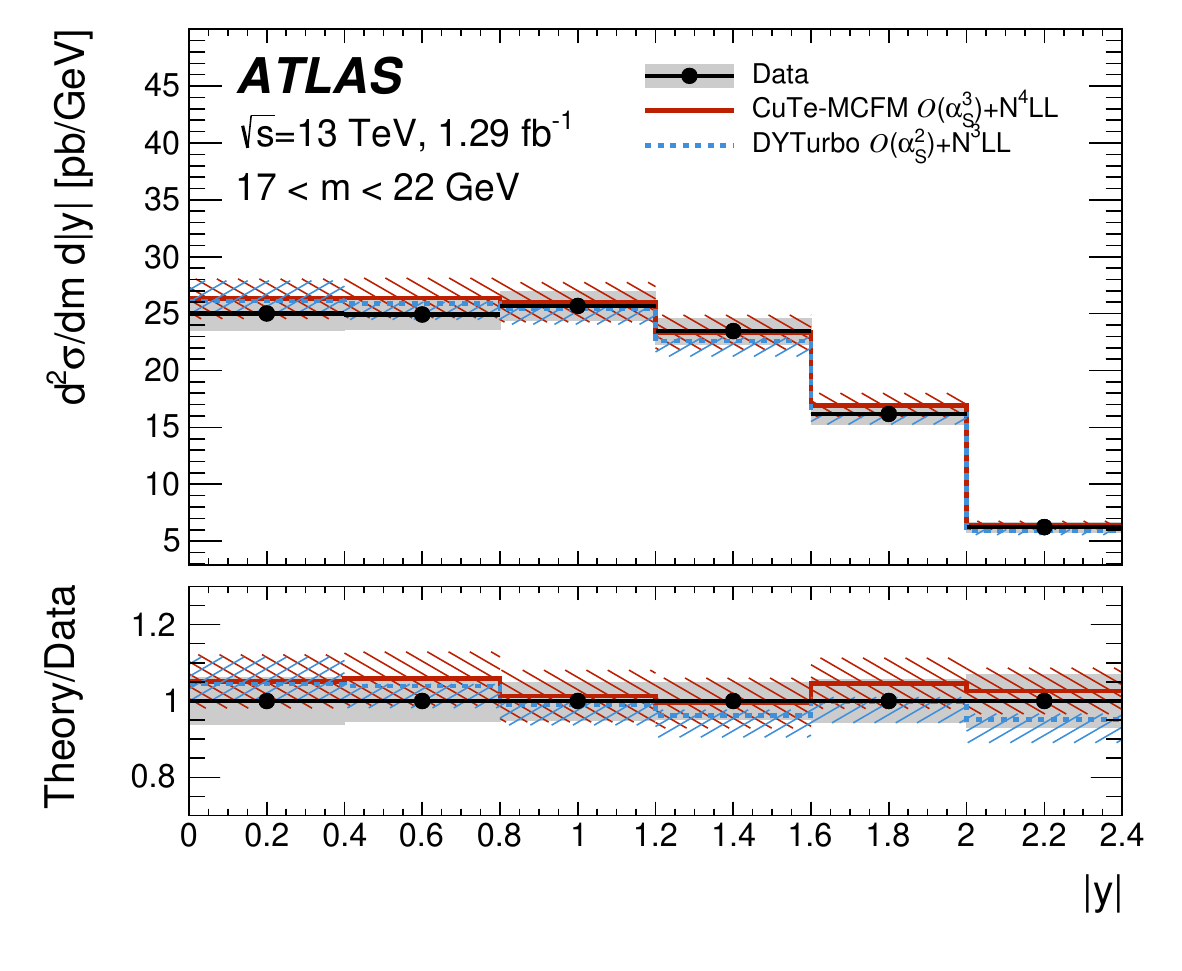}\\
\includegraphics[width=0.35\columnwidth]{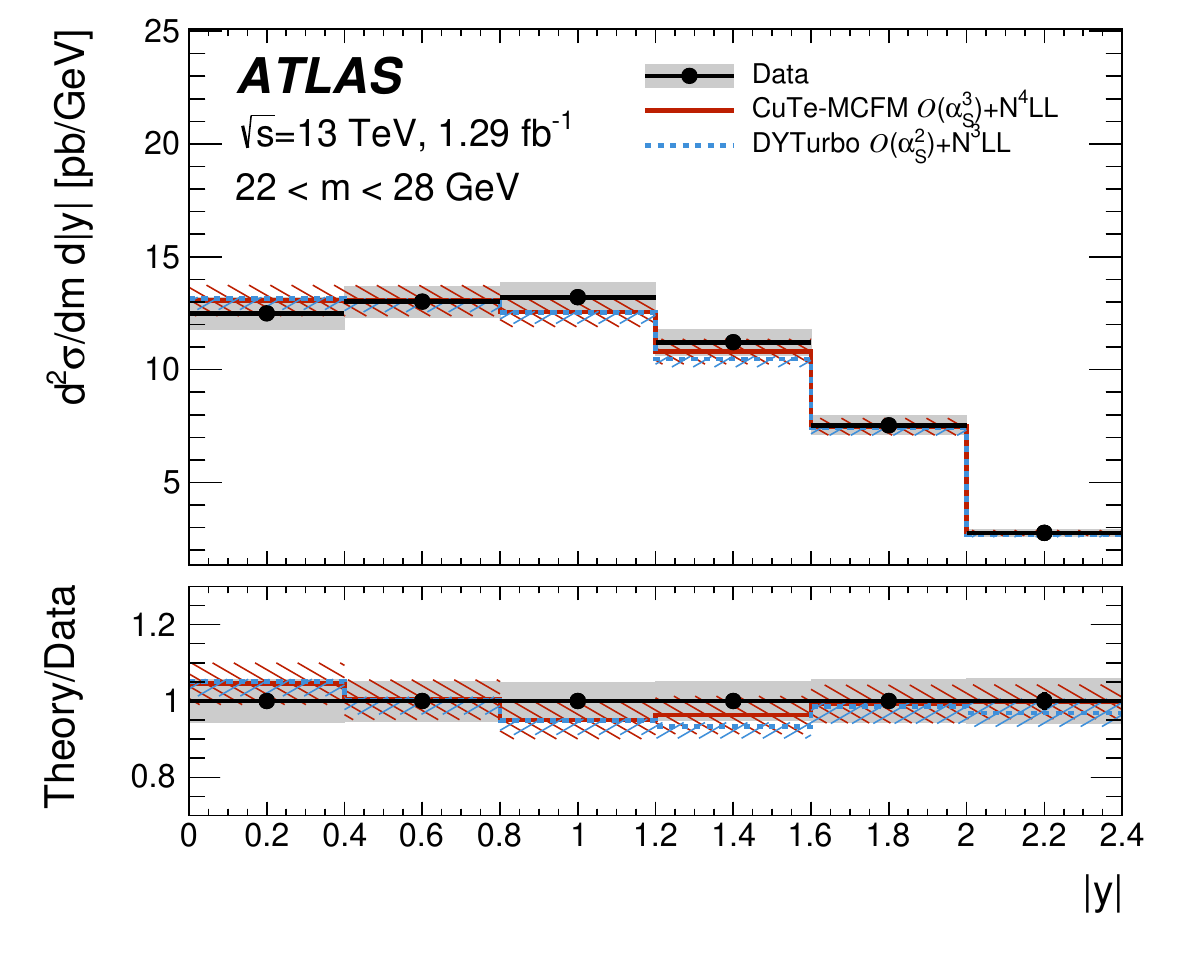}
\includegraphics[width=0.35\columnwidth]{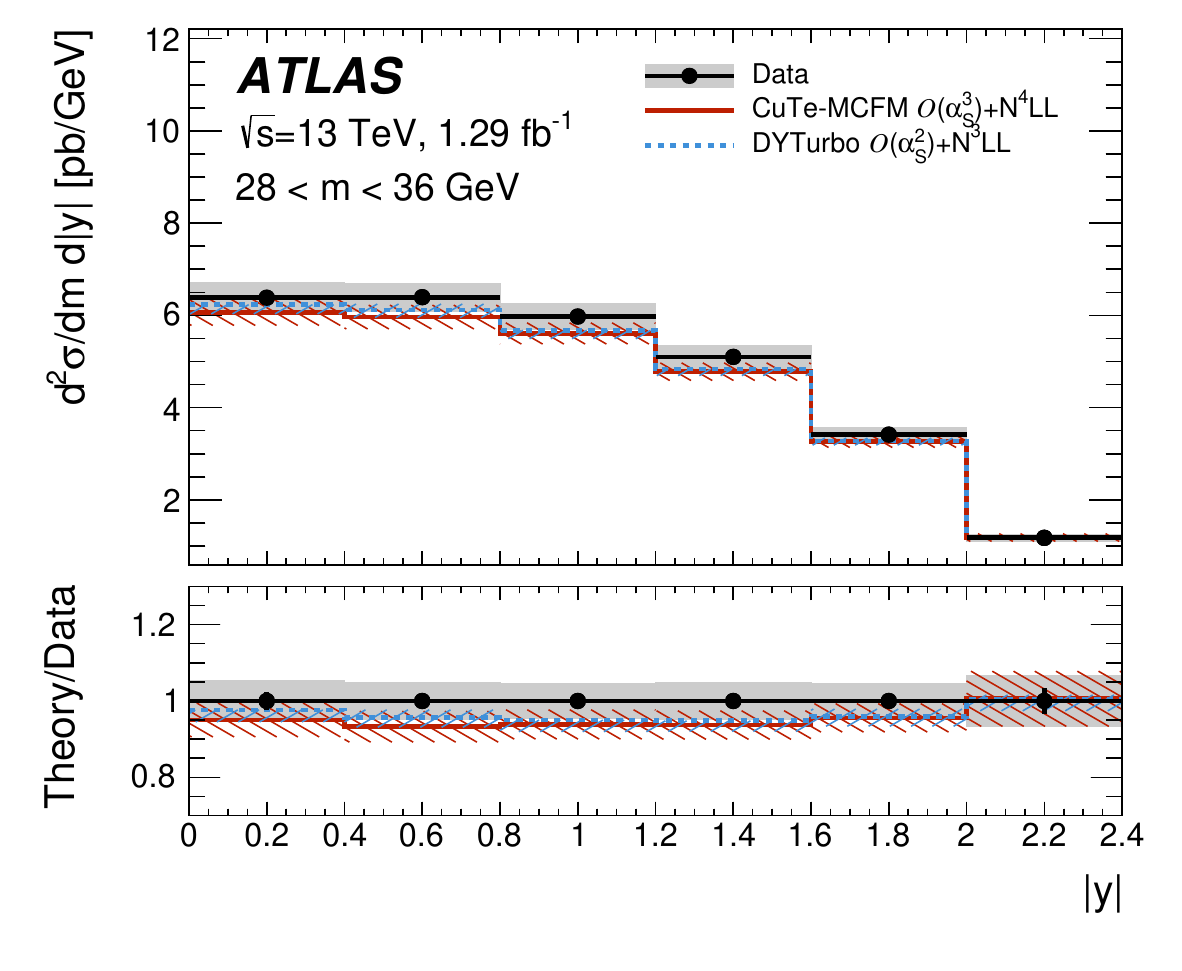}\\
\includegraphics[width=0.35\columnwidth]{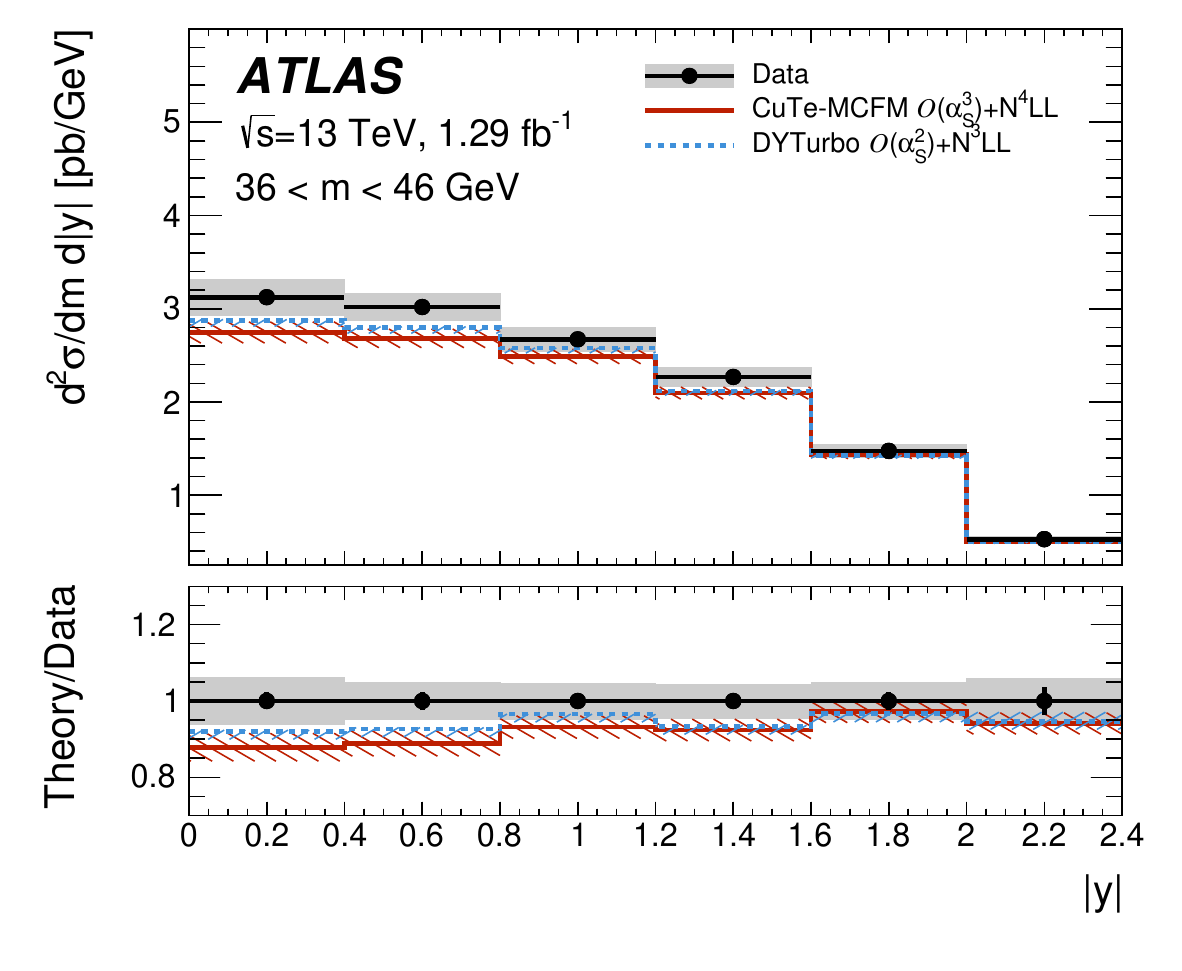}
\includegraphics[width=0.35\columnwidth]{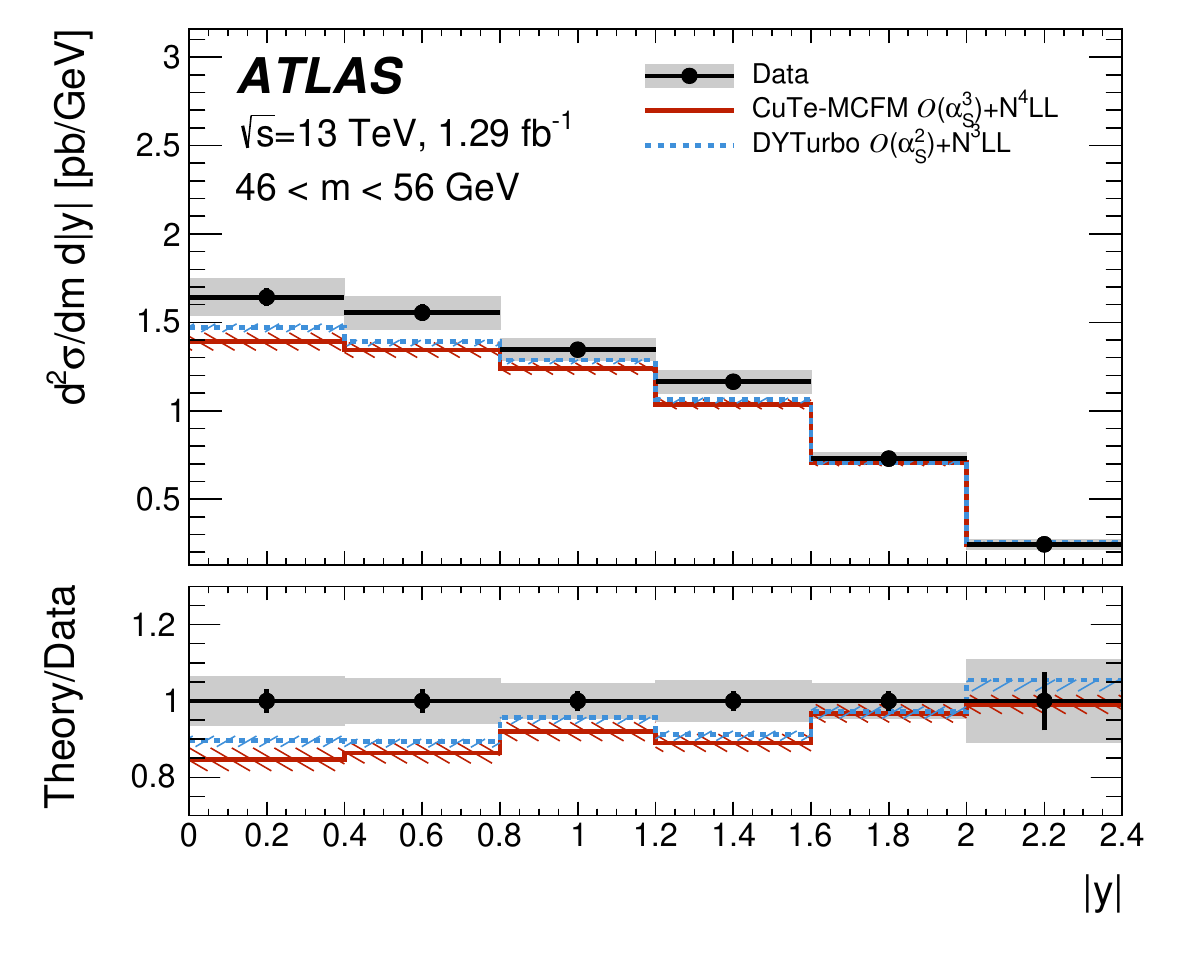}
\caption{Double-differential cross section in dimuon mass and rapidity
$\frac{d^2\sigma}{dm\, d|y|}$, for $|y|<2.4$, muons transverse momentum $p_{\text{T}}^{\mu}>4.5$~\GeV and muons pseudorapidity $|\eta^{\mu}|<2.4$, compared with predictions from the \textsc{DYTurbo} at $O(\alphas^2)$+N$^3$LL and from \textsc{CuTe-MCFM} at $O(\alphas^3)$+N$^4$LL using the NNLO and aN$^{3}$LO MSHT20 PDF set respectively. The lower insert shows the prediction/data ratio. The error bars show the statistical uncertainty while the solid band is the sum in quadrature of statistical and systematic uncertainties. The dashed band shows the theoretical uncertainty on the predictions. %
For the extended measurement in the mass bin, $7.3<m<8.7$~\GeV with an additional cut $p_{\text{T}}>10$~\GeV, only fixed order predictions were available.
}
\label{fig:dsdmdy}
\end{figure}
\begin{table}[H]
\centering
\caption{Compatibility between $\frac{d^{2}\sigma}{dmdy}$ measurements and predictions obtained from \textsc{DYTurbo} using different PDF sets. The $\chi^{2}$ values are calculated for 42 data points, using the total measurement uncertainties and the PDF uncertainties in the predictions. The uncertainties from CT18 and CT18A are rescaled from 95\% to 68\% confidence level.}
\begin{tabular}{l|c}
\toprule
PDF sets  & Total $\chi^{2}$\\
\midrule
CT18~\cite{Hou:2019efy} & 58.3\\
CT18A~\cite{Hou:2019efy} & 48.0\\
MSHT20~\cite{Bailey:2020ooq} & 53.2\\
MSHT20an3lo~\cite{Cridge:2025oel} & 52.5\\
NNPDF40~\cite{Ball:2021leu} & 49.7\\
NNPDF40an3lo~\cite{NNPDF:2024nan} & 52.8\\
PDF4LHC21~\cite{Ball:2022oua} & 54.7\\
ATLASpdf21 (T=3)~\cite{STDM-2020-32} & 51.4\\
ABMP16 (5FS, $\alpha_{s} = 0.118$)~\cite{Alekhin:2017kpj} & 55.5\\
\bottomrule
\end{tabular}
\label{tab:chi2_PDFs}
\end{table}

\begin{figure}[p]
\centering
\includegraphics[width=0.35\columnwidth]{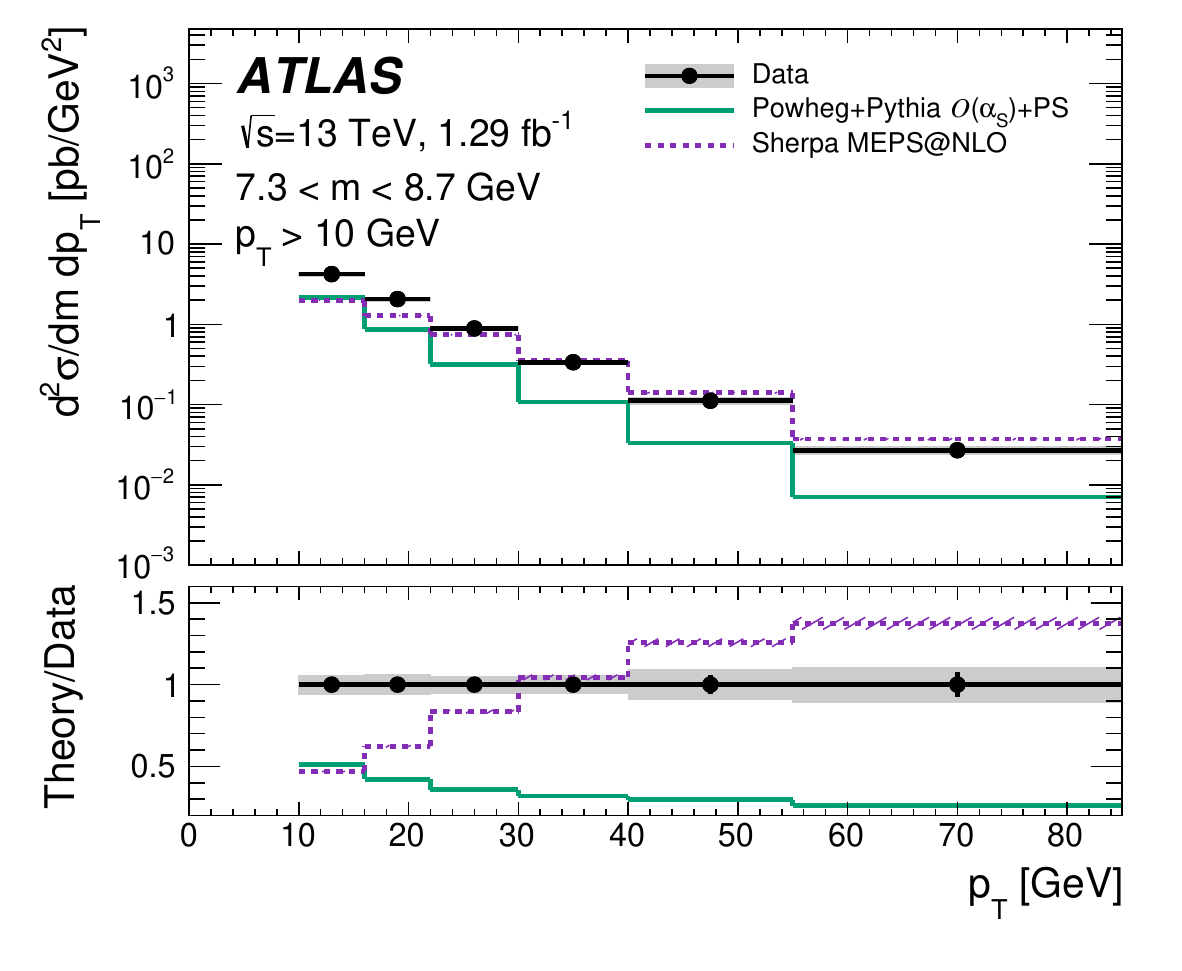}
\includegraphics[width=0.35\columnwidth]{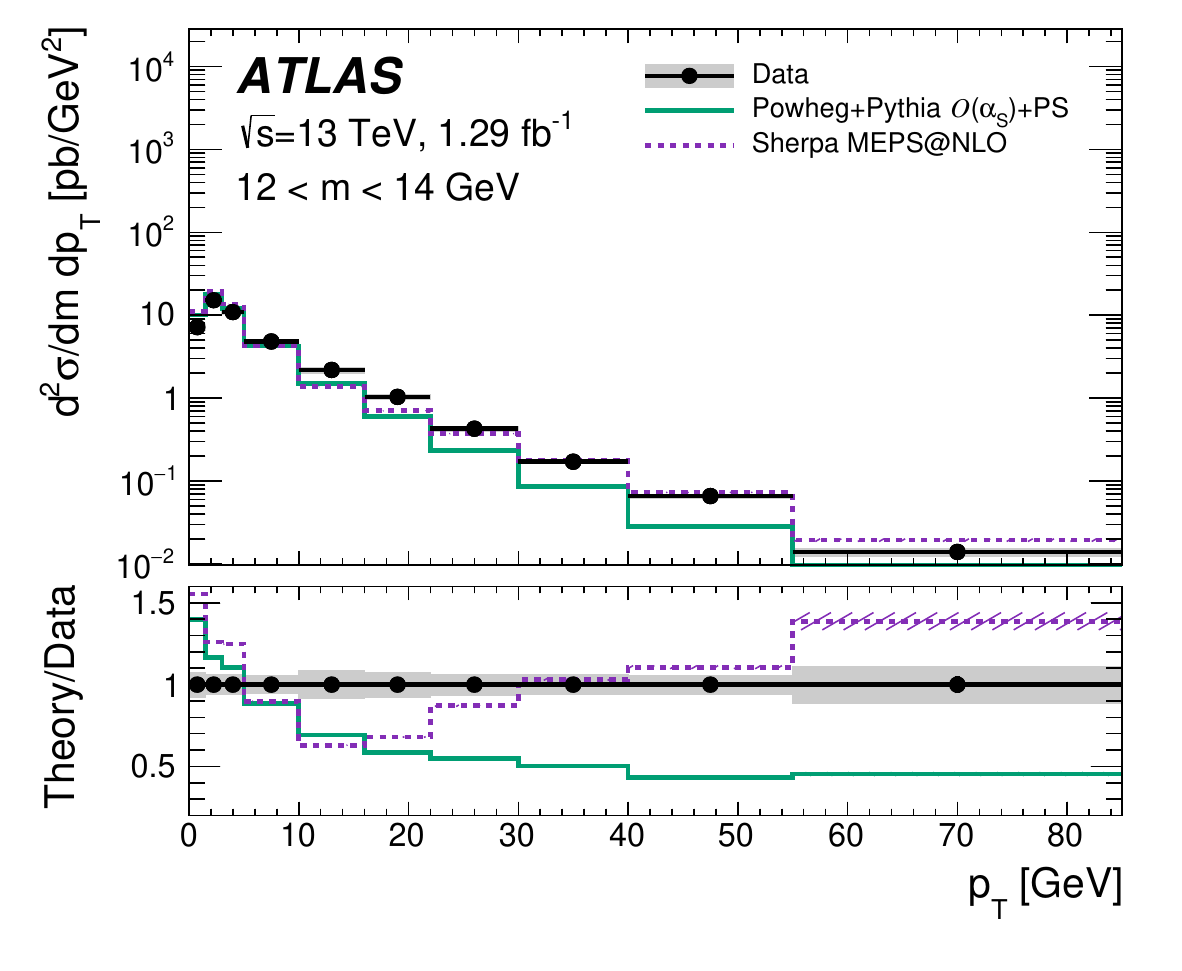}\\
\includegraphics[width=0.35\columnwidth]{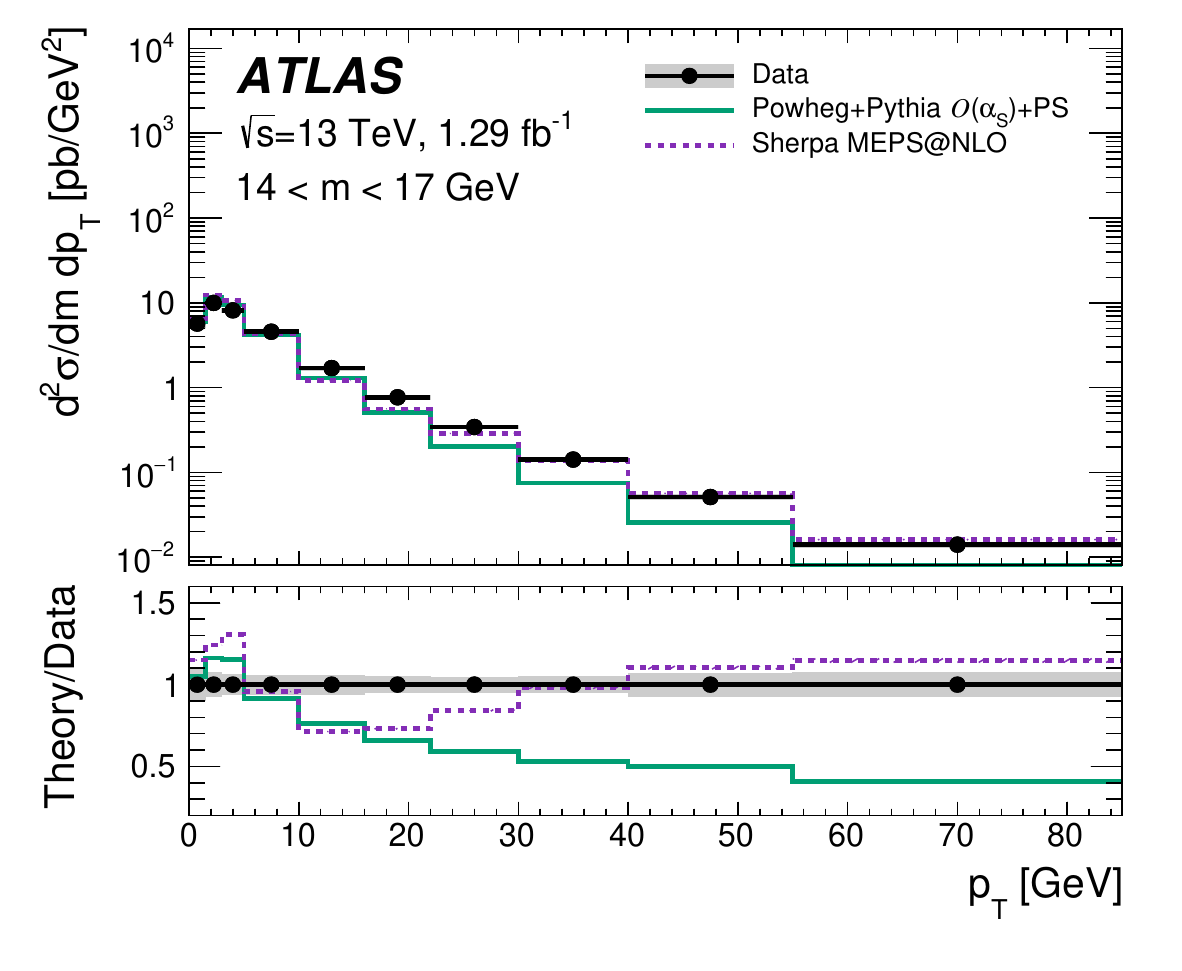}
\includegraphics[width=0.35\columnwidth]{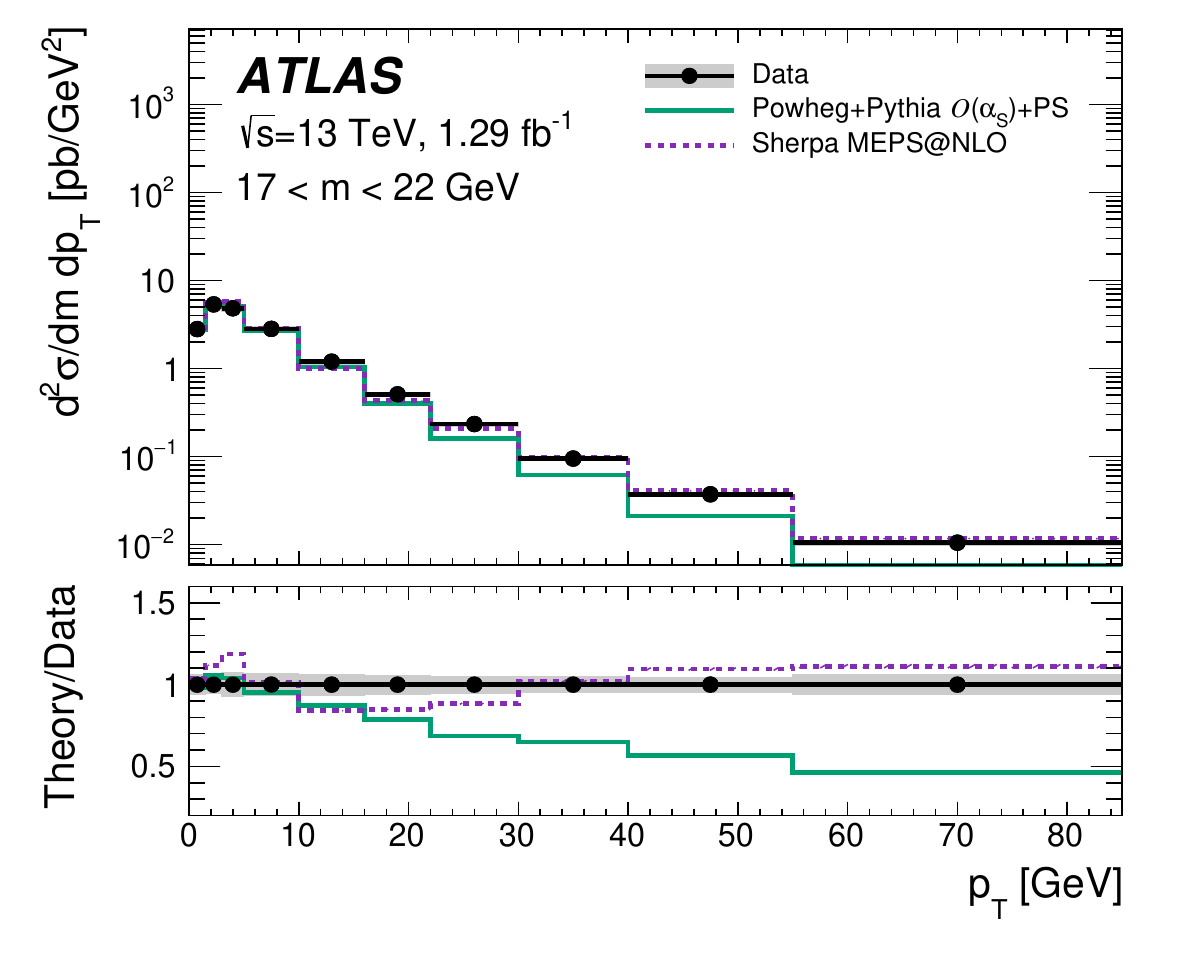}\\
\includegraphics[width=0.35\columnwidth]{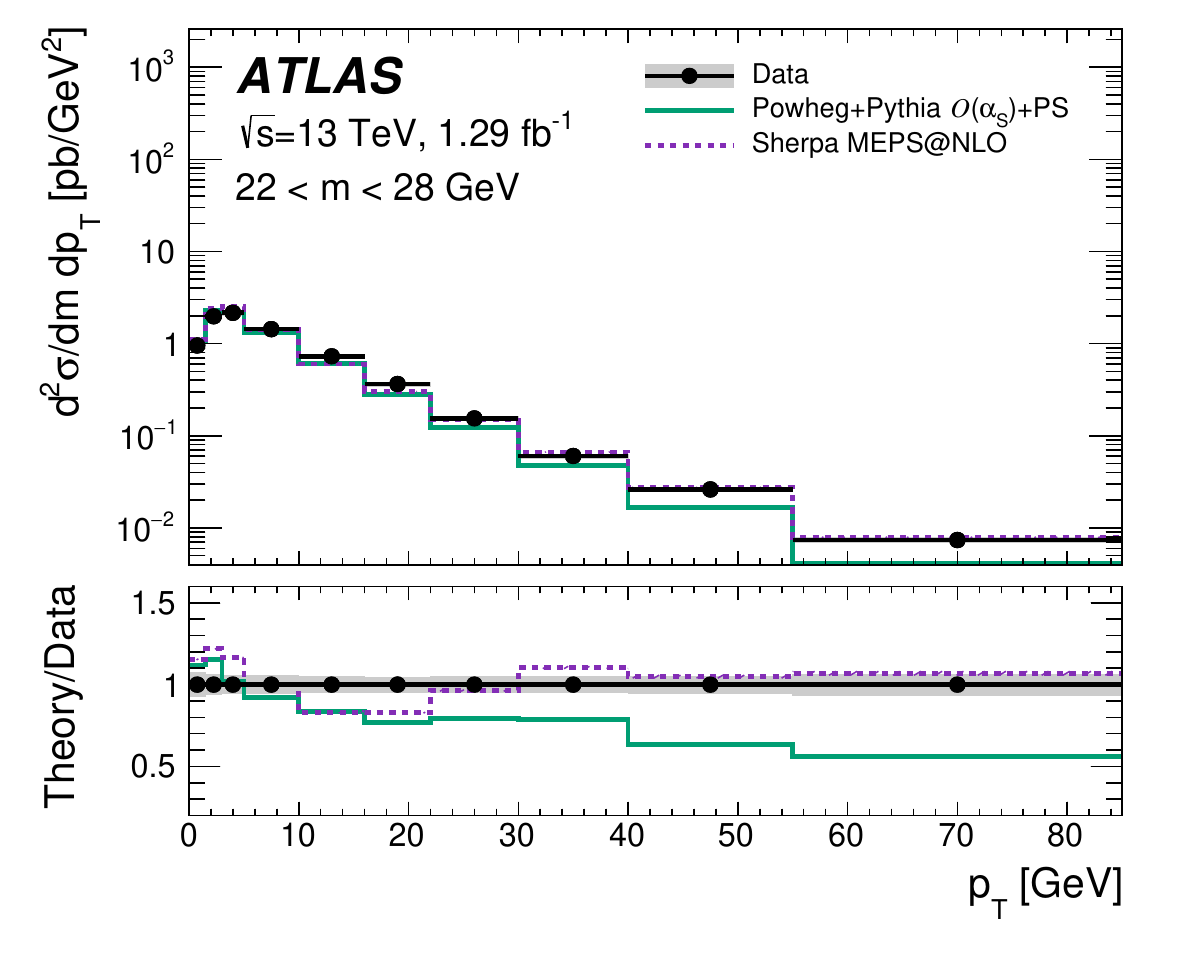}
\includegraphics[width=0.35\columnwidth]{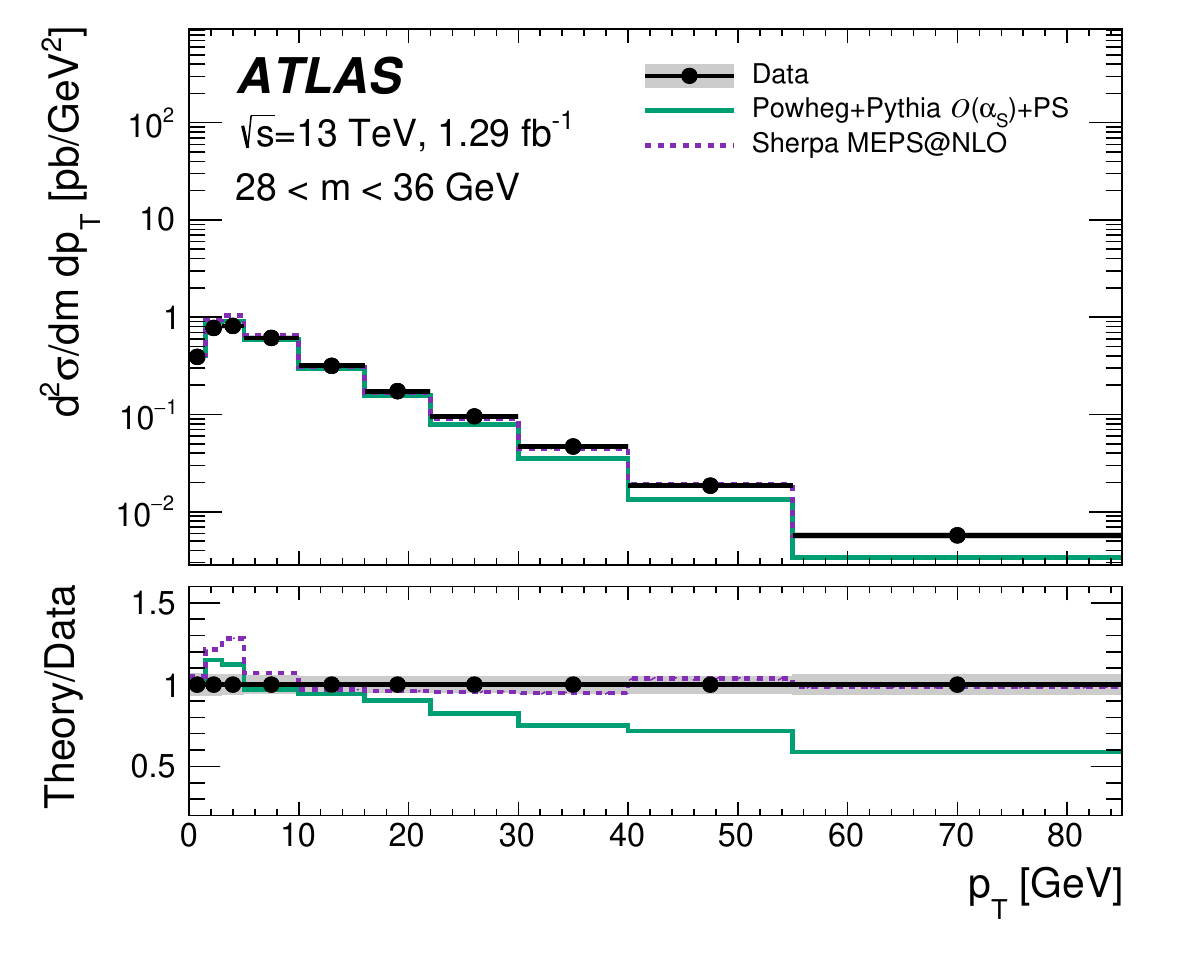}\\
\includegraphics[width=0.35\columnwidth]{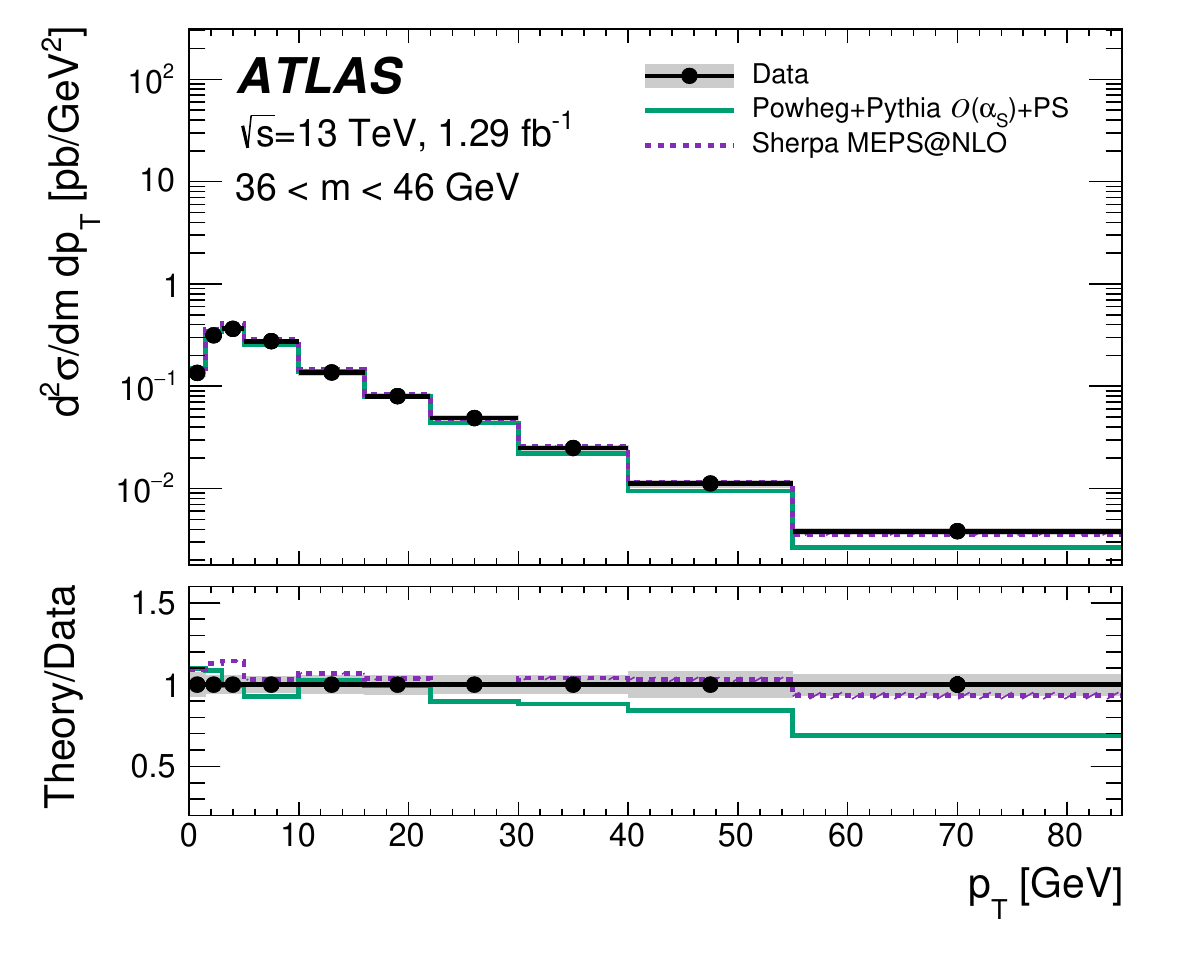}
\includegraphics[width=0.35\columnwidth]{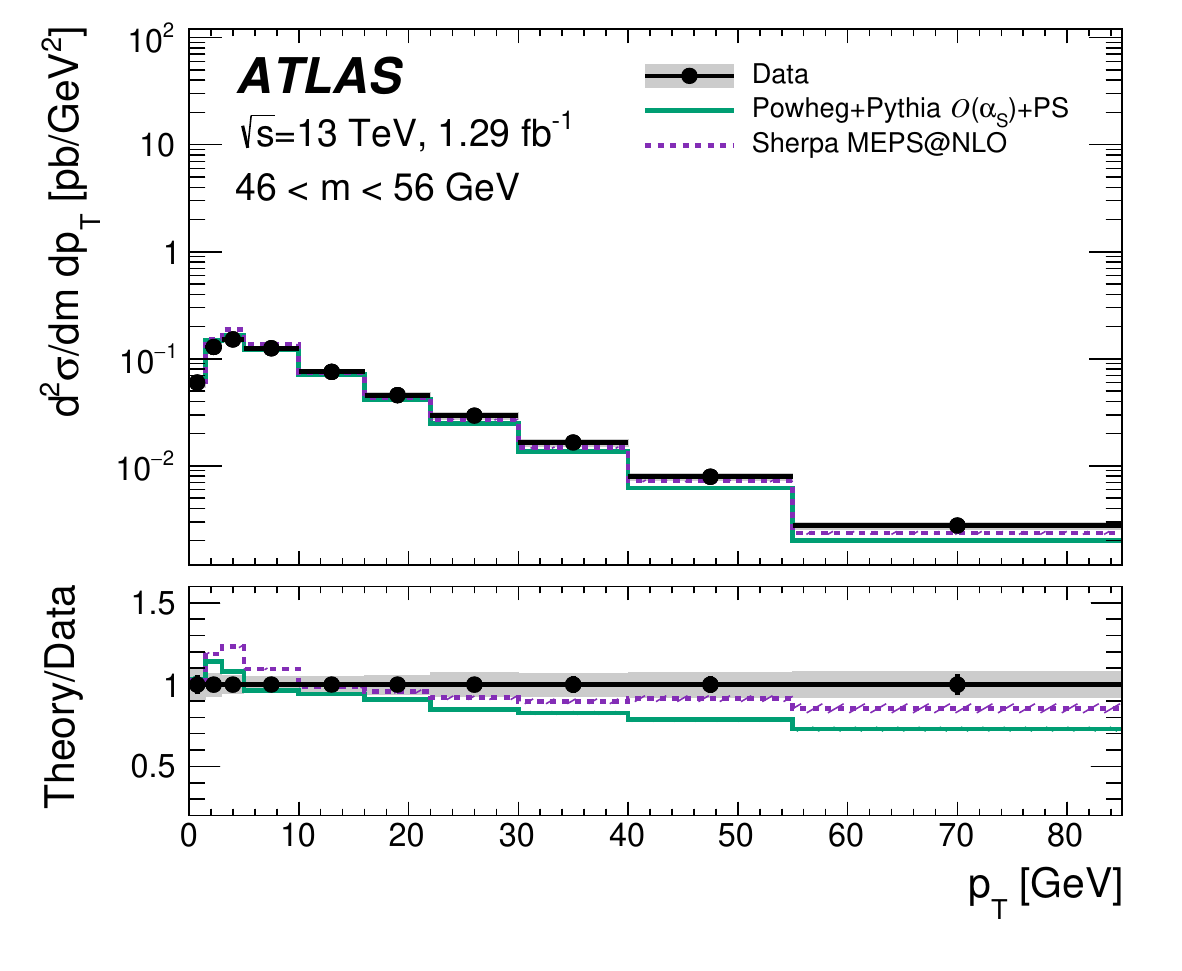}
\caption{Double-differential cross section in dimuon mass and transverse momentum
$\frac{d^2\sigma}{dm\, dp_{\text{T}}}$, for dimuon rapidity $|y|<2.4$, muon transverse momentum $p_{\text{T}}^{\mu}>4.5$~\GeV and muon pseudorapidity $|\eta^{\mu}|<2.4$, compared to \POWPY and \SHERPA predictions. The lower insert shows the prediction/data ratio. The error bars show the statistical uncertainty while the solid band is the sum in quadrature of statistical and systematic uncertainties.
}
\label{fig:dsdmdpt}
\end{figure}
\begin{figure}[p]
\centering
\includegraphics[width=0.35\columnwidth]{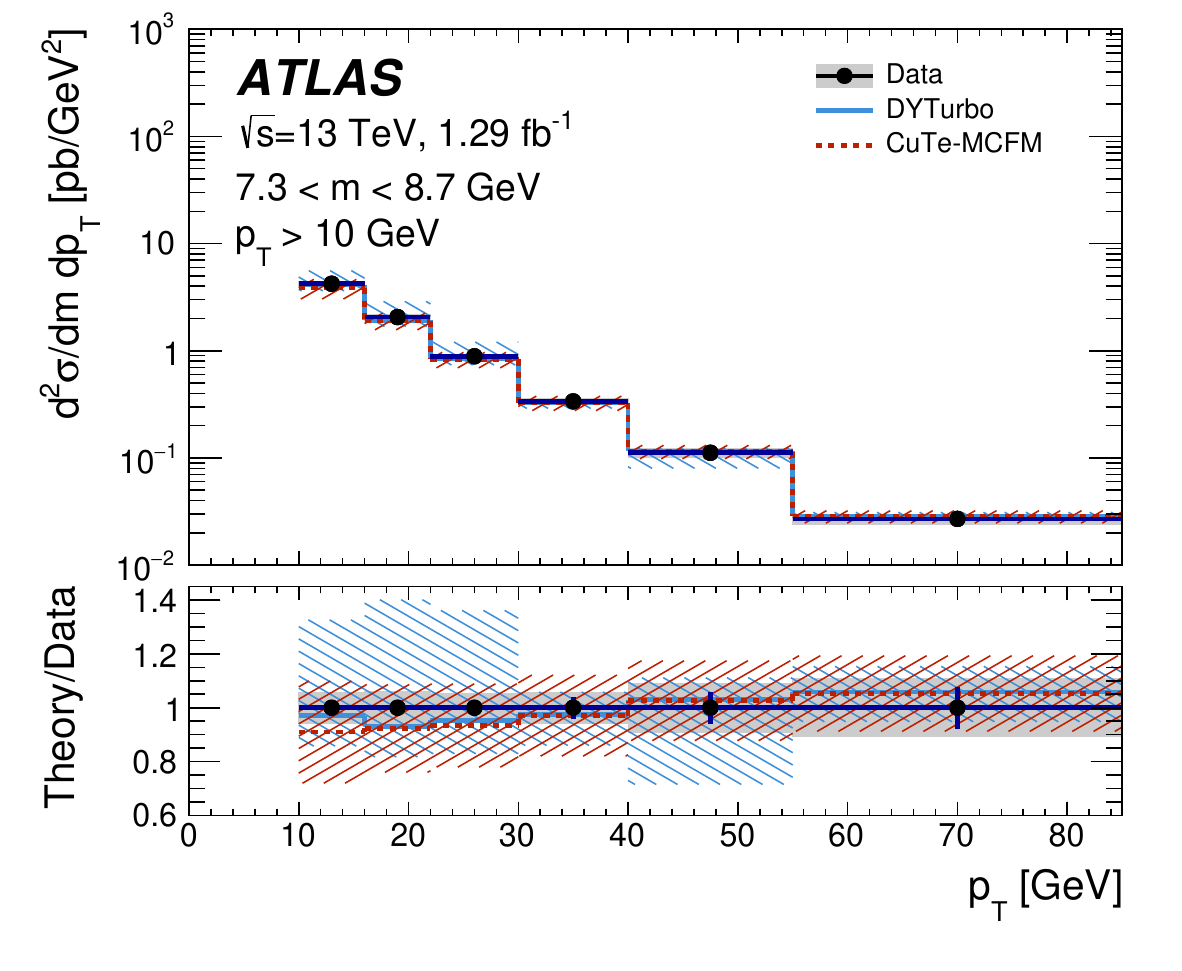}
\includegraphics[width=0.35\columnwidth]{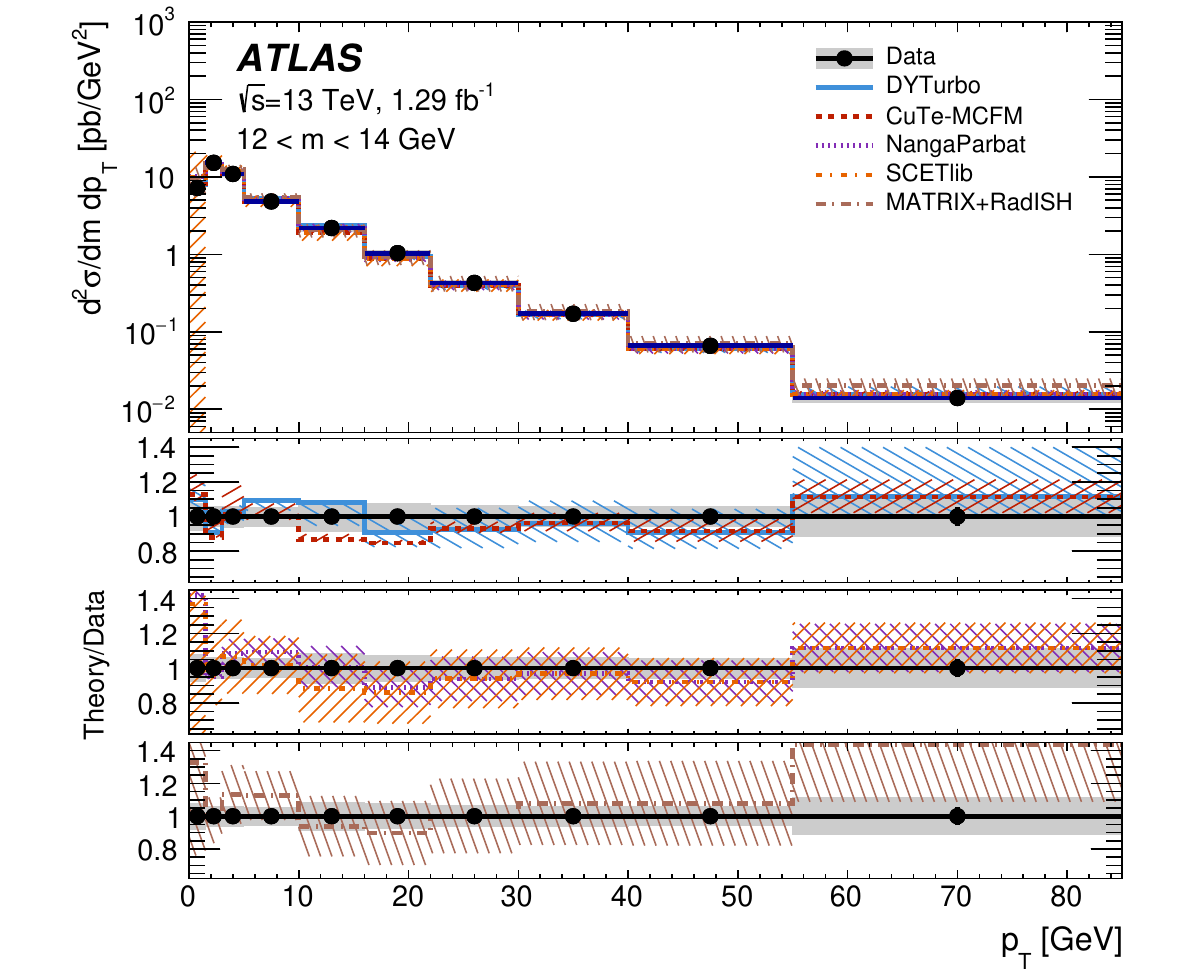}\\
\includegraphics[width=0.35\columnwidth]{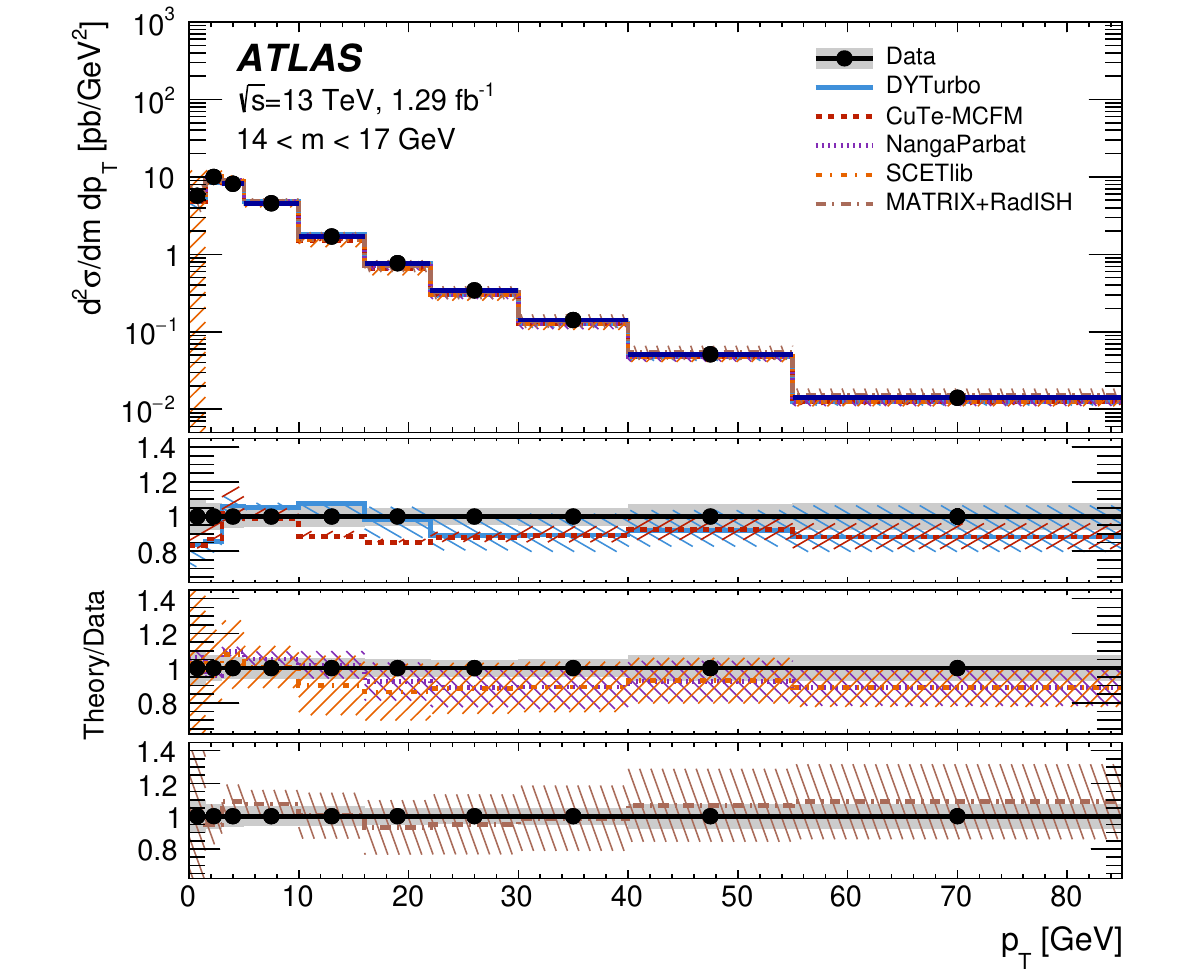}
\includegraphics[width=0.35\columnwidth]{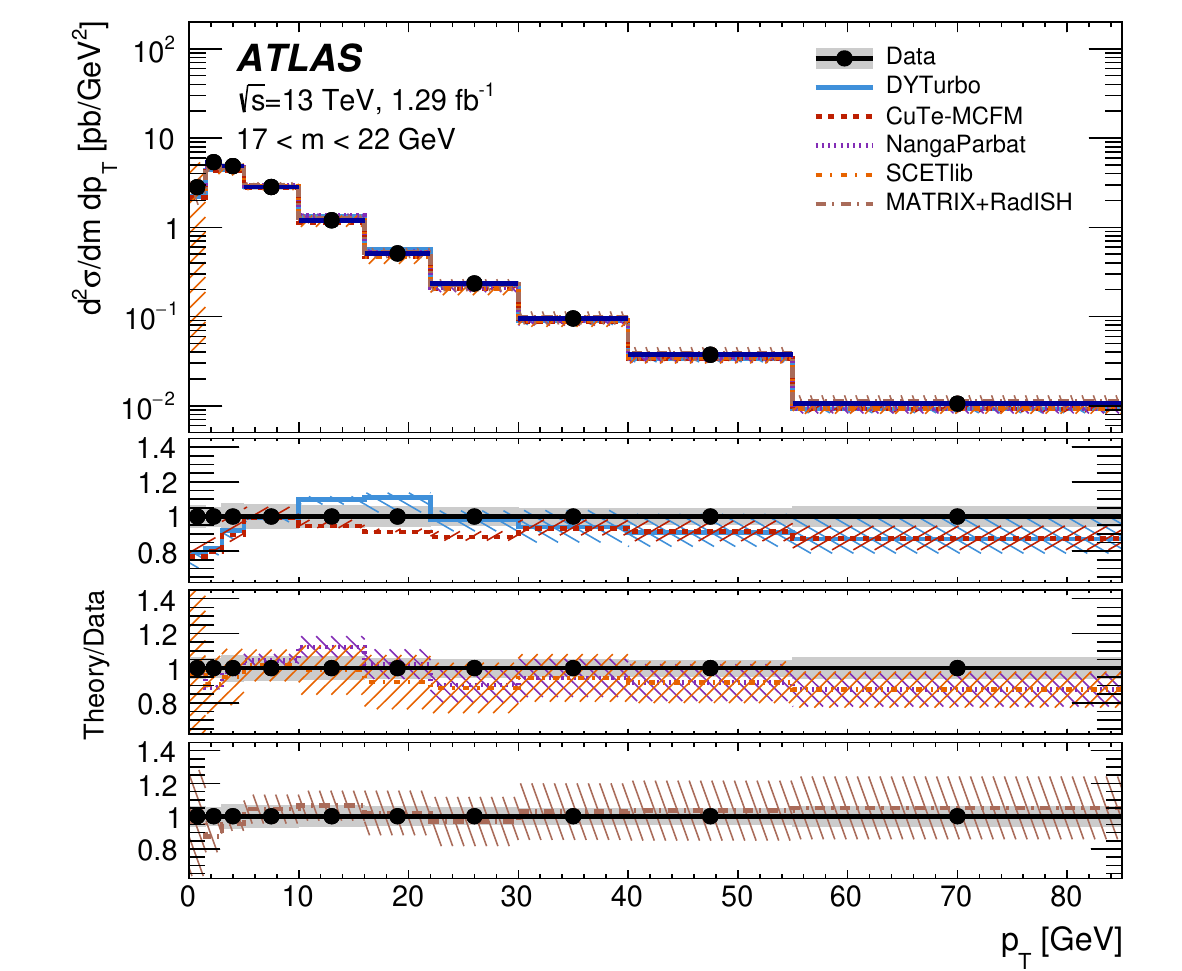}\\
\includegraphics[width=0.35\columnwidth]{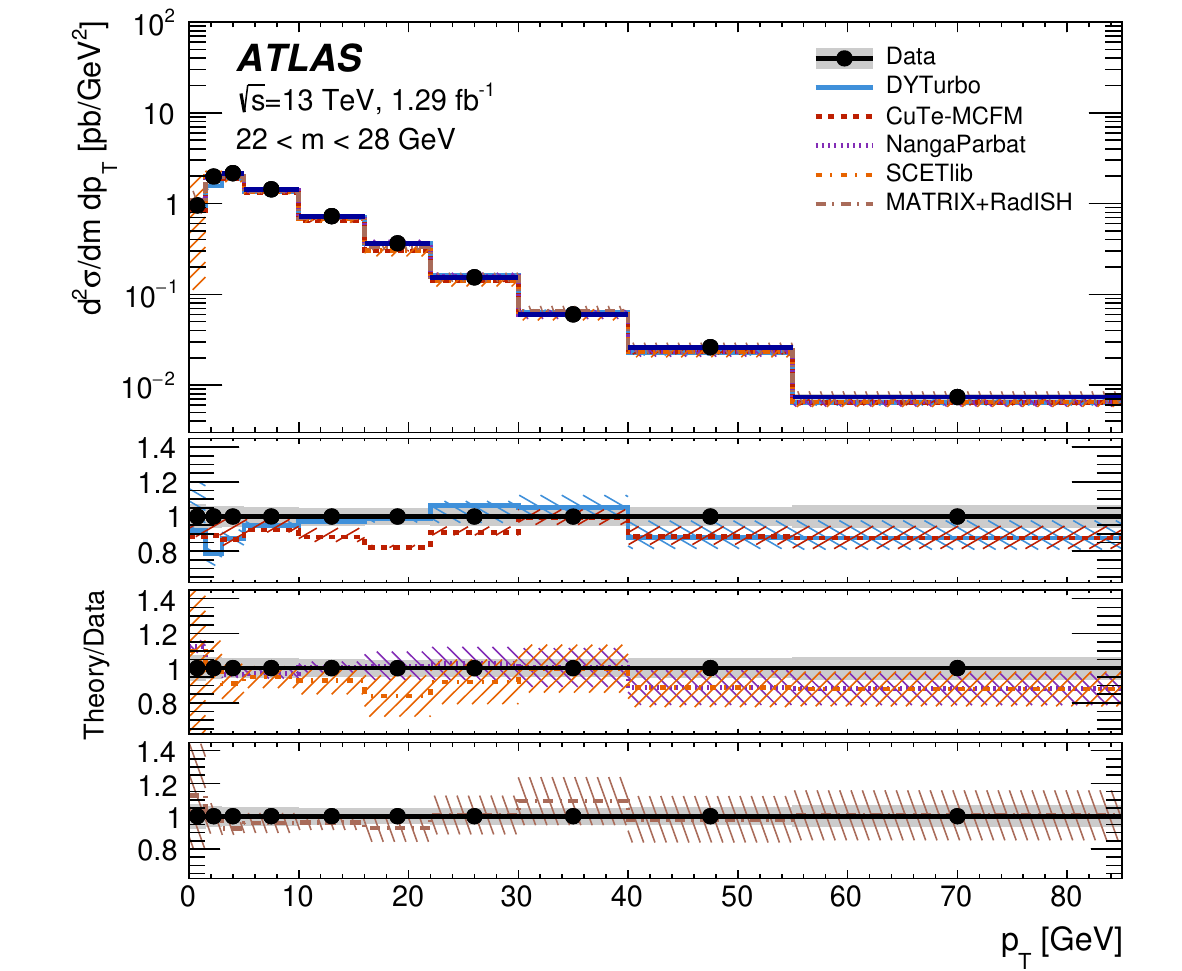}
\includegraphics[width=0.35\columnwidth]{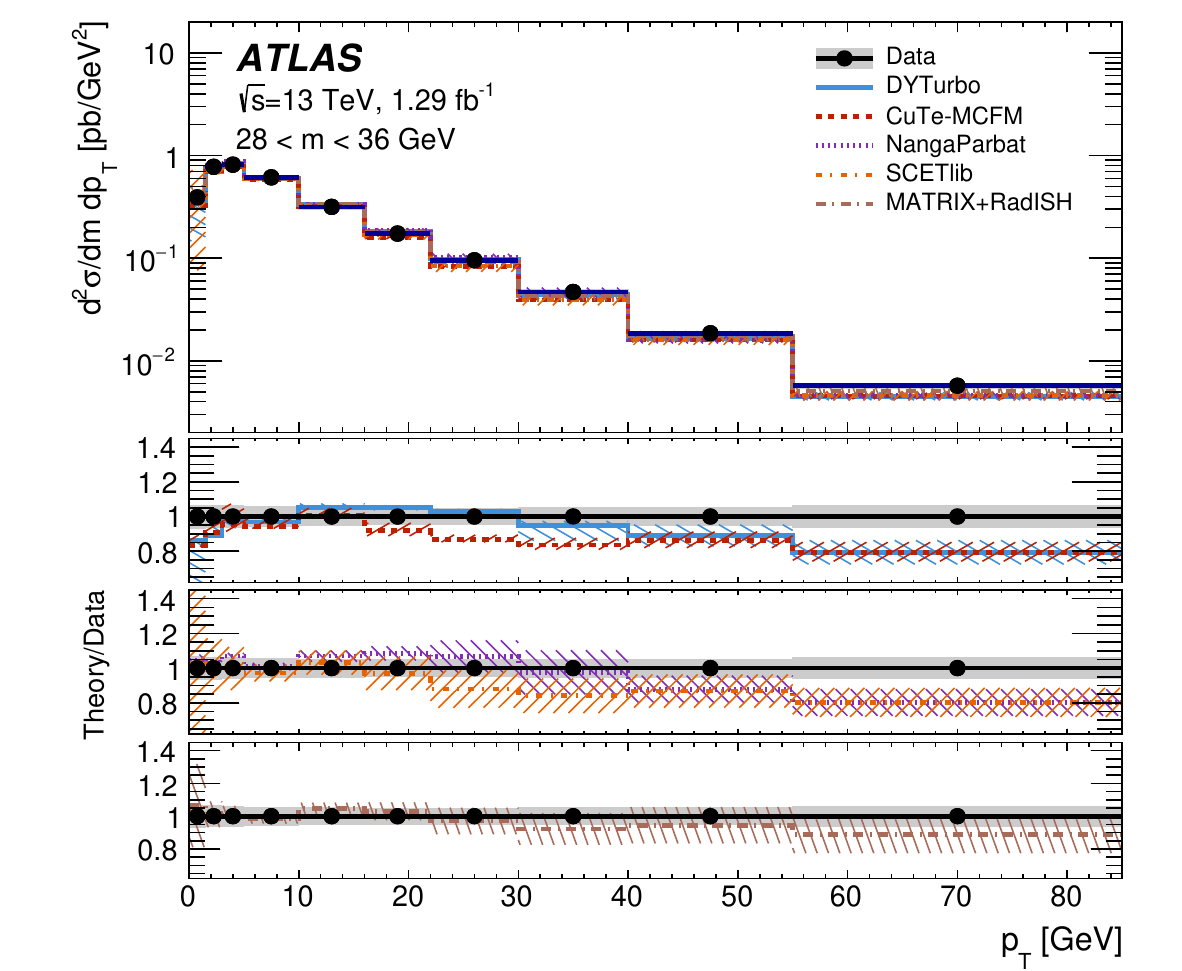}\\
\includegraphics[width=0.35\columnwidth]{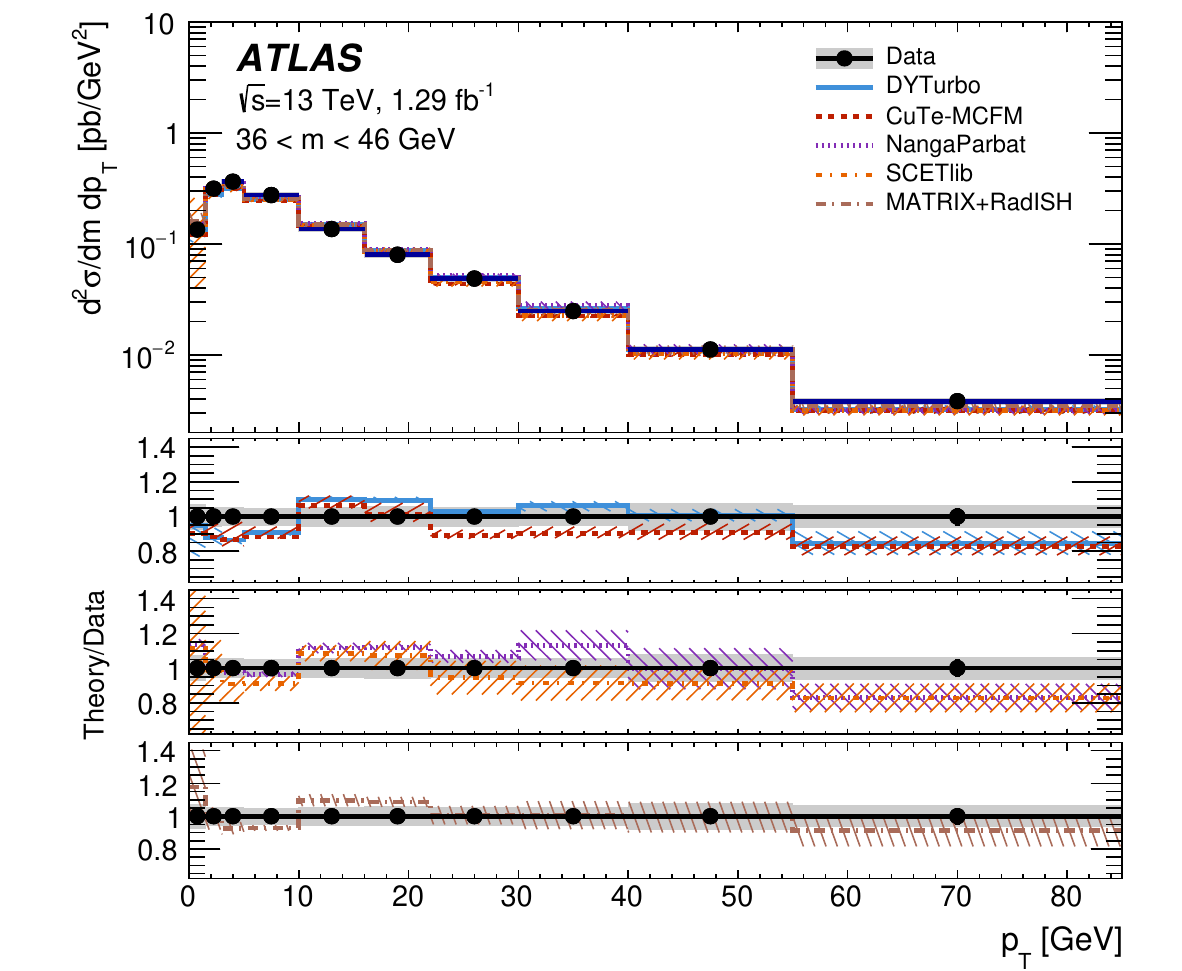}
\includegraphics[width=0.35\columnwidth]{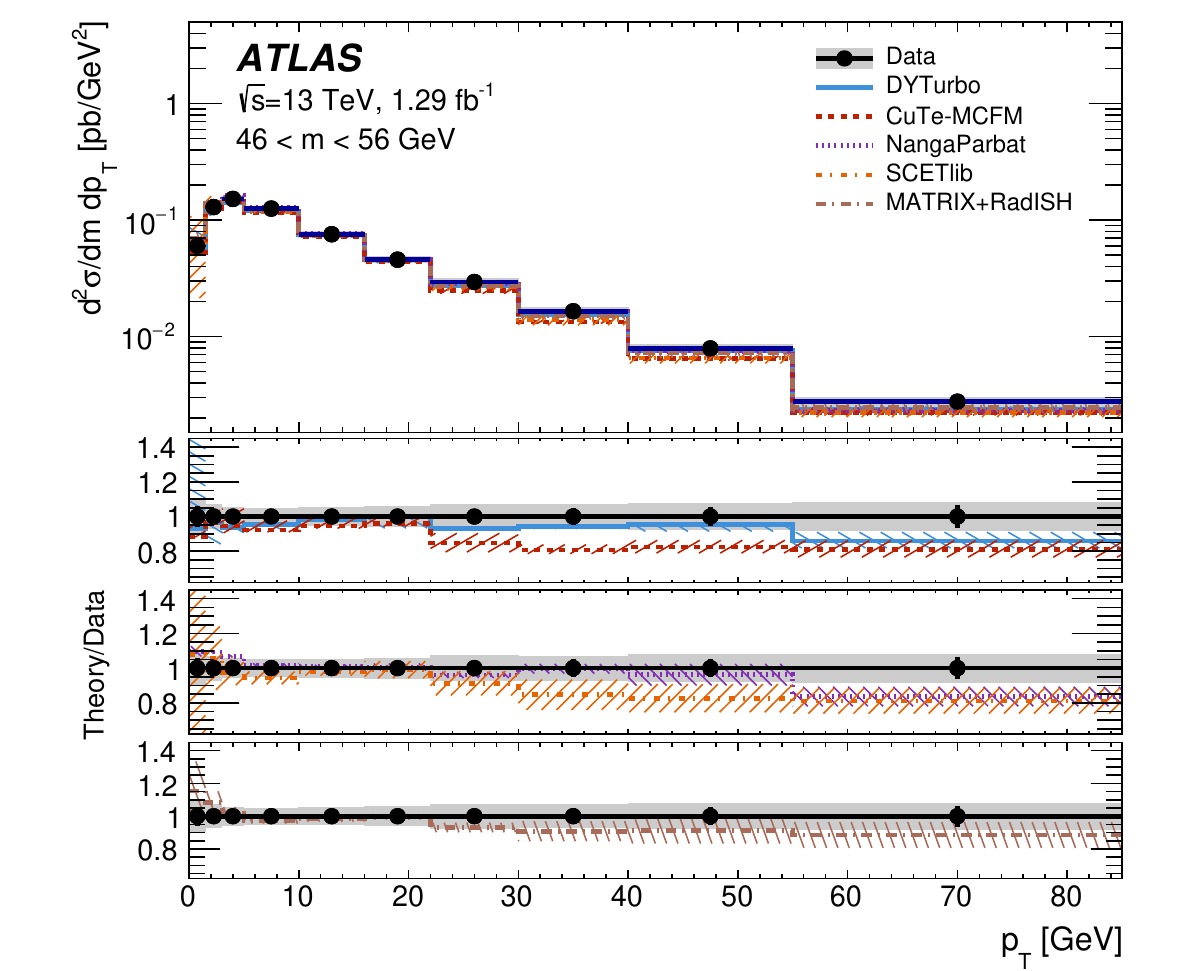}
\caption{Double-differential cross section in dimuon mass and transverse momentum
$\frac{d^2\sigma}{dm\, dp_{\text{T}}}$, for dimuon rapidity $|y|<2.4$, muon transverse momentum $p_{\text{T}}^{\mu}>4.5$~\GeV and muon pseudorapidity $|\eta^{\mu}|<2.4$, compared to predictions from different resummed calculations at $O(\alphas^2)$+N$^3$LL. All these calculations use MSHT20 NNLO PDF set. The lower insert shows the prediction/data ratio. The error bars show the statistical uncertainty while the solid band is the sum in quadrature of statistical and systematic uncertainties. A separate uncertainty band, including scale variations and PDF uncertainty, is shown for each calculation.
For the extended measurement in the mass bin, $7.3<m<8.7$~\GeV with an additional cut $p_{\text{T}}>10$~\GeV, only \textsc{DYTurbo} and \textsc{CuTe-MCFM} predictions at fixed order were available.
}
\label{fig:dsdmdpt_theory}
\end{figure}
\begin{figure}[p]
\centering
\includegraphics[width=0.35\columnwidth]{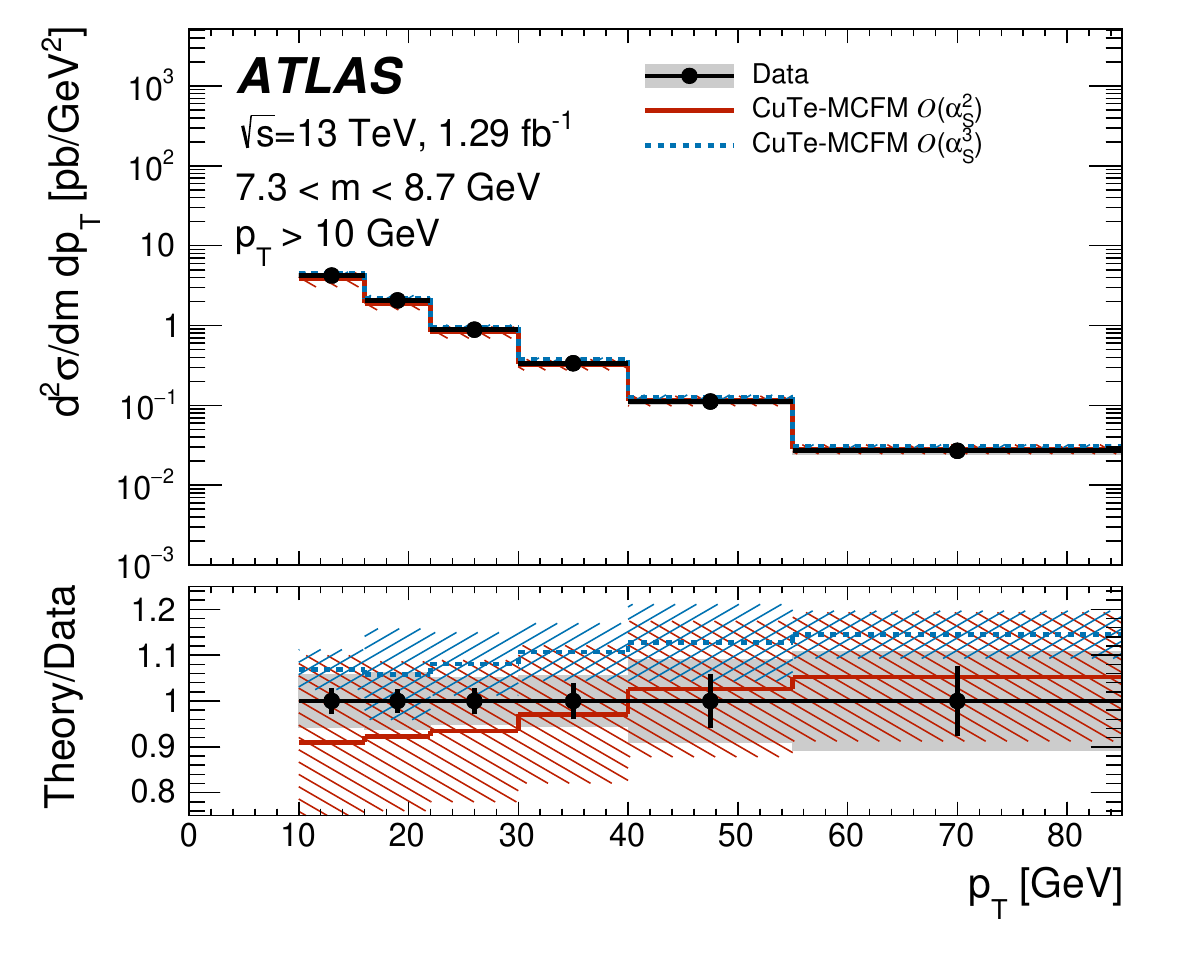}
\includegraphics[width=0.35\columnwidth]{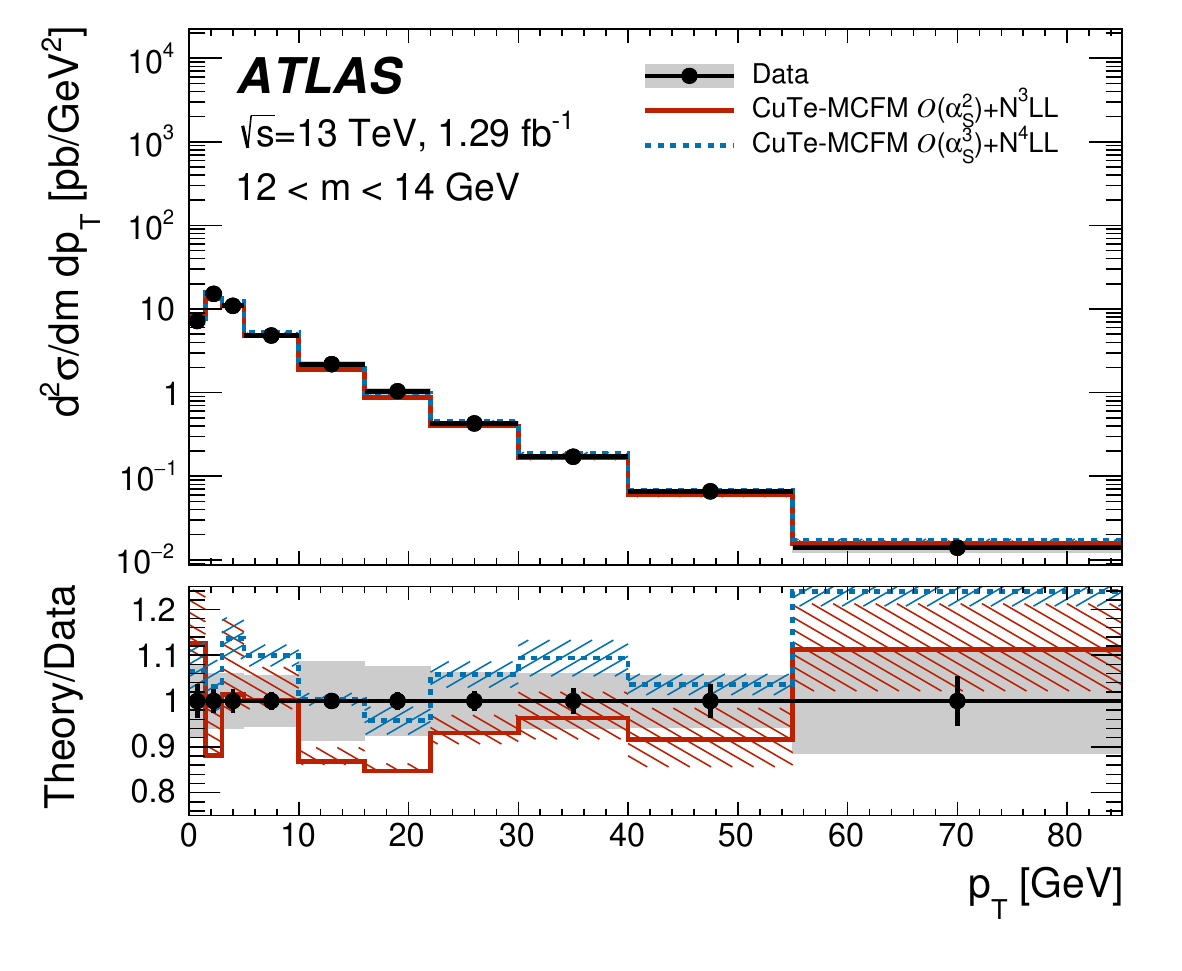}\\
\includegraphics[width=0.35\columnwidth]{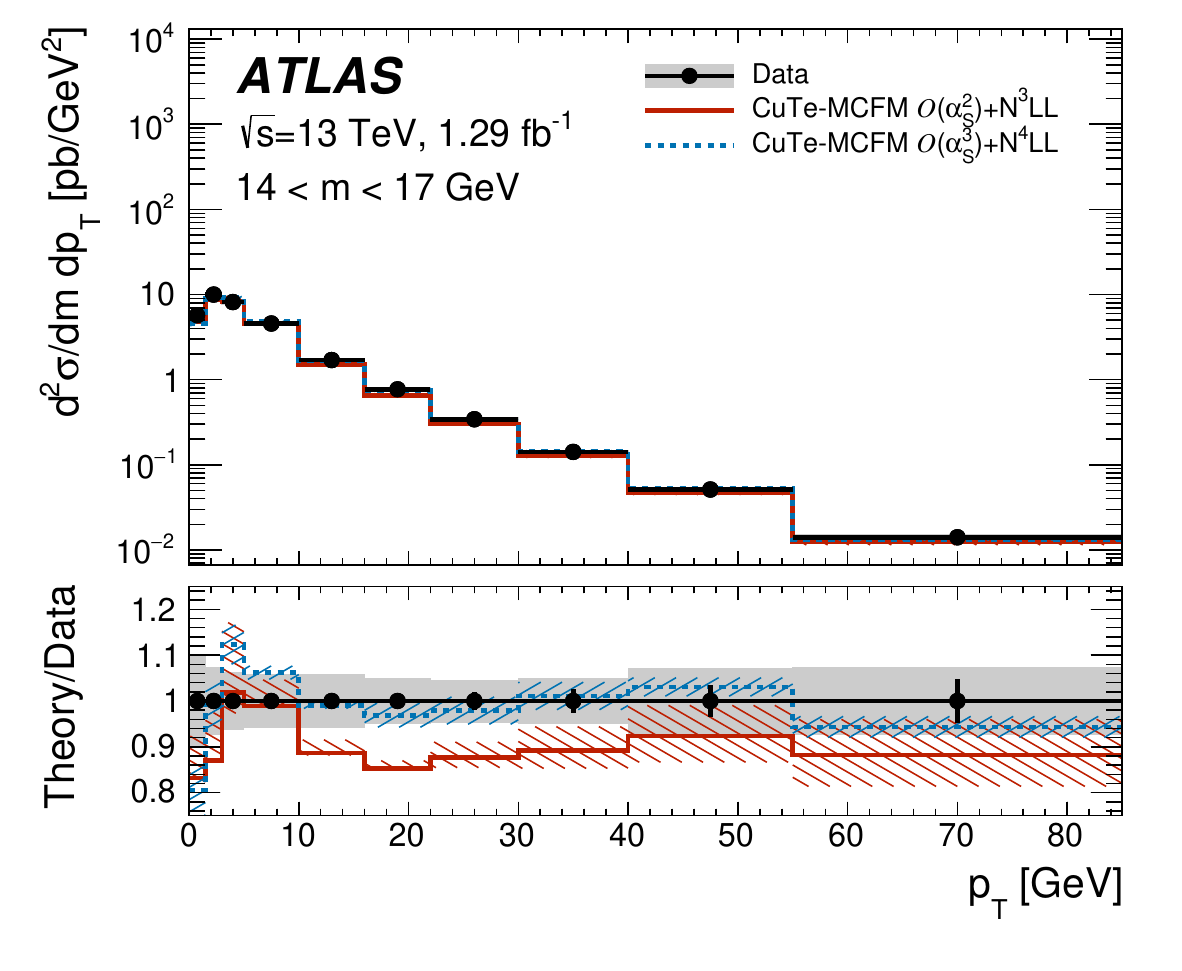}
\includegraphics[width=0.35\columnwidth]{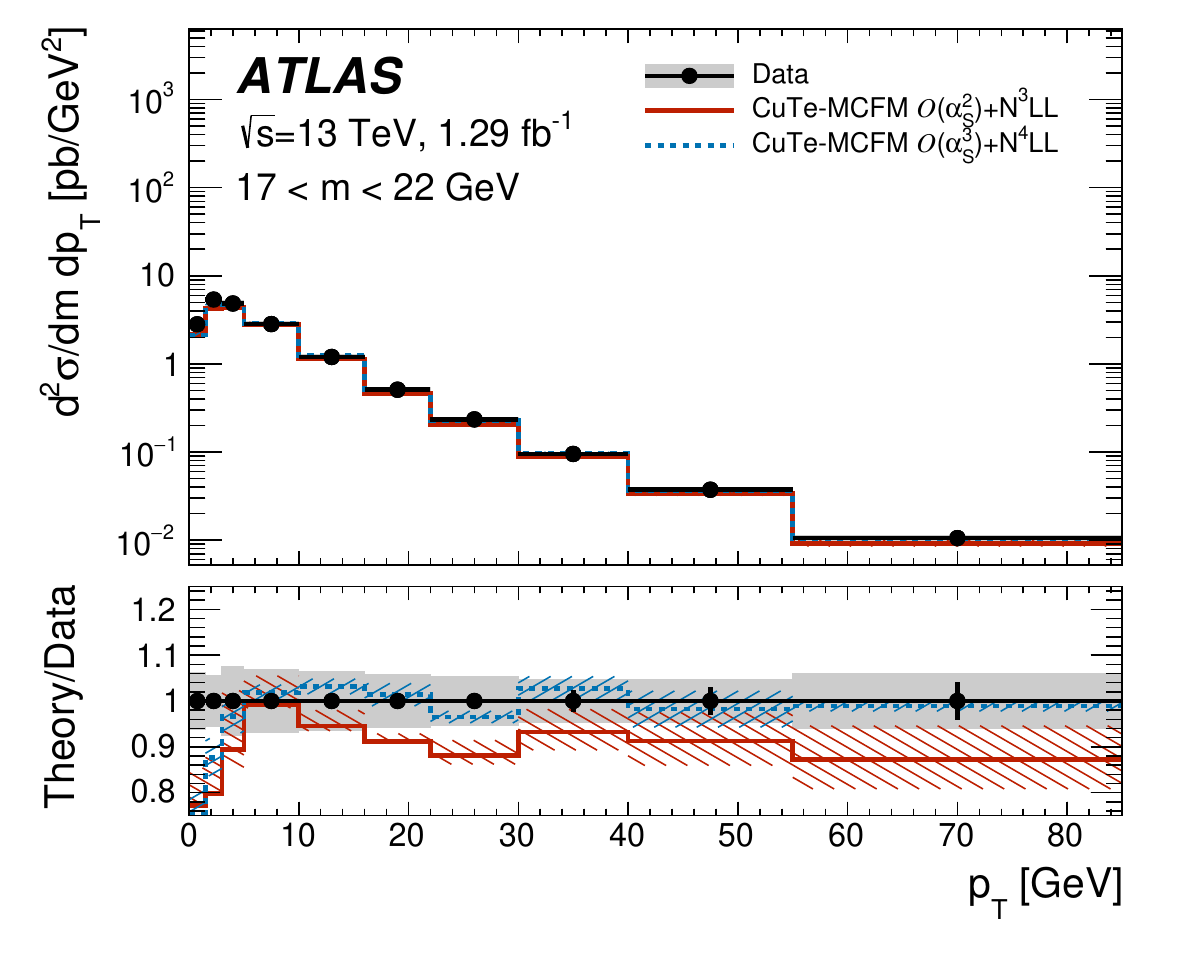}\\
\includegraphics[width=0.35\columnwidth]{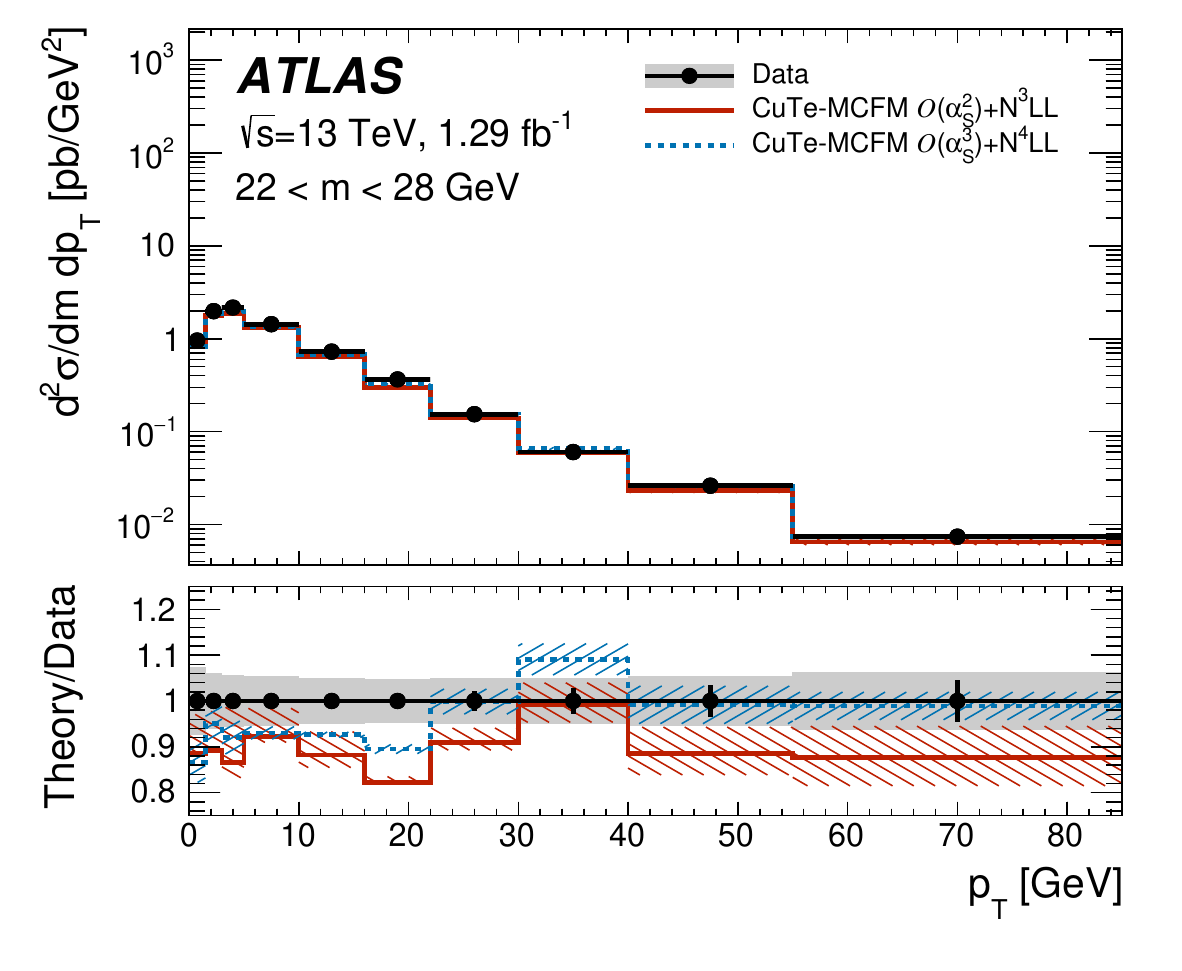}
\includegraphics[width=0.35\columnwidth]{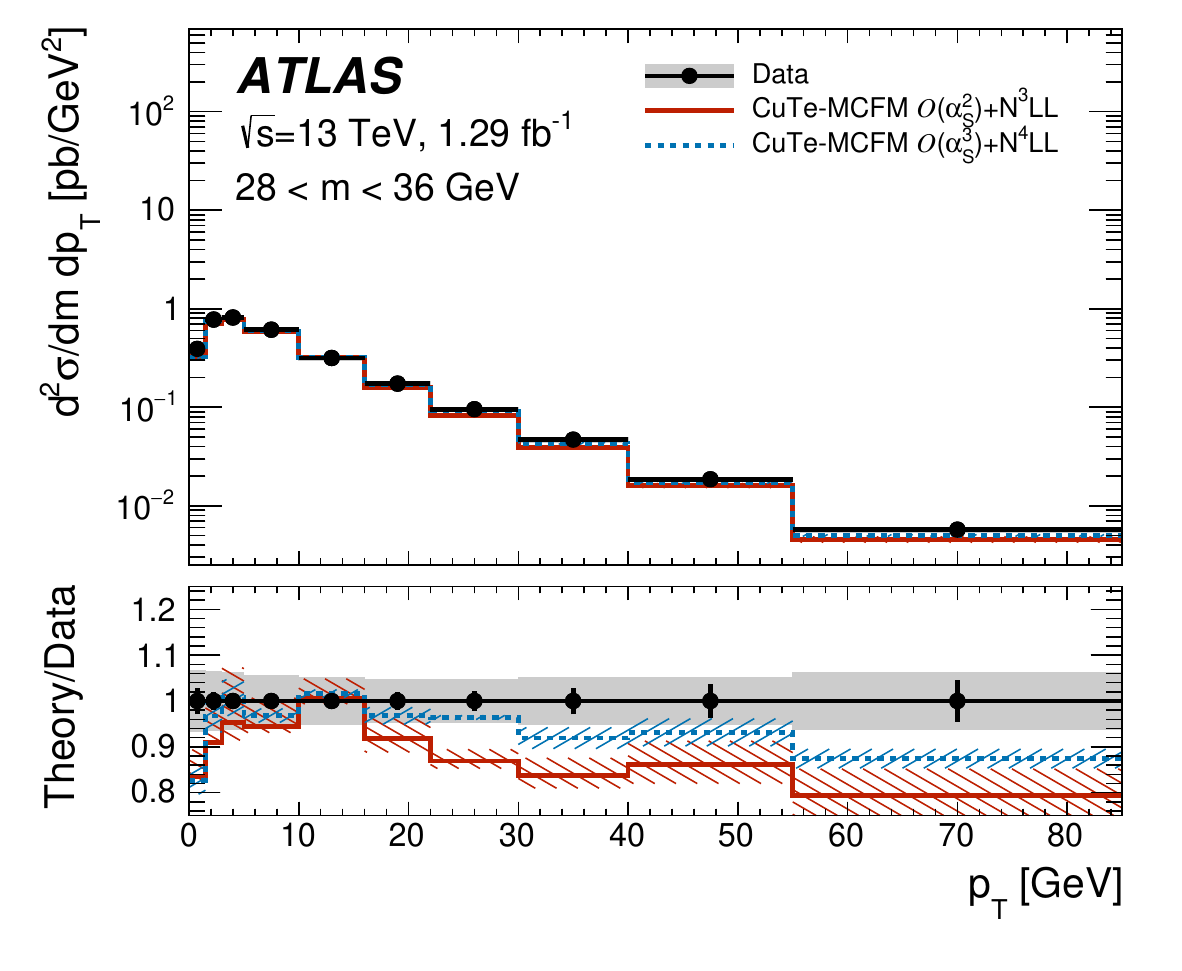}\\
\includegraphics[width=0.35\columnwidth]{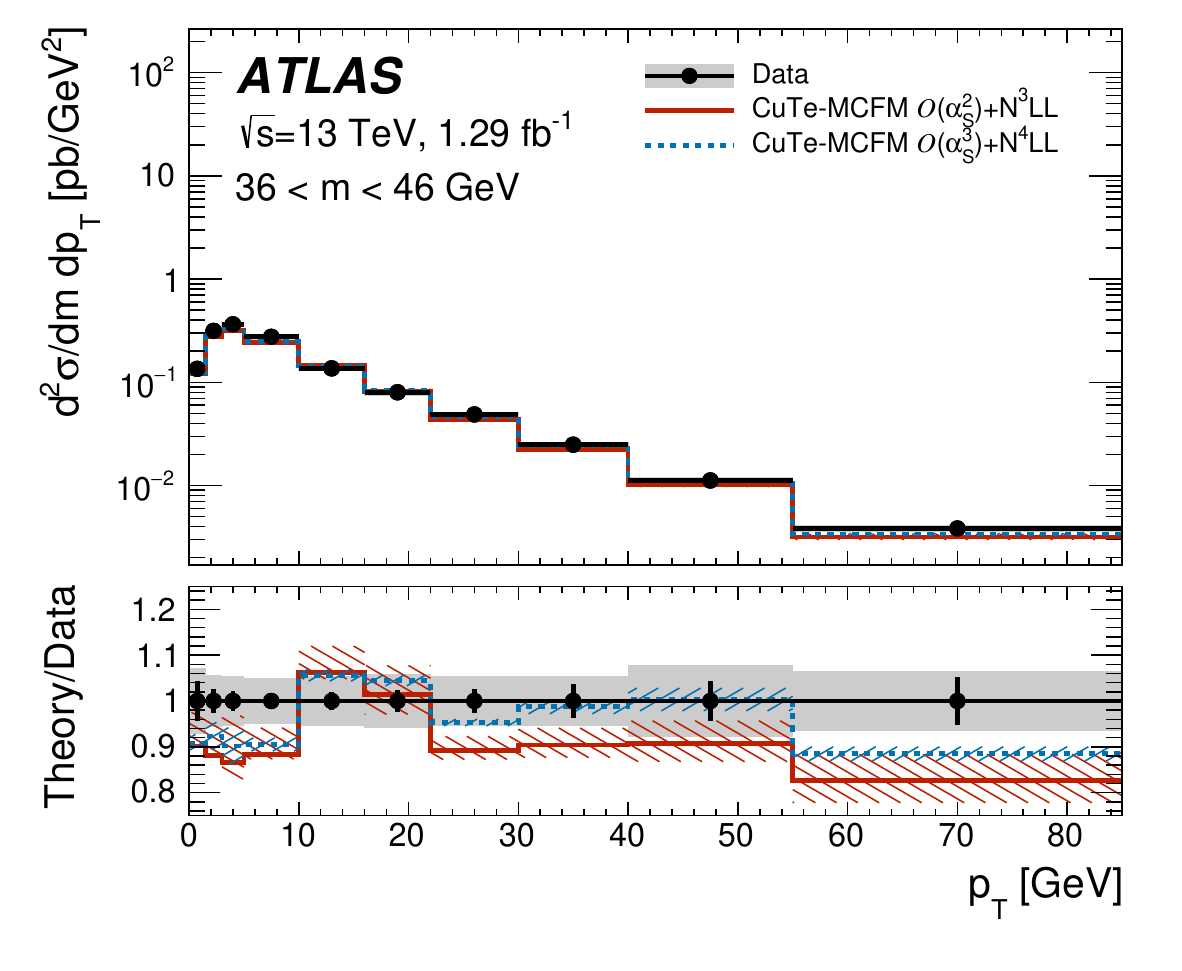}
\includegraphics[width=0.35\columnwidth]{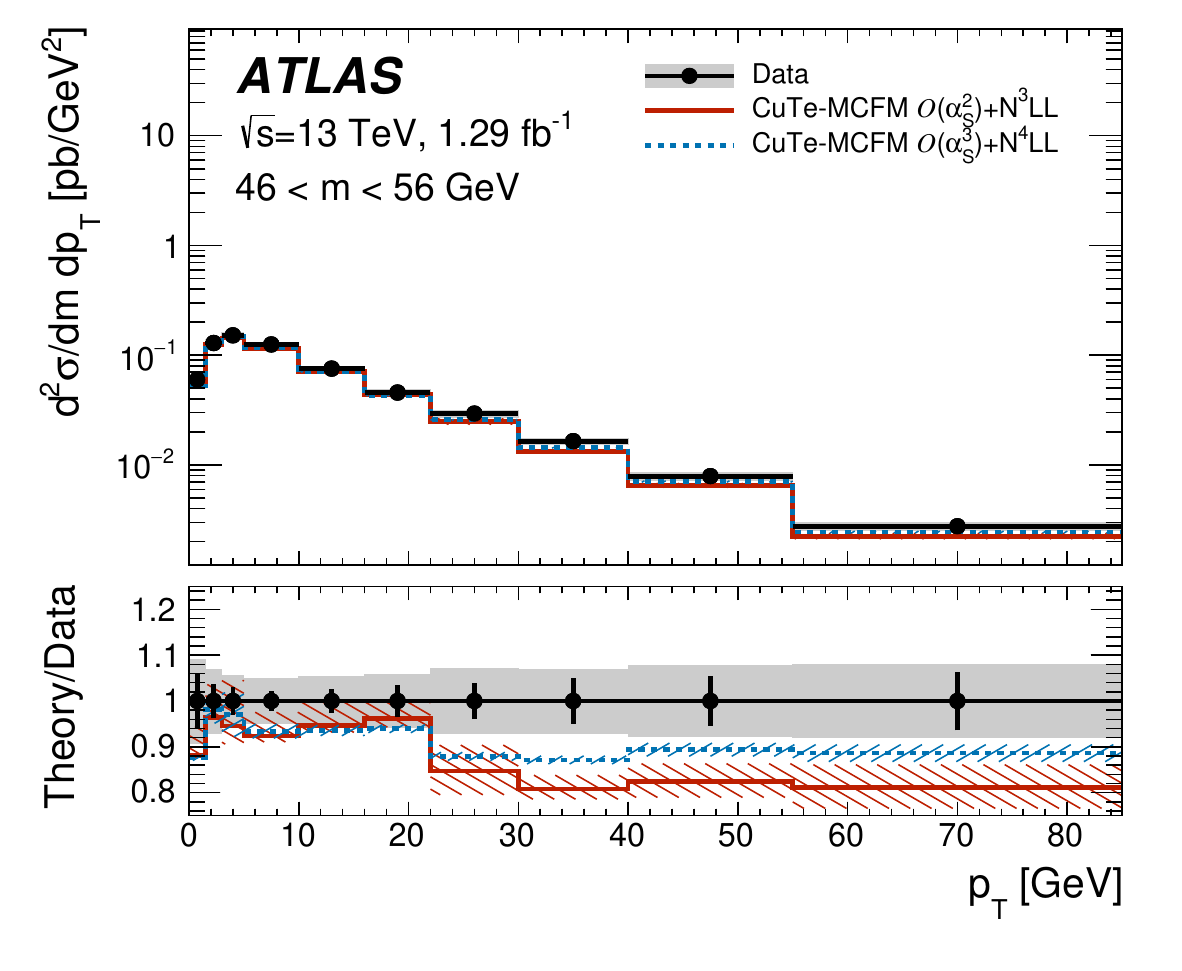}
\caption{Double-differential cross section in dimuon mass and transverse momentum
$\frac{d^2\sigma}{dm\, dp_{\text{T}}}$, for dimuon rapidity $|y|<2.4$, muon transverse momentum $p_{\text{T}}^{\mu}>4.5$~\GeV and muon pseudorapidity $|\eta^{\mu}|<2.4$, compared to predictions from \textsc{CuTe-MCFM} at $O(\alphas^3)$+N$^4$LL and  $O(\alphas^2)$+N$^3$LL. These predictions use the NNLO and aN$^{3}$LO MSHT20 PDF set respectively. The lower inserts show the prediction/data ratio. The error bars show the statistical uncertainty and the solid band is the sum in quadrature of statistical and systematic uncertainties. The dashed bands show the theoretical uncertainty in the predictions. For the extended measurement in the mass bin, $7.3<m<8.7$~\GeV with an additional cut $p_{\text{T}}>10$~\GeV, only fixed order predictions were available.
}
\label{fig:dsdmdpt_cuteMCFM}
\end{figure}

Different predictions at $O(\alphas^2)$+N$^3$LL using the MSHT20 NNLO PDF set are compared to $\frac{d^2\sigma}{dm\, dp_{\text{T}}}$ in Figure~\ref{fig:dsdmdpt_theory}.
In general, there is agreement within the theoretical uncertainty band. For $p_{\text{T}} \lesssim 10$~\GeV, the predictions show some spread, which can be attributed to differences in the resummation formalism and in the treatment of non-perturbative contributions. At large $p_{\text{T}}$ all predictions tend to underestimate the data, most likely due to missing higher-order contributions.

The impact of higher-order contributions can be seen in Figure ~\ref{fig:dsdmdpt_cuteMCFM}, which compares data to predictions from \textsc{CuTe-MCFM} at $O(\alphas^2)$+N$^3$LL (also shown in Figure~\ref{fig:dsdmdpt_theory}) and to higher-order \textsc{CuTe-MCFM} predictions at $O(\alphas^3)$+N$^4$LL. The latter predictions are computed using the aN$^{3}$LO MSHT20 PDF set. At high \pt the $O(\alphas^3)$+N$^4$LL predictions are closer to the data and show a reduction of the theoretical uncertainty.

%
%

%


%

%
%


%
\section{QCD interpretation}
\label{sec:pdf}
\subsection{Fit framework}

The low-mass DY cross-section data correspond to measurements at high scales of $10$~\GeV $< Q <$ $56$~\GeV, and their sensitivity to the proton parton density is investigated in an NNLO QCD analysis. The double-differential cross-section $\frac{d^2\sigma}{dm\, d|y|}$ are added on top of the following ATLAS DY data sets: the
precision measurements of the inclusive diﬀerential $W^{\pm}$ and $Z/\gamma^{*}$ boson cross sections at $\sqrt{s}= 7$~\TeV~\cite{STDM-2012-20}, and the data on $W^{\pm}$~\cite{STDM-2017-13} and $Z/\gamma^{*}$~\cite{STDM-2016-04} productions at $\sqrt{s}= 8$~\TeV, based on $20.2$~fb$^{-1}$ of data.
These ATLAS data sets are added to the combined $e^{\pm}p$ cross-section measurements of H1 and ZEUS collaborations~\cite{Abramowicz:2015mha}, which represent the baseline of state-of-the-art QCD analyses.

The fit framework is based on the \texttt{xFitter} platform~\cite{HERAFitter,HERA:2009wt,Aaron:2009kv} that uses
QCDNUM~\cite{Botje:2010ay} for PDF evolution and MINUIT~\cite{minuit}
for minimisation.
The theoretical predictions for the HERA data follow Ref.~\cite{Abramowicz:2015mha} and those for the ATLAS data sets follow largely those used in the ATLASpdf21 analysis~\cite{STDM-2020-32}. The predictions for the ATLAS $W,Z$ production data at $7$~\TeV and $W$ production data at $8$~\TeV are directly computed at NNLO, rather than using NNLO-to-NLO $k$-factors.
The QCD fit analysis is performed at NNLO in QCD
using the variable-flavour number scheme from Ref.~\cite{Thorne:1997ga,Thorne:2006qt}.\footnote{The choice of heavy flavour scheme is most relevant for the HERA measurements at lower $Q^2$ scales.}
The heavy quark masses are chosen for the $c$-quark at $m_c = 1.41$~\GeV and for the $b$-quark at $m_b=4.2$~\GeV, as in the ATLASpdf21 QCD analysis~\cite{STDM-2020-32}. The starting scale is chosen at  $Q_0^2=1.9$  \GeV$^2$ that is below the charm mass threshold as required by QCDNUM.

The following PDFs are parameterised at the starting scale of QCD evolution:
$xu_v$, $xd_v$, $x\bar{u}$, $x\bar{d}$, $xg$, and $x\bar{s}$.  Once they are
parameterised, they are evolved to the scale of the measurements and then
convoluted with hard scattering coefficients to obtain the theoretical predictions.

A fit with a minimum $Q^2$ requirement of $Q^2_{\mathrm{min}} = 3.5$~\GeV$^2$ for the HERA data is investigated. The Bonvini-Giuli parameterisation~\cite{Bonvini:2019wxf} is adopted to allow for an improved modelling of the low-$x$, low-$Q^2$ HERA data, since it mimics the effect of $\ln(1/x)$ resummation and, thus, improves the fit quality.

The optimal functional form for the PDF parameterisation is found through %
convergence of the $\chi^2$ values when performing a parameterisation scan, as introduced in Ref.~\cite{H1:2000muc}, whereby parameters are added only if the $\chi^{2}$ of the fit decreases significantly. This leads to a 20-parameter fit with:
\begin{align}
x u_v(x)
&= A_{u_v} x^{B_{u_v}} (1-x)^{C_{u_v}}
\left(1 + E_{u_v}x^2 + F_{u_v}\ln x + G_{u_v}(\ln x)^2\right) \notag \\
x d_v(x)
&= A_{d_v} x^{B_{d_v}} (1-x)^{C_{d_v}} \notag \\
x \bar{u}(x)
&= A_{\bar{u}} x^{B_{\bar{u}}} (1-x)^{C_{\bar{u}}}
\left(1 + D_{\bar{u}}x + F_{\bar{u}}\ln x\right) \notag \\
x \bar{d}(x)
&= A_{\bar{d}} x^{B_{\bar{d}}} (1-x)^{C_{\bar{d}}}
\left(1 + D_{\bar{d}}x + F_{\bar{d}}\ln x\right) \notag \\
x g(x)
&= A_g x^{B_g} (1-x)^{C_g}
\left(1 + D_g x + F_g\ln x + G_g(\ln x)^2\right) \notag \\
x \bar{s}(x)
&= A_{\bar{s}} x^{B_{\bar{s}}} (1-x)^{C_{\bar{s}}}
\left(1 + D_{\bar{s}}x + F_{\bar{s}}\ln x\right)
\end{align}
The parameter $A_g$ is constrained by the momentum sum-rule and the parameters $A_{u_v}$, $A_{d_v}$ by the number sum-rules. Furthermore, this form for the central fit imposes the low-$x$ constraints $A_{\bar{u}}=A_{\bar{d}}$, $B_{\bar{s}}=B_{\bar{d}}=B_{\bar{u}}$ and $F_{\bar{u}}=F_{\bar{d}}=F_{\bar{s}}$, since allowing them to take independent values does not lead to significant $\chi^2$ improvement. Moreover, it is assumed that $xs=x\bar{s}$.

The level of agreement between the data and the predictions from a PDF parameterisation is quantified by the $\chi^2$
%
%
\begin{equation} %
\begin{aligned}
\chi^2 = &\sum_{i,k}\left(D_i - T_i(1-\sum_{j}\gamma_{ij}b_{j})\right)C^{-1}_{\text{stat,uncor}, ik}(D_i,D_k)\left(D_k - T_k(1-\sum_{j}\gamma_{kj}\
b_{j})\right)\\
&+ \sum_{i} \log \frac{\delta^{2}_{i,\text{uncor}}T_i^2 + \delta^{2}_{i,\text{stat}}D_i T_i}{\delta^{2}_{i,\text{uncor}}D_i^2 + \delta^{2}_{i,\text{stat}}D_i^2}\\
&+ \sum_{j} b_j^2,
\end{aligned}
\end{equation}
where $D_i$ represent the measured data, $T_i$ the corresponding theoretical prediction,
$\delta_{i,\text{uncor}}$ and $\delta_{i,\text{stat}}$ are the uncorrelated systematic uncertainties and the
statistical uncertainties of $D_i$, and the correlated systematic uncertainties, described by $\gamma_{ij}$,
are accounted for using the nuisance parameters $b_j$. The quantity $C_{\text{stat,uncor}, ik}$ is a covariance matrix for both the
statistical and uncorrelated systematic uncertainties. Summations over $i$ and $k$ run over all
data points and summation over $j$ runs over all sources of correlated systematic uncertainty.
For each data set, the first term gives the main contribution to the partial $\chi^2$ of the data set and the second term is a small bias correction term, referred to as the {\em log penalty}, which arises because the diagonal term of the matrix, $C$, is
given by $C_{ii} =\delta^{2}_{i,\text{uncor}}T_i^2 + \delta^{2}_{i,\text{stat}}D_i T_i$, with different weighting for statistical uncertainties and uncorrelated systematic uncertainties. This form of the $\chi^2$ calculation is used as standard in HERA and ATLAS PDF
fits~\cite{Abramowicz:2015mha,STDM-2012-20,STDM-2020-32}. In reporting the $\chi^2$ for the fits, the first and second terms together give the \emph{partial} $\chi^2$ of the data set.  The third term gives the
{\em correlated} $\chi^2$ arising from the penalty for the nuisance parameters describing correlations of systematic uncertainties within and between data sets.

\subsection{Fit results}
\begin{figure*}
\centering
\captionsetup[subfigure]{skip=0pt}

\begin{subfigure}[b]{0.3\textwidth}
\centering
\includegraphics[width=\linewidth]{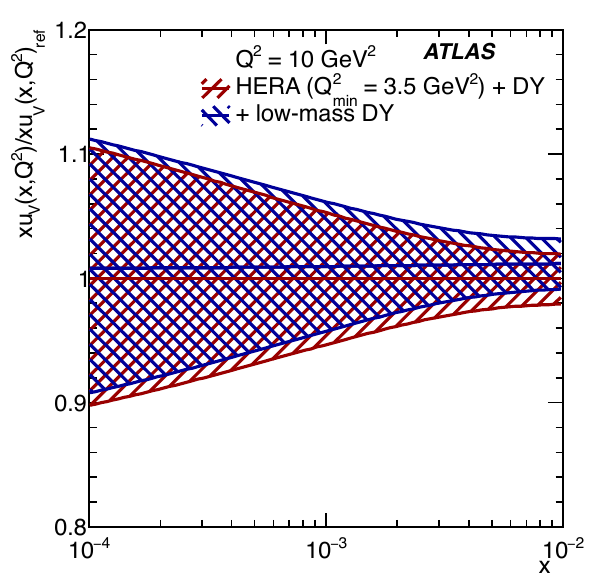}
\caption{}
\end{subfigure}
\hfill
\begin{subfigure}[b]{0.3\textwidth}
\centering
\includegraphics[width=\linewidth]{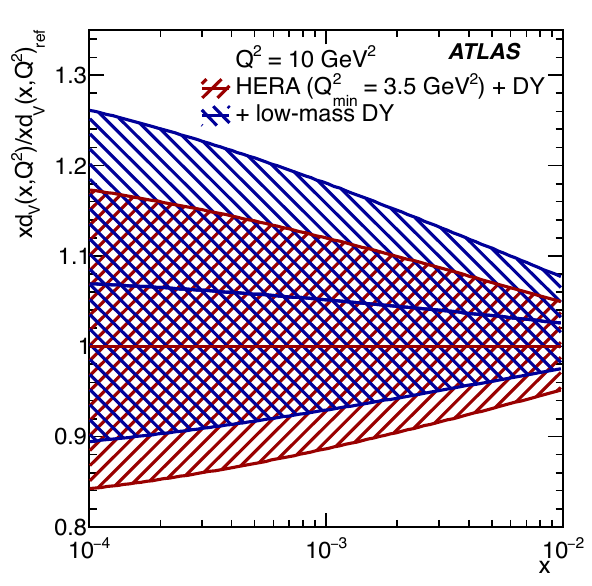}
\caption{}
\end{subfigure}
\hfill
\begin{subfigure}[b]{0.3\textwidth}
\centering
\includegraphics[width=\linewidth]{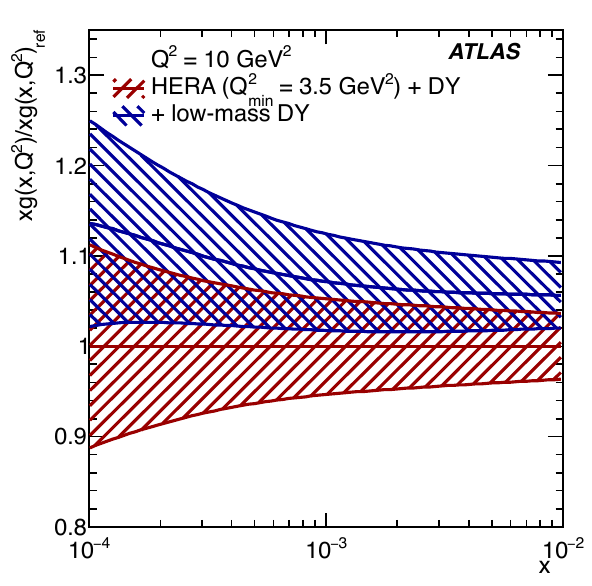}
\caption{}
\end{subfigure}

\medskip

\begin{subfigure}[b]{0.3\textwidth}
\centering
\includegraphics[width=\linewidth]{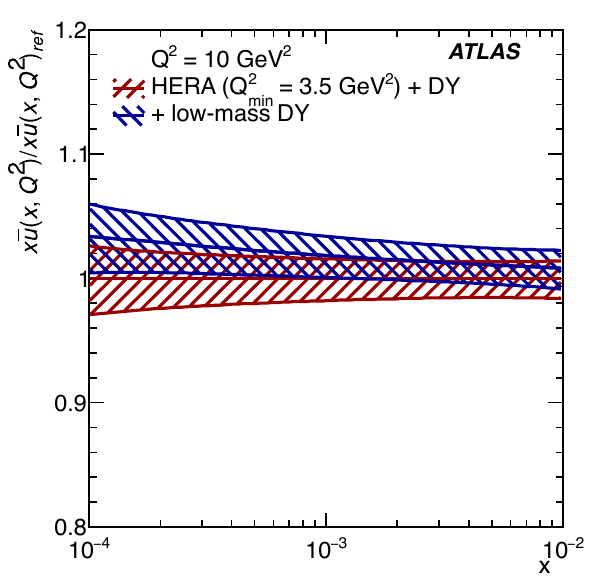}
\caption{}
\end{subfigure}
\hfill
\begin{subfigure}[b]{0.3\textwidth}
\centering
\includegraphics[width=\linewidth]{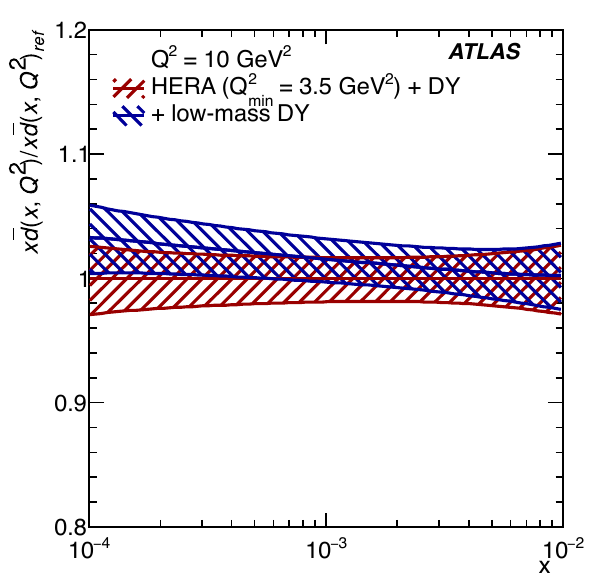}
\caption{}
\end{subfigure}
\hfill
\begin{subfigure}[b]{0.3\textwidth}
\centering
\includegraphics[width=\linewidth]{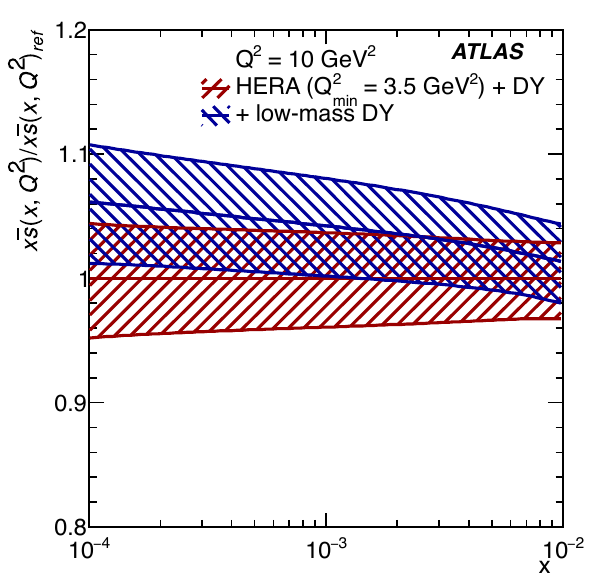}
\caption{}
\end{subfigure}

\caption{
Ratios of resulting PDFs comparing those extracted from a fit
in which 13~\TeV low-mass Drell--Yan are included, with those
extracted from a fit in which only the HERA data and the ATLAS
$W/Z$ 7~\TeV, Z3D and $W$ 8~\TeV data are fitted.
Only experimental uncertainties are shown, evaluated $\Delta \chi^2=1$.
Ratios are shown for (a) $xu_v$, (b) $xd_v$, (c) $xg$,
(d) $x\bar{u}$, (e) $x\bar{d}$ and (f) $x\bar{s}$.
The fits use $Q^2_{\mathrm{min}} = 3.5$~\GeV$^2$
for HERA data.
}
\label{fig:3_5_abs}
\end{figure*}

The resulting PDFs for the fit using the data sets described above and the $Q^2_{\mathrm{min}} = 3.5$~\GeV$^2$ for HERA data are shown at $Q^2 = 10$~\GeV$^2$  in Figure~\ref{fig:3_5_abs}. %
Only experimental uncertainties evaluated with the $\Delta\chi^{2}=1$ criterion are shown.

The QCD fits that include the additional low-mass Drell--Yan data are consistent with the previous fit results. These data probe a low Bjorken-$x$ region similar to that covered by the HERA data.
Some changes in the central value of the six considered PDFs are visible but always within the experimental uncertainties evaluated with the standard $\Delta\chi^{2}=1$ criterion. The strong impact on the gluon distribution arises because the Drell--Yan data probe the same $x$ region as HERA but at much higher scales, $Q^2 = m_{\ell\ell}^2$, which are kinematically inaccessible to HERA at small $x$. Through the Dokshitzer–Gribov–Lipatov–Altarelli–Parisi (DGLAP) evolution of the sea quarks, which is driven by the gluon at small $x$, this provides a larger lever arm and an indirect constraint on the gluon distribution.

No significant reduction in the PDF uncertainties is observed by adding the low-mass DY data. The \emph{partial} $\chi^2$ per data point for the low-mass Drell--Yan data is 48.4/42, while the \emph{correlated} piece is 19.3.
\FloatBarrier


%

%
%


%
\section{Conclusion}
%
%
The ATLAS detector at the LHC was used to measure Drell--Yan production in the dimuon channel at low invariant mass, $12<m<56$~\GeV, using 1.29~fb$^{-1}$ of $pp$ collision data collected at $\sqrt{s}=13$~\TeV in 2015. The measurement is extended to the range $7.3<m<8.7$~\GeV for $p_{\mathrm{T}}>10$~\GeV.

Single-differential cross sections in mass, $d\sigma/dm$, and double-differential cross sections in mass and dimuon rapidity, $d^{2}\sigma/(dm\,d|y|)$, or in mass and dimuon transverse momentum, $d^{2}\sigma/(dm\,dp_{\mathrm{T}})$, are unfolded in the fiducial region defined by the muon pseudorapidity $|\eta^{\mu}|<2.4$ and transverse momentum $p_{\text{T}}^{\mu}>4.5$~\GeV. The measurements reach a precision of $5-7\%$ in most of the phase space, limited by trigger and muon isolation efficiency, and constitute the most comprehensive set of low-mass Drell--Yan measurements at the LHC to date.

The two double-differential measurements serve complementary purposes. The
cross section $d^{2}\sigma/(dm\,d|y|)$ is sensitive to the $x$ and $Q^{2}$
dependence of the PDFs and is therefore directly useful as a PDF constraint. The cross section $d^{2}\sigma/(dm\,dp_{\mathrm{T}})$ probes the low-$p_{\mathrm{T}}$ region, where soft-gluon resummation and non-perturbative effects are important, and provides input for the study of resummed calculations and for the validation and tuning of event generators.

The observed distributions are compared with state-of-the-art theoretical predictions at NNLO and at aN$^{3}$LO in QCD, and found to be consistent within the systematic and statistical uncertainties. The data were included in a full NNLO QCD fit together with the HERA combined data and recent ATLAS Drell--Yan measurements. At $x\approx10^{-4}$, these data, although taken at a much higher $Q^{2}$ scale, are consistent with the precise low-$Q^{2}$ HERA measurements within the PDF uncertainties, while leaving the PDF uncertainties essentially unchanged. The new data induce a mild but visible shift in the central values of the gluon, valence and sea-quark distributions for $x\gtrsim10^{-4}$.


%

%
\section*{Acknowledgements}
%

%
%

%
%

We thank CERN for the very successful operation of the LHC and its injectors, as well as the support staff at
CERN and at our institutions worldwide without whom ATLAS could not be operated efficiently.

The crucial computing support from all WLCG partners is acknowledged gratefully, in particular from CERN, the ATLAS Tier-1 facilities at TRIUMF/SFU (Canada), NDGF (Denmark, Norway, Sweden), CC-IN2P3 (France), KIT/GridKA (Germany), INFN-CNAF (Italy), NL-T1 (Netherlands), PIC (Spain), RAL (UK) and BNL (USA), the Tier-2 facilities worldwide and large non-WLCG resource providers. Major contributors of computing resources are listed in Ref.~\cite{ATL-SOFT-PUB-2026-001}.

We gratefully acknowledge the support of ANPCyT, Argentina; YerPhI, Armenia; ARC, Australia; BMWFW and FWF, Austria; ANAS, Azerbaijan; CNPq and FAPESP, Brazil; NSERC, NRC and CFI, Canada; CERN; ANID, Chile; CAS, MOST, NSFC and FRFCU, China; Minciencias, Colombia; MEYS CR, Czech Republic; DNRF and DNSRC, Denmark; IN2P3-CNRS and CEA-DRF/IRFU, France; SRNSFG, Georgia; BMFTR, HGF and MPG, Germany; GSRI, Greece; RGC and Hong Kong SAR, China; ICHEP and Academy of Sciences and Humanities, Israel; INFN, Italy; MEXT and JSPS, Japan; CNRST, Morocco; NWO, Netherlands; RCN, Norway; MNiSW, Poland; FCT, Portugal; MNE/IFA, Romania; MSTDI, Serbia; MSSR, Slovakia; ARIS and MVZI, Slovenia; DSI/NRF, South Africa; MICIU/AEI, Spain; SRC and Wallenberg Foundation, Sweden; SERI, SNSF and Cantons of Bern and Geneva, Switzerland; NSTC, Taipei; TENMAK, T\"urkiye; STFC/UKRI, United Kingdom; DOE and NSF, United States of America.

Individual groups and members have received support from BCKDF, CANARIE, CRC and DRAC, Canada; CERN-CZ and PRIMUS, Czech Republic; COST, ERC, ERDF, Horizon 2020 and Marie Sk{\l}odowska-Curie Actions, European Union; Investissements d'Avenir Labex, Investissements d'Avenir Idex and ANR, France; DFG and AvH Foundation, Germany; Herakleitos, Thales and Aristeia programmes co-financed by EU-ESF and the Greek NSRF, Greece; BSF-NSF and MINERVA, Israel; NCN and NAWA, Poland; La Caixa Banking Foundation, CERCA and AGAUR programs from Generalitat de Catalunya and PROMETEO and GenT Programmes Generalitat Valenciana, Spain; G\"{o}ran Gustafssons Stiftelse, Sweden; The Royal Society and Leverhulme Trust, United Kingdom; Eric and Wendy Schmidt Fund for Strategic Innovation, United States of America.

In addition, individual members wish to acknowledge support from Chile: Agencia Nacional de Investigaci\'on y Desarrollo (ECOS 250025, FONDECYT 1230812, FONDECYT 1230987, FONDECYT 1240721, FONDECYT 1240864, FONDECYT 3240661); China: Fundamental Research Funds for the Central Universities (010-63263105), Chinese Ministry of Science and Technology (MOST-2023YFA1605700), National Natural Science Foundation of China (NSFC-W2543003, NSFC-W2543005); Czech Republic: Czech Science Foundation (GACR - 24-11373S), Ministry of Education Youth and Sports (ERC-CZ-LL2327, FORTE CZ.02.01.01/00/22\_008/0004632); EU: H2020 European Research Council (ERC - 101002463); European Union: European Research Council (BARD No. 101116429, ERC - 101219398, ERC 101089007), European Regional Development Fund (HE COFUND GA No.101081355, ERDF), Marie Sklodowska-Curie Actions (GAP-101168829); France: Agence Nationale de la Recherche (ANR-22-EDIR-0002, ANR-24-CE31-0504-01); China: Research Grants Council (GRF); Italy: Istituto Nazionale di Fisica Nucleare (LHC-MIUR - 28003/2025), Ministero dell'Università e della Ricerca (SOE2024\_0000023); Japan: Japan Society for the Promotion of Science (JSPS KAKENHI  JP25H0063, JSPS KAKENHI JP22H04944, JSPS KAKENHI JP24K23939, JSPS KAKENHI JP24KK0251, JSPS KAKENHI JP25H00650, JSPS KAKENHI JP25H01291, JSPS KAKENHI JP25K01011, JSPS KAKENHI JP25K01023, JSPS KAKENHI JP25KK0047); Poland: Polish National Agency for Academic Exchange (BPN/ULM/2025/1/00241/DEC/I), Polish National Science Centre (NCN OPUS 2023/51/B/ST2/02507, NCN OPUS nr 2022/47/B/ST2/03059, UMO-2019/34/E/ST2/00393, UMO-2021/42/E/ST2/00350, UMO-2022/47/O/ST2/00148, UMO-2023/49/B/ST2/04085, UMO-2023/51/B/ST2/00920, UMO-2024/53/N/ST2/00869); Spain: Agència de Gestió d'Ajuts Universitaris i de Recerca. (AGAUR - 2023 BP 00141), Ministry of Science and Innovation (RYC2019-028510-I, RYC2020-030254-I, RYC2021-031273-I, RYC2022-038164-I); Sweden: Carl Trygger Foundation (CTS 22:2312), Swedish Research Council (VR 2021-03651, VR 2022-03845, VR 2022-04683, VR 2023-03403, VR 2023-04654, VR 2024-05311, VR 2024-05451, VR 2025-05940), Knut and Alice Wallenberg Foundation (KAW 2023.0366); United Kingdom: The Binks Trust, Royal Society (NIF-R1-231091); United States of America: U.S. Department of Energy (ECA DE-AC02-76SF00515), John Templeton Foundation (John Templeton Foundation 63206), Neubauer Family Foundation.

%
%


%
%
%
%

%
%
%

%
%
%
\printbibliography{}

@article{Cacciari:2008gn,
    author = "Cacciari, Matteo and Salam, Gavin P. and Soyez, Gregory",
    title = "{The Catchment Area of Jets}",
    eprint = "0802.1188",
    archivePrefix = "arXiv",
    primaryClass = "hep-ph",
    reportNumber = "LPTHE-07-02",
    doi = "10.1088/1126-6708/2008/04/005",
    journal = "JHEP",
    volume = "04",
    pages = "005",
    year = "2008"
}

@article{Cacciari:2009dp,
    author = "Cacciari, Matteo and Salam, Gavin P. and Sapeta, Sebastian",
    title = "{On the characterisation of the underlying event}",
    eprint = "0912.4926",
    archivePrefix = "arXiv",
    primaryClass = "hep-ph",
    doi = "10.1007/JHEP04(2010)065",
    journal = "JHEP",
    volume = "04",
    pages = "065",
    year = "2010"
}

@article{LHCb:2012vzf,
    author = "{LHCb Collaboration}",
    collaboration = "LHCb",
    title = "{Inclusive $W$ and $Z$ production in the forward region at $\sqrt{s} = 7$ TeV}",
    eprint = "1204.1620",
    archivePrefix = "arXiv",
    primaryClass = "hep-ex",
    reportNumber = "LHCb-PAPER-2012-008, CERN-PH-EP-2012-099",
    doi = "10.1007/JHEP06(2012)058",
    journal = "JHEP",
    volume = "06",
    pages = "058",
    year = "2012"
}

@article{LHCb:2012cwa,
    author = "{LHCb Collaboration}",
    collaboration = "LHCb",
    title = "{Measurement of the cross-section for $Z \to e^+e^-$ production in $pp$ collisions at $\sqrt{s} = 7$ TeV}",
    eprint = "1212.4620",
    archivePrefix = "arXiv",
    primaryClass = "hep-ex",
    doi = "10.1007/JHEP02(2013)106",
    journal = "JHEP",
    volume = "02",
    pages = "106",
    year = "2013"
}

@article{LHCb:2015okr,
    author = "{LHCb Collaboration}",
    collaboration = "LHCb",
    title = "{Measurement of the forward $Z$ boson production cross-section in $pp$ collisions at $\sqrt{s} = 7$ TeV}",
    eprint = "1505.07024",
    archivePrefix = "arXiv",
    primaryClass = "hep-ex",
    reportNumber = "LHCb-PAPER-2015-001, CERN-PH-EP-2015-102",
    doi = "10.1007/JHEP08(2015)039",
    journal = "JHEP",
    volume = "08",
    pages = "039",
    year = "2015"
}

@article{LHCb:2015cxm,
    author = "{LHCb Collaboration}",
    collaboration = "LHCb",
    title = "{Measurement of forward $Z \to e^+e^-$ production at $\sqrt{s} = 8$ TeV}",
    eprint = "1503.00963",
    archivePrefix = "arXiv",
    primaryClass = "hep-ex",
    reportNumber = "LHCb-PAPER-2015-003",
    doi = "10.1007/JHEP05(2015)109",
    journal = "JHEP",
    volume = "05",
    pages = "109",
    year = "2015"
}

@article{LHCb:2015mad,
    author = "{LHCb Collaboration}",
    collaboration = "LHCb",
    title = "{Measurement of forward $W$ and $Z$ boson production in $pp$ collisions at $\sqrt{s} = 8$ TeV}",
    eprint = "1511.08039",
    archivePrefix = "arXiv",
    primaryClass = "hep-ex",
    reportNumber = "LHCb-PAPER-2015-049, CERN-PH-EP-2015-301",
    doi = "10.1007/JHEP01(2016)155",
    journal = "JHEP",
    volume = "01",
    pages = "155",
    year = "2016"
}

@article{LHCb:2016fbk,
    author = "{LHCb Collaboration}",
    collaboration = "LHCb",
    title = "{Measurement of the forward $Z$ boson production cross-section in $pp$ collisions at $\sqrt{s} = 13$ TeV}",
    eprint = "1607.06495",
    archivePrefix = "arXiv",
    primaryClass = "hep-ex",
    reportNumber = "LHCb-PAPER-2016-021, CERN-EP-2016-170",
    doi = "10.1007/JHEP09(2016)136",
    journal = "JHEP",
    volume = "09",
    pages = "136",
    year = "2016"
}

@article{Landry:2002ix,
    author = "{F. Landry, R. Brock, P. M. Nadolsky, and C.-P. Yuan}",
    title = "{Fermilab Tevatron run-1 Z boson data and the Collins-Soper-Sterman resummation formalism}",
    eprint = "hep-ph/0212159",
    archivePrefix = "arXiv",
    doi = "10.1103/PhysRevD.67.073016",
    journal = "Phys. Rev. D",
    volume = "67",
    pages = "073016",
    year = "2003"
}

@article{Bacchetta:2019sam,
    author = "Bacchetta, Alessandro and Bertone, Valerio and Bissolotti, Chiara and Bozzi, Giuseppe and Delcarro, Filippo and Piacenza, Fulvio and Radici, Marco",
    title = "{Transverse-momentum-dependent parton distributions up to N$^{3}$LL from Drell-Yan data}",
    eprint = "1912.07550",
    archivePrefix = "arXiv",
    primaryClass = "hep-ph",
    reportNumber = "JLAB-THY-19-3121",
    doi = "10.1007/JHEP07(2020)117",
    journal = "JHEP",
    volume = "07",
    pages = "117",
    year = "2020"
}

@article{Bertone:2019nxa,
    author = "Bertone, Valerio and Scimemi, Ignazio and Vladimirov, Alexey",
    title = "{Extraction of unpolarized quark transverse momentum dependent parton distributions from Drell-Yan/Z-boson production}",
    eprint = "1902.08474",
    archivePrefix = "arXiv",
    primaryClass = "hep-ph",
    doi = "10.1007/JHEP06(2019)028",
    journal = "JHEP",
    volume = "06",
    pages = "028",
    year = "2019"
}

@article{Billis:2024dqz,
    author = "Billis, Georgios and Michel, Johannes K. L. and Tackmann, Frank J.",
    title = "{Drell-Yan transverse-momentum spectra at N$^{3}$LL$^{'}$ and approximate N$^{4}$LL with SCETlib}",
    eprint = "2411.16004",
    archivePrefix = "arXiv",
    primaryClass = "hep-ph",
    reportNumber = "DESY-23-081, MIT-CTP 5572, Nikhef 2024-007",
    doi = "10.1007/JHEP02(2025)170",
    journal = "JHEP",
    volume = "02",
    pages = "170",
    year = "2025"
}

@article{Dokshitzer:1978yd,
title = {Hard processes in quantum chromodynamics},
journal = {Physics Reports},
volume = {58},
number = {5},
pages = {269-395},
year = {1980},
issn = {0370-1573},
doi = {https://doi.org/10.1016/0370-1573(80)90043-5},
author = {Yu.L. Dokshitzer and D.I. Dyakonov and S.I. Troyan},
}

@article{Parisi:1979se,
title = {Small transverse momentum distributions in hard processes},
journal = {Nuclear Physics B},
volume = {154},
number = {3},
pages = {427-440},
year = {1979},
issn = {0550-3213},
doi = {https://doi.org/10.1016/0550-3213(79)90040-3},
author = {G. Parisi and R. Petronzio},
}

@article{Cridge:2025oel,
    author = "Cridge, Thomas and Harland-Lang, L. A. and Thorne, R. S.",
    title = "{Approximate N3LO PDFs: Updates and Consequences for Phenomenology}",
    eprint = "2510.09321",
    archivePrefix = "arXiv",
    primaryClass = "hep-ph",
    doi = "10.22323/1.512.0027",
    journal = "PoS",
    volume = "DIS2025",
    pages = "027",
    year = "2025"
}

@inproceedings{Corke:2009pm,
    author = "Corke, Richard",
    title = "{Multiple Interactions in Pythia 8}",
    booktitle = "{1st International Workshop on Multiple Partonic Interactions at the LHC}",
    eprint = "0901.2852",
    archivePrefix = "arXiv",
    primaryClass = "hep-ph",
    reportNumber = "LU-TP-08-21, MCNET-08-15",
    pages = "249--259",
    month = "1",
    year = "2009"
}

@article{Ball:2013hta,
    author = "Ball, Richard D. and Bertone, Valerio and Carrazza, Stefano and Del Debbio, Luigi and Forte, Stefano and Guffanti, Alberto and Hartland, Nathan P. and Rojo, Juan",
    collaboration = "NNPDF",
    title = "{Parton distributions with QED corrections}",
    eprint = "1308.0598",
    archivePrefix = "arXiv",
    primaryClass = "hep-ph",
    reportNumber = "EDINBURGH-2013-20, FR-PHENO-2013-008, CERN-PH-TH-2013-075, Edinburgh 2013/20, IFUM-1014-FT, FR-PHENO-2013-008,
  CERN-PH-TH/2013-075",
    doi = "10.1016/j.nuclphysb.2013.10.010",
    journal = "Nucl. Phys. B",
    volume = "877",
    pages = "290--320",
    year = "2013"
}

@inproceedings{Baranov:1991yq,
    author = "Baranov, S. P. and Duenger, O. and Shooshtari, H. and Vermaseren, J. A. M.",
    title = "{LPAIR: A generator for lepton pair production}",
    booktitle = "{Workshop on Physics at HERA}",
    year = "1991"
}

@article{Vermaseren:1982cz,
    author = "Vermaseren, J. A. M.",
    title = "{Two-photon processes at very high energies}",
    reportNumber = "NIKHEF-H/82-15",
    doi = "10.1016/0550-3213(83)90336-X",
    journal = "Nucl. Phys. B",
    volume = "229",
    pages = "347--371",
    year = "1983"
}

@article{Bizon:2017rah,
    author = "Bizo\'n, Wojciech and Monni, Pier Francesco and Re, Emanuele and Rottoli, Luca and Torrielli, Paolo",
    title = "{Momentum-space resummation for transverse observables and the Higgs $p_\perp$ at N$^3$LL+NNLO}",
    eprint = "1705.09127",
    archivePrefix = "arXiv",
    primaryClass = "hep-ph",
    doi = "10.1007/JHEP02(2018)108",
    journal = "JHEP",
    volume = "02",
    pages = "108",
    year = "2018"
}

@article{Monni:2016ktx,
    author = "Monni, Pier Francesco and Re, Emanuele and Torrielli, Paolo",
    title = "{Higgs Transverse-Momentum Resummation in Direct Space}",
    eprint = "1604.02191",
    archivePrefix = "arXiv",
    primaryClass = "hep-ph",
    doi = "10.1103/PhysRevLett.116.242001",
    journal = "Phys. Rev. Lett.",
    volume = "116",
    number = "24",
    pages = "242001",
    year = "2016"
}

@article{Becher:2020ugp,
    author = "Becher, Thomas and Neumann, Tobias",
    title = "{Fiducial $q_T$ resummation of color-singlet processes at N$^3$LL+NNLO}",
    eprint = "2009.11437",
    archivePrefix = "arXiv",
    primaryClass = "hep-ph",
    reportNumber = "FERMILAB-PUB-20-272-T, IIT-CAPP-20-02",
    doi = "10.1007/JHEP03(2021)199",
    journal = "JHEP",
    volume = "03",
    pages = "199",
    year = "2021"
}

@article{Campbell:2019dru,
    author = "Campbell, John and Neumann, Tobias",
    title = "{Precision Phenomenology with MCFM}",
    eprint = "1909.09117",
    archivePrefix = "arXiv",
    primaryClass = "hep-ph",
    reportNumber = "FERMILAB-PUB-19-477-T, IIT-CAPP-19-03",
    doi = "10.1007/JHEP12(2019)034",
    journal = "JHEP",
    volume = "12",
    pages = "034",
    year = "2019"
}

@article{Camarda:2025lbt,
    author = "Camarda, Stefano and Ferrera, Giancarlo and Rossi, Lorenzo",
    title = "{Drell-Yan lepton pair production at low invariant masses: transverse-momentum resummation and non-perturbative effects in QCD}",
    eprint = "2508.06201",
    archivePrefix = "arXiv",
    primaryClass = "hep-ph",
    doi = "10.1007/JHEP01(2026)150",
    journal = "JHEP",
    volume = "01",
    pages = "150",
    year = "2026"
}

@article{Campbell:2023lcy,
    author = "Campbell, John and Neumann, Tobias",
    title = "{Third order QCD predictions for fiducial W-boson production}",
    eprint = "2308.15382",
    archivePrefix = "arXiv",
    primaryClass = "hep-ph",
    reportNumber = "FERMILAB-PUB-23-463-T",
    doi = "10.1007/JHEP11(2023)127",
    journal = "JHEP",
    volume = "11",
    pages = "127",
    year = "2023"
}

@article{H1:2000muc,
    author = "{H1 Collaboration}",
    collaboration = "H1",
    title = "{Deep-inelastic inclusive ep scattering at low x and a determination of $\alpha_s$}",
    eprint = "hep-ex/0012053",
    archivePrefix = "arXiv",
    reportNumber = "DESY-00-181",
    doi = "10.1007/s100520100720",
    journal = "Eur. Phys. J. C",
    volume = "21",
    pages = "33--61",
    year = "2001"
}

@article{Camarda:2021ict,
title = {Drell--Yan lepton-pair production: ${q}_{T}$ resummation at ${\mathrm{N}}^{3}\mathrm{LL}$ accuracy and fiducial cross sections at ${\mathrm{N}}^{3}\mathrm{LO}$},
  author = {Camarda, Stefano and Cieri, Leandro and Ferrera, Giancarlo},
  journal = {Phys. Rev. D},
  volume = {104},
  %issue = {11},
  pages = {L111503},
  numpages = {9},
  year = {2021},
  month = {Dec},
  publisher = {American Physical Society},
  doi = {10.1103/PhysRevD.104.L111503},
  %url = {https://link.aps.org/doi/10.1103/PhysRevD.104.L111503}
}

@article{Chen:2022cgv,
    author = "Chen, Xuan and Gehrmann, Thomas and Glover, E. W. N. and Huss, Alexander and Monni, Pier Francesco and Re, Emanuele and Rottoli, Luca and Torrielli, Paolo",
    title = "{Third-Order Fiducial Predictions for Drell-Yan Production at the LHC}",
    eprint = "2203.01565",
    archivePrefix = "arXiv",
    primaryClass = "hep-ph",
    reportNumber = "CERN-TH-2022-023, IPPP/22/08, LAPTH-009/22, KA-TP-03-2022,
  P3H-22-022, ZU-TH 07/22",
    doi = "10.1103/PhysRevLett.128.252001",
    journal = "Phys. Rev. Lett.",
    volume = "128",
    number = "25",
    pages = "252001",
    year = "2022"
}

@article{Neumann:2022lft,
    author = "Neumann, Tobias and Campbell, John",
    title = "{Fiducial Drell-Yan production at the LHC improved by transverse-momentum resummation at N$^{4}$LL$_p$+N$^{3}$LO}",
    eprint = "2207.07056",
    archivePrefix = "arXiv",
    primaryClass = "hep-ph",
    reportNumber = "FERMILAB-PUB-22-528-T",
    doi = "10.1103/PhysRevD.107.L011506",
    journal = "Phys. Rev. D",
    volume = "107",
    number = "1",
    pages = "L011506",
    year = "2023"
}

@article{NNPDF:2024nan,
    author = "{NNPDF Collaboration}",
    collaboration = "NNPDF",
    title = "{The path to $\hbox {N}^3\hbox {LO}$ parton distributions}",
    eprint = "2402.18635",
    archivePrefix = "arXiv",
    primaryClass = "hep-ph",
    reportNumber = "Nikhef-2023-020, TIF-UNIMI-2023-23, Edinburgh 2023/29, CERN-TH-2024-033",
    doi = "10.1140/epjc/s10052-024-12891-7",
    journal = "Eur. Phys. J. C",
    volume = "84",
    number = "7",
    pages = "659",
    year = "2024"
}

@article{Bonvini:2019wxf,
    author = "Bonvini, Marco and Giuli, Francesco",
    title = "{A new simple PDF parametrization: improved description of the HERA data}",
    eprint = "1902.11125",
    archivePrefix = "arXiv",
    primaryClass = "hep-ph",
    doi = "10.1140/epjp/i2019-12872-x",
    journal = "Eur. Phys. J. Plus",
    volume = "134",
    number = "10",
    pages = "531",
    year = "2019"
}

@article{Botje:2010ay,
    author = "Botje, M.",
    title = "{QCDNUM: Fast QCD Evolution and Convolution}",
    eprint = "1005.1481",
    archivePrefix = "arXiv",
    primaryClass = "hep-ph",
    reportNumber = "NIKHEF-10-002",
    doi = "10.1016/j.cpc.2010.10.020",
    journal = "Comput. Phys. Commun.",
    volume = "182",
    pages = "490--532",
    year = "2011"
}

@article{Thorne:1997ga,
    author = "Thorne, R.S. and Roberts, R.G.",
    title = "{Ordered analysis of heavy flavor production in deep-inelastic scattering}",
    eprint = "hep-ph/9709442",
    archivePrefix = "arXiv",
    reportNumber = "RAL-TR-97-049",
    doi = "10.1103/PhysRevD.57.6871",
    journal = "Phys. Rev. D",
    volume = "57",
    pages = "6871--6898",
    year = "1998"
}

@article{Thorne:2006qt,
    author = "Thorne, R. S.",
    title = "{Effect of changes of variable flavor number scheme on parton distribution functions and predicted cross sections}",
    eprint = "1201.6180",
    archivePrefix = "arXiv",
    primaryClass = "hep-ph",
    doi = "10.1103/PhysRevD.86.074017",
    journal = "Phys. Rev. D",
    volume = "86",
    pages = "074017",
    year = "2012"
}

@article{HERAFitter,
    author = "Alekhin, S. and others",
    title = "{HERAFitter}",
    eprint = "1410.4412",
    archivePrefix = "arXiv",
    primaryClass = "hep-ph",
    reportNumber = "DESY-14-188, DESY-REPORT-14-188, FERMILAB-PUB-14-603-CMS",
    doi = "10.1140/epjc/s10052-015-3480-z",
    journal = "Eur. Phys. J. C",
    volume = "75",
    number = "7",
    pages = "304",
    year = "2015"
}

@article{HERA:2009wt,
    author = "{H1 and ZEUS Collaborations}",
    collaboration = "H1, ZEUS",
    title = "{Combined measurement and QCD analysis of the inclusive $e^{\pm}p$ scattering cross sections at HERA}",
    eprint = "0911.0884",
    archivePrefix = "arXiv",
    primaryClass = "hep-ex",
    reportNumber = "DESY-09-158",
    doi = "10.1007/JHEP01(2010)109",
    journal = "JHEP",
    volume = "01",
    pages = "109",
    year = "2010"
}

@article{Aaron:2009kv,
    author = "{H1 Collaboration}",
    collaboration = "H1",
    title = "{A Precision Measurement of the Inclusive ep Scattering Cross Section at HERA}",
    eprint = "0904.3513",
    archivePrefix = "arXiv",
    primaryClass = "hep-ex",
    reportNumber = "DESY-09-005, DESY09-005",
    doi = "10.1140/epjc/s10052-009-1169-x",
    journal = "Eur. Phys. J. C",
    volume = "64",
    pages = "561--587",
    year = "2009"
}

@article{minuit,
    author = "James, F. and Roos, M.",
    title = "{Minuit - a system for function minimization and analysis of the parameter errors and correlations}",
    reportNumber = "CERN-DD-75-20",
    doi = "10.1016/0010-4655(75)90039-9",
    journal = "Comput. Phys. Commun.",
    volume = "10",
    pages = "343--367",
    year = "1975"
}

@article{GEANT4:2002zbu,
    author = "{GEANT4 Collaboration}",
    collaboration = "GEANT4",
    title = "{GEANT4--a simulation toolkit}",
    reportNumber = "SLAC-PUB-9350, FERMILAB-PUB-03-339, CERN-IT-2002-003",
    doi = "10.1016/S0168-9002(03)01368-8",
    journal = "Nucl. Instrum. Meth. A",
    volume = "506",
    pages = "250--303",
    year = "2003"
}

@article{Dyndal:2014yea,
    author = "Dyndal, Mateusz and Schoeffel, Laurent",
    title = "{The role of finite-size effects on the spectrum of equivalent photons in proton\textendash{}proton collisions at the LHC}",
    eprint = "1410.2983",
    archivePrefix = "arXiv",
    primaryClass = "hep-ph",
    doi = "10.1016/j.physletb.2014.12.019",
    journal = "Phys. Lett. B",
    volume = "741",
    pages = "66--70",
    year = "2015"
}

@article{Motyka:2017xgk,
    author = "Motyka, Leszek and Sadzikowski, Mariusz and S\l{}omi\'nski, Wojciech and Wichmann, Katarzyna",
    title = "{Evidence of quasi-partonic higher-twist effects in deep inelastic scattering at HERA at moderate $Q^2$}",
    eprint = "1707.05992",
    archivePrefix = "arXiv",
    primaryClass = "hep-ph",
    doi = "10.1140/epjc/s10052-018-5548-z",
    journal = "Eur. Phys. J. C",
    volume = "78",
    number = "1",
    pages = "80",
    year = "2018"
}

@article{Abt:2016vjh,
    author = "Abt, I. and Cooper-Sarkar, A. M. and Foster, B. and Myronenko, V. and Wichmann, K. and Wing, M.",
    title = "{Study of HERA ep data at low Q$^2$ and low $x_{Bj}$ and the need for higher-twist corrections to standard perturbative QCD fits}",
    eprint = "1604.02299",
    archivePrefix = "arXiv",
    primaryClass = "hep-ph",
    reportNumber = "DESY-16-064",
    doi = "10.1103/PhysRevD.94.034032",
    journal = "Phys. Rev. D",
    volume = "94",
    number = "3",
    pages = "034032",
    year = "2016"
}

@article{LHCb:2021huf,
    author = "{LHCb Collaboration}",
    collaboration = "LHCb",
    title = "{Precision measurement of forward $Z$ boson production in proton-proton collisions at $\sqrt{s} = 13$ TeV}",
    eprint = "2112.07458",
    archivePrefix = "arXiv",
    primaryClass = "hep-ex",
    reportNumber = "LHCb-PAPER-2021-037, CERN-EP-2021-246",
    doi = "10.1007/JHEP07(2022)026",
    journal = "JHEP",
    volume = "07",
    pages = "026",
    year = "2022"
}

@article{LHCb:2024ygc,
    author = "{LHCb Collaboration}",
    collaboration = "LHCb",
    title = "{Measurement of the effective leptonic weak mixing angle}",
    eprint = "2410.02502",
    archivePrefix = "arXiv",
    primaryClass = "hep-ex",
    reportNumber = "LHCb-PAPER-2024-028, CERN-EP-2024-230",
    doi = "10.1007/jhep12(2024)026",
    journal = "JHEP",
    volume = "12",
    pages = "026",
    year = "2024"
}

@article{Drell:1970wh,
  title = {Massive Lepton-Pair Production in Hadron-Hadron Collisions at High Energies},
  author = {Drell, Sidney D. and Yan, Tung-Mow},
  journal = {Phys. Rev. Lett.},
  volume = {25},
  %issue = {5},
  pages = {316--320},
  numpages = {0},
  year = {1970},
  month = {Aug},
  publisher = {American Physical Society},
  doi = {10.1103/PhysRevLett.25.316},
  %url = {https://link.aps.org/doi/10.1103/PhysRevLett.25.316}
}

@article{Abramowicz:2015mha,
      author         = "{H1 and ZEUS Collaborations}",
      title          = "{Combination of measurements of inclusive deep inelastic
                        ${e^{\pm }p}$ scattering cross sections and QCD analysis
                        of HERA data}",
      collaboration  = "ZEUS, H1",
      journal        = "Eur. Phys. J. C",
      volume         = "75",
      year           = "2015",
      number         = "12",
      pages          = "580",
      doi            = "10.1140/epjc/s10052-015-3710-4",
      eprint         = "1506.06042",
      archivePrefix  = "arXiv",
      primaryClass   = "hep-ex",
      reportNumber   = "DESY-15-039",
      SLACcitation   = "%%CITATION = ARXIV:1506.06042;%%"                                                                            
}

@article{Bonvini:2018iwt,
    author = "Bonvini, Marco",
    title = "{Small-$x$ phenomenology at the LHC and beyond: HELL 3.0 and the case of the Higgs cross section}",
    eprint = "1805.08785",
    archivePrefix = "arXiv",
    primaryClass = "hep-ph",
    doi = "10.1140/epjc/s10052-018-6315-x",
    journal = "Eur. Phys. J. C",
    volume = "78",
    number = "10",
    pages = "834",
    year = "2018"
}

@article{Abdolmaleki:2018jln,
      author         = "Hamed Abdolmaleki and Valerio Bertone and Daniel Britzger and Stefano Camarda and Amanda Cooper-Sarkar and Francesco Giuli and Alexander Glazov and Aleksander Kusina and Agnieszka Luszczak and Fred Olness and Andrey Sapronov and Pavel Shvydkin and Katarzyna Wichmann and Oleksandr Zenaiev and Marco Bonvini",
      title          = "{Impact of low-$x$ resummation on QCD analysis of HERA
                        data}",
      collaboration  = "xFitter Developers' Team",
      journal        = "Eur. Phys. J. C",
      volume         = "78",
      year           = "2018",
      number         = "8",
      pages          = "621",
      doi            = "10.1140/epjc/s10052-018-6090-8",
      eprint         = "1802.00064",
      archivePrefix  = "arXiv",
      primaryClass   = "hep-ph",
      SLACcitation   = "%%CITATION = ARXIV:1802.00064;%%"                                                                            
}

@article{Catani:2012qa,
    author = "Catani, Stefano and Cieri, Leandro and de Florian, Daniel and Ferrera, Giancarlo and Grazzini, Massimiliano",
    title = "{Vector-boson production at hadron colliders: hard-collinear coefficients at the NNLO}",
    eprint = "1209.0158",
    archivePrefix = "arXiv",
    primaryClass = "hep-ph",
    reportNumber = "ZU-TH-16-12",
    doi = "10.1140/epjc/s10052-012-2195-7",
    journal = "Eur. Phys. J. C",
    volume = "72",
    pages = "2195",
    year = "2012"
}

@article{Catani:2009sm,
title = {Vector Boson Production at Hadron Colliders: A Fully Exclusive QCD Calculation at Next-to-Next-to-Leading Order},
  author = {Catani, Stefano and Cieri, Leandro and Ferrera, Giancarlo and de Florian, Daniel and Grazzini, Massimiliano},
  journal = {Phys. Rev. Lett.},
  volume = {103},
  %issue = {8},
  pages = {082001},
  numpages = {4},
  year = {2009},
  month = {Aug},
  publisher = {American Physical Society},
  doi = {10.1103/PhysRevLett.103.082001},
  %url = {https://link.aps.org/doi/10.1103/PhysRevLett.103.082001}
}

@article{Duhr:2020sdp,
    author = "Duhr, Claude and Dulat, Falko and Mistlberger, Bernhard",
    title = "{Charged current Drell-Yan production at N$^{3}$LO}",
    eprint = "2007.13313",
    archivePrefix = "arXiv",
    primaryClass = "hep-ph",
    reportNumber = "CERN-TH-2020-121, SLAC-PUB-17539",
    doi = "10.1007/JHEP11(2020)143",
    journal = "JHEP",
    volume = "11",
    pages = "143",
    year = "2020"
}

@article{Baglio:2022wzu,
    author = "Baglio, Julien and Duhr, Claude and Mistlberger, Bernhard and Szafron, Robert",
    title = "{Inclusive production cross sections at N$^{3}$LO}",
    eprint = "2209.06138",
    archivePrefix = "arXiv",
    primaryClass = "hep-ph",
    reportNumber = "CERN-TH-2022-109, SLAC-PUB-17699, BONN-TH-2022-22",
    doi = "10.1007/JHEP12(2022)066",
    journal = "JHEP",
    volume = "12",
    pages = "066",
    year = "2022"
}

@article{Duhr:2021vwj,
    author = "Duhr, Claude and Mistlberger, Bernhard",
    title = "{Lepton-pair production at hadron colliders at N$^{3}$LO in QCD}",
    eprint = "2111.10379",
    archivePrefix = "arXiv",
    primaryClass = "hep-ph",
    reportNumber = "BONN-TH-2021-12, SLAC-PUB-17632",
    doi = "10.1007/JHEP03(2022)116",
    journal = "JHEP",
    volume = "03",
    pages = "116",
    year = "2022"
}

@article{Arbuzov:2012dx,
      author         = "Arbuzov, A. B. and Sadykov, R. R. and Was, Z.",
      title          = "{QED Bremsstrahlung in decays of electroweak bosons}",
      journal        = "Eur. Phys. J. C",
      volume         = "73",
      year           = "2013",
      number         = "11",
      pages          = "2625",
      doi            = "10.1140/epjc/s10052-013-2625-1",
      eprint         = "1212.6783",
      archivePrefix  = "arXiv",
      primaryClass   = "hep-ph",
      reportNumber   = "IFJPAN-IV-2012-14, CERN-PH-TH-2012-354",
      SLACcitation   = "%%CITATION = ARXIV:1212.6783;%%"          }

@article{Andonov:2004hi,
      author         = "Andonov, A. and Arbuzov, A. and Bardin, D. and
                        Bondarenko, S. and Christova, P. and Kalinovskaya, L. and
                        Nanava, G. and von Schlippe, W.",
      title          = "{SANCscope - v.1.00}",
      journal        = "Comput. Phys. Commun.",
      volume         = "174",
      year           = "2006",
      pages          = "481-517",
      doi            = "10.1016/j.cpc.2005.12.006, 10.1016/j.cpc.2007.06.010",
      note           = "[Erratum: Comput. Phys. Commun.177,623(2007)]",
      eprint         = "hep-ph/0411186",
      archivePrefix  = "arXiv",
      primaryClass   = "hep-ph",
      SLACcitation   = "%%CITATION = HEP-PH/0411186;%%"           }

@article{Bondarenko:2013nu,
      author         = "Bondarenko, Sergey G. and Sapronov, Andrey A.",
      title          = "{NLO EW and QCD proton-proton cross section calculations
                        with mcsanc-v1.01}",
      journal        = "Comput. Phys. Commun.",
      volume         = "184",
      year           = "2013",
      pages          = "2343-2350",
      doi            = "10.1016/j.cpc.2013.05.010",
      eprint         = "1301.3687",
      publisher={Elsevier BV},
      archivePrefix  = "arXiv",
      primaryClass   = "hep-ph",
      SLACcitation   = "%%CITATION = ARXIV:1301.3687;%%"          }

@article{Camarda:2019zyx,
    author = "Camarda, Stefano and others",
    title = "{DYTurbo: Fast predictions for Drell-Yan processes}",
    eprint = "1910.07049",
    archivePrefix = "arXiv",
    primaryClass = "hep-ph",
    doi = "10.1140/epjc/s10052-020-7757-5",
    journal = "Eur. Phys. J. C",
    volume = "80",
    number = "3",
    pages = "251",
    year = "2020",
    note = "[Erratum: Eur.Phys.J.C 80, 440 (2020)]"
}

@article{Camarda:2021jsw,
    author = "Camarda, Stefano and Cieri, Leandro and Ferrera, Giancarlo",
    title = "{Fiducial perturbative power corrections within the $\mathbf{q}_T$ subtraction formalism}",
    eprint = "2111.14509",
    archivePrefix = "arXiv",
    primaryClass = "hep-ph",
    reportNumber = "IFIC/21-51, FTUV-21-1129.5289",
    doi = "10.1140/epjc/s10052-022-10510-x",
    journal = "Eur. Phys. J. C",
    volume = "82",
    number = "6",
    pages = "575",
    year = "2022"
}

@article{Camarda:2023dqn,
    author = "Camarda, Stefano and Cieri, Leandro and Ferrera, Giancarlo",
    title = "{Drell\textendash{}Yan lepton-pair production: qT resummation at N4LL accuracy}",
    eprint = "2303.12781",
    archivePrefix = "arXiv",
    primaryClass = "hep-ph",
    doi = "10.1016/j.physletb.2023.138125",
    journal = "Phys. Lett. B",
    volume = "845",
    pages = "138125",
    year = "2023"
}

@article{Billis:2021ecs,
    author = "Billis, Georgios and Dehnadi, Bahman and Ebert, Markus A. and Michel, Johannes K. L. and Tackmann, Frank J.",
    title = "{Higgs $p_{T}$ Spectrum and Total Cross Section with Fiducial Cuts at Third Resummed and Fixed Order in QCD}",
    eprint = "2102.08039",
    archivePrefix = "arXiv",
    primaryClass = "hep-ph",
    reportNumber = "DESY 21-022, DESY-21-022, MPP-2021-16, MIT-CTP 5266",
    doi = "10.1103/PhysRevLett.127.072001",
    journal = "Phys. Rev. Lett.",
    volume = "127",
    number = "7",
    pages = "072001",
    year = "2021"
}

@article{Re:2021con,
    author = "Re, Emanuele and Rottoli, Luca and Torrielli, Paolo",
    title = "{Fiducial Higgs and Drell-Yan distributions at N$^3$LL$^\prime$+NNLO with RadISH}",
    eprint = "2104.07509",
    archivePrefix = "arXiv",
    primaryClass = "hep-ph",
    doi = "10.1007/JHEP09(2021)108",
    journal = "JHEP",
    volume = "09",
    pages = "108",
    year = "2021",
    month = "4"
}

@article{Collins:1984kg,
 title = {Transverse momentum distribution in Drell-Yan pair and W and Z boson production},
journal = {Nuclear Physics B},
volume = {250},
number = {1},
pages = {199-224},
year = {1985},
issn = {0550-3213},
doi = {https://doi.org/10.1016/0550-3213(85)90479-1},
author = {{J. C. Collins, D. E. Soper, and G. Sterman}},
}

@article{Collins:2014jpa,
    author = "Collins, John and Rogers, Ted",
    title = "{Understanding the large-distance behavior of transverse-momentum-dependent parton densities and the Collins-Soper evolution kernel}",
    eprint = "1412.3820",
    archivePrefix = "arXiv",
    primaryClass = "hep-ph",
    reportNumber = "YITP-WSB-14-45, JLAB-THY-15-2001",
    doi = "10.1103/PhysRevD.91.074020",
    journal = "Phys. Rev. D",
    volume = "91",
    number = "7",
    pages = "074020",
    year = "2015"
}

@article{Konychev:2005iy,
    author = "Konychev, Anton V. and Nadolsky, Pavel M.",
    title = "{Universality of the Collins-Soper-Sterman nonperturbative function in vector boson production}",
    eprint = "hep-ph/0506225",
    archivePrefix = "arXiv",
    reportNumber = "ANL-HEP-PR-05-52",
    doi = "10.1016/j.physletb.2005.12.063",
    journal = "Phys. Lett. B",
    volume = "633",
    pages = "710--714",
    year = "2006"
}

@article{Collins:1981va,
title = {Back-to-back jets: Fourier transform from $b$ to $k_{T}$},
journal = {Nuclear Physics B},
volume = {197},
number = {3},
pages = {446-476},
year = {1982},
issn = {0550-3213},
doi = {https://doi.org/10.1016/0550-3213(82)90453-9},
author = {John C. Collins and Davison E. Soper},
}

@article{Hou:2019efy,
    author = "Hou, Tie-Jiun and others",
    title = "{New CTEQ global analysis of quantum chromodynamics with high-precision data from the LHC}",
    eprint = "1912.10053",
    archivePrefix = "arXiv",
    primaryClass = "hep-ph",
    reportNumber = "MSUHEP-19-025, PITT-PACC-1911, SMU-HEP-19-03",
    doi = "10.1103/PhysRevD.103.014013",
    journal = "Phys. Rev. D",
    volume = "103",
    number = "1",
    pages = "014013",
    year = "2021"
}

@article{Ball:2021leu,
    author = "{NNPDF Collaboration}",
    title = "{The path to proton structure at 1\% accuracy}",
    eprint = "2109.02653",
    archivePrefix = "arXiv",
    primaryClass = "hep-ph",
    reportNumber = "Edinburgh 2021/12, Nikhef-2021-013, TIF-UNIMI-2021-11",
    doi = "10.1140/epjc/s10052-022-10328-7",
    journal = "Eur. Phys. J. C",
    volume = "82",
    number = "5",
    pages = "428",
    year = "2022"
}

@article{Ball:2017otu,
    author = "Ball, Richard D. and Bertone, Valerio and Bonvini, Marco and Marzani, Simone and Rojo, Juan and Rottoli, Luca",
    title = "{Parton distributions with small-x resummation: evidence for BFKL dynamics in HERA data}",
    eprint = "1710.05935",
    archivePrefix = "arXiv",
    primaryClass = "hep-ph",
    reportNumber = "EDINBURGH-2017-15, NIKHEF-2017-027, OUTP-17-12P",
    doi = "10.1140/epjc/s10052-018-5774-4",
    journal = "Eur. Phys. J. C",
    volume = "78",
    number = "4",
    pages = "321",
    year = "2018"
}

@article{Alekhin:2017kpj,
    author = {Alekhin, S. and Bl\"umlein, J. and Moch, S. and Placakyte, R.},
    title = "{Parton distribution functions, $\alpha_s$, and heavy-quark masses for LHC Run II}",
    eprint = "1701.05838",
    archivePrefix = "arXiv",
    primaryClass = "hep-ph",
    reportNumber = "DESY-16-179, DO-TH-16-13",
    doi = "10.1103/PhysRevD.96.014011",
    journal = "Phys. Rev. D",
    volume = "96",
    number = "1",
    pages = "014011",
    year = "2017"
}

@article{0904.0929,
   author="{H1 Collaboration}",
   title="{Measurement of the inclusive ep scattering cross section at low Q$^2$ and x at HERA}",
   volume={63},
   DOI={10.1140/epjc/s10052-009-1128-6},
   number={4},
   journal={Eur. Phys. J. C},
   year={2009},
   eprint = "0904.0929",
   archivePrefix = "arXiv",
   primaryClass = "hep-ex",
}

@article{Breitweg_2000,
   author="{ZEUS Collaboration}",
   title="{Measurement of the proton structure function F$_2$ at very low Q$^2$ at HERA}",
   volume={487},
   DOI={10.1016/s0370-2693(00)00793-0},
   number={1-2},
   journal={Phys. Lett. B},
   publisher={Elsevier BV},
   year={2000},
   eprint = "hep-ex/0005018",
   archivePrefix = "arXiv",
   primaryClass = "hep-ex",
}

@Article{Ball:2022oua,
      author         = "Ball, Richard D and others",
      title          = "{The PDF4LHC21 combination of global PDF fits for the LHC Run III}",
      journal        = "J. Phys. G",
      volume         = "49",
      year           = "2022",
      pages          = "080501",
      doi            = "10.1088/1361-6471/ac7216",
      eprint         = "2203.05506",
      archivePrefix  = "arXiv",
      primaryClass   = "hep-ph",
      reportNumber   = "Edinburgh 2021/31, FERMILAB-PUB-22-121-QIS-SCD-T, MSUHEP-22-010,
                        Nikhef 2021-033, SMU-HEP-22-01",
      SLACcitation   = "%%CITATION = ARXIV:2203.05506;%%"
}

@article{Lai:2010vv,
      author         = "Lai, H.-L. and others",
      title          = "{New parton distributions for collider physics}",
      journal        = "Phys. Rev. D",
      volume         = "82",
      pages          = "074024",
      doi            = "10.1103/PhysRevD.82.074024",
      year           = "2010",
      eprint         = "1007.2241",
      archivePrefix  = "arXiv",
      primaryClass   = "hep-ph",
      reportNumber   = "MSUHEP-100707, SMU-HEP-10-10",
      SLACcitation   = "%%CITATION = ARXIV:1007.2241;%%",
}

@article{Dulat:2015mca,
      author         = "Dulat, Sayipjamal and Hou, Tie-Jiun and Gao, Jun and
                        Guzzi, Marco and Huston, Joey and Nadolsky, Pavel and
                        Pumplin, Jon and Schmidt, Carl and Stump, Daniel and Yuan,
                        C. P.",
      title          = "{New parton distribution functions from a global analysis
                        of quantum chromodynamics}",
      journal        = "Phys. Rev. D",
      volume         = "93",
      year           = "2016",
      number         = "3",
      pages          = "033006",
      doi            = "10.1103/PhysRevD.93.033006",
      eprint         = "1506.07443",
      archivePrefix  = "arXiv",
      primaryClass   = "hep-ph",
      SLACcitation   = "%%CITATION = ARXIV:1506.07443;%%"
}

@article{Martin:2009iq,
      author         = "Martin, A. D. and Stirling, W. J. and Thorne, R. S. and Watt, G.",
      title          = "{Parton distributions for the LHC}",
      journal        = "Eur. Phys. J. C",
      volume         = "63",
      year           = "2009",
      pages          = "189",
      doi            = "10.1140/epjc/s10052-009-1072-5",
      eprint         = "0901.0002",
      archivePrefix  = "arXiv",
      primaryClass   = "hep-ph",
      reportNumber   = "IPPP-08-95, DCPT-08-190, CAVENDISH-HEP-08-16",
      SLACcitation   = "%%CITATION = ARXIV:0901.0002;%%"
}

@Article{Bailey:2020ooq,
    author = "Bailey, S. and Cridge, T. and Harland-Lang, L. A. and Martin, A. D. and Thorne, R. S.",
    title = "{Parton distributions from LHC, HERA, Tevatron and fixed target data: MSHT20 PDFs}",
    eprint = "2012.04684",
    archivePrefix = "arXiv",
    primaryClass = "hep-ph",
    reportNumber = "IPPP/20/58",
    doi = "10.1140/epjc/s10052-021-09057-0",
    journal = "Eur. Phys. J. C",
    volume = "81",
    pages = "341",
    year = "2021"
}

@article{Ball:2014uwa,
      author         = "{NNPDF Collaboration} and Ball, Richard D. and others",
      title          = "{Parton distributions for the LHC run II}",
      journal        = "JHEP",
      volume         = "04",
      year           = "2015",
      pages          = "040",
      doi            = "10.1007/JHEP04(2015)040",
      eprint         = "1410.8849",
      archivePrefix  = "arXiv",
      primaryClass   = "hep-ph",
      reportNumber   = "EDINBURGH-2014-15, IFUM-1034-FT, CERN-PH-TH-2013-253,
                        OUTP-14-11P, CAVENDISH-HEP-14-11",
      SLACcitation   = "%%CITATION = ARXIV:1410.8849;%%"
}

@Article{Sjostrand:2007gs,
	author    = "Sj{\"o}strand, T. and Mrenna, S. and Skands, P.",
	title     = "{A brief introduction to PYTHIA 8.1}",
	journal   = "Comput. Phys. Commun.",
	volume    = "178",
	year      = "2008",
	pages     = "852-867",
	eprint    = "0710.3820",
	archivePrefix = "arXiv",
	primaryClass  =  "hep-ph",
	doi       = "10.1016/j.cpc.2008.01.036",
	SLACcitation  = "%%CITATION = 0710.3820;%%"
}

@article{Sjostrand:2014zea,
      author         = "Sj{\"o}strand, Torbj{\"o}rn and Ask, Stefan and Christiansen,
                        Jesper R. and Corke, Richard and Desai, Nishita and Ilten,
                        Philip and Mrenna, Stephen and Prestel, Stefan and
                        Rasmussen, Christine O. and Skands, Peter Z.",
      title          = "{An introduction to PYTHIA 8.2}",
      journal        = "Comput. Phys. Commun.",
      volume         = "191",
      year           = "2015",
      pages          = "159",
      doi            = "10.1016/j.cpc.2015.01.024",
      eprint         = "1410.3012",
      archivePrefix  = "arXiv",
      primaryClass   = "hep-ph",
      reportNumber   = "LU-TP-14-36, MCNET-14-22, CERN-PH-TH-2014-190,
                        FERMILAB-PUB-14-316-CD, DESY-14-178, SLAC-PUB-16122,
                        --FERMILAB-PUB-14-316-CD",
      SLACcitation   = "%%CITATION = ARXIV:1410.3012;%%"
}

@Article{Lange:2001uf,
      author         = "Lange, D. J.",
      title          = "{The EvtGen particle decay simulation package}",
      booktitle      = "{Proceedings, 7th International Conference on B physics
                        at hadron machines (BEAUTY 2000)}",
      journal        = "Nucl. Instrum. Meth. A",
      volume         = "462",
      year           = "2001",
      pages          = "152",
      doi            = "10.1016/S0168-9002(01)00089-4",
      SLACcitation   = "%%CITATION = NUIMA,A462,152;%%"
}

@article{Golonka:2005pn,
      author         = "Golonka, Piotr and Was, Zbigniew",
      title          = "{PHOTOS Monte Carlo: a precision tool for QED corrections
                        in \(Z\) and \(W\) decays}",
      journal        = "Eur. Phys. J. C",
      volume         = "45",
      year           = "2006",
      pages          = "97-107",
      doi            = "10.1140/epjc/s2005-02396-4",
      eprint         = "hep-ph/0506026",
      archivePrefix  = "arXiv",
      reportNumber   = "IFJPAN-V-05-01, CERN-PH-TH-2005-091",
      SLACcitation   = "%%CITATION = HEP-PH/0506026;%%"
}

@Article{Bahr:2008pv,
      author         = "B{\"a}hr, M. and others",
      title          = "{Herwig++ physics and manual}",
      journal        = "Eur. Phys. J. C",
      volume         = "58",
      year           = "2008",
      pages          = "639",
      doi            = "10.1140/epjc/s10052-008-0798-9",
      eprint         = "0803.0883",
      archivePrefix  = "arXiv",
      primaryClass   = "hep-ph",
      reportNumber   = "CERN-PH-TH-2008-038, CAVENDISH-HEP-08-03, KA-TP-05-2008,
                        DCPT-08-22, IPPP-08-11, CP3-08-05",
      SLACcitation   = "%%CITATION = ARXIV:0803.0883;%%"
}

@Article{Nason:2004rx,
      author         = "Nason, Paolo",
      title          = "{A new method for combining NLO QCD with shower Monte Carlo algorithms}",
      journal        = "JHEP",
      volume         = "11",
      pages          = "040",
      doi            = "10.1088/1126-6708/2004/11/040",
      year           = "2004",
      eprint         = "hep-ph/0409146",
      archivePrefix  = "arXiv",
}

@Article{Frixione:2007vw,
      author         = "Frixione, Stefano and Nason, Paolo and Oleari, Carlo",
      title          = "{Matching NLO QCD computations with parton shower
                        simulations: the POWHEG method}",
      journal        = "JHEP",
      volume         = "11",
      pages          = "070",
      doi            = "10.1088/1126-6708/2007/11/070",
      year           = "2007",
      eprint         = "0709.2092",
      archivePrefix  = "arXiv",
      primaryClass   = "hep-ph",
}

@Article{Alioli:2010xd,
      author         = "Alioli, Simone and Nason, Paolo and Oleari, Carlo and Re,
                        Emanuele",
      title          = "{A general framework for implementing NLO calculations in
                        shower Monte Carlo programs: the POWHEG BOX}",
      journal        = "JHEP",
      volume         = "06",
      pages          = "043",
      doi            = "10.1007/JHEP06(2010)043",
      year           = "2010",
      eprint         = "1002.2581",
      archivePrefix  = "arXiv",
      primaryClass   = "hep-ph",
}

@article{Alioli:2008gx,
      author         = "Alioli, Simone and Nason, Paolo and Oleari, Carlo and Re,
                        Emanuele",
      title          = "{NLO vector-boson production matched with shower in
                        POWHEG}",
      journal        = "JHEP",
      volume         = "07",
      year           = "2008",
      pages          = "060",
      doi            = "10.1088/1126-6708/2008/07/060",
      eprint         = "0805.4802",
      archivePrefix  = "arXiv",
      primaryClass   = "hep-ph",
      reportNumber   = "NSF-KITP-08-74",
      SLACcitation   = "%%CITATION = ARXIV:0805.4802;%%"
}

@article{Anastasiou:2003ds,
      author         = "Anastasiou, Charalampos and Dixon, Lance and Melnikov,
                        Kirill and Petriello, Frank",
      title          = "{High-precision QCD at hadron colliders: Electroweak
                        gauge boson rapidity distributions at next-to-next-to leading order}",
      journal        = "Phys. Rev. D",
      volume         = "69",
      year           = "2004",
      pages          = "094008",
      doi            = "10.1103/PhysRevD.69.094008",
      eprint         = "hep-ph/0312266",
      archivePrefix  = "arXiv",
      reportNumber   = "SLAC-PUB-10288, UH-511-1042-03",
      SLACcitation   = "%%CITATION = HEP-PH/0312266;%%"
}

@article{Frixione:2007nw,
      author         = "Frixione, Stefano and Ridolfi, Giovanni and Nason, Paolo",
      title          = "{A positive-weight next-to-leading-order Monte Carlo for
                        heavy flavour hadroproduction}",
      journal        = "JHEP",
      volume         = "09",
      pages          = "126",
      doi            = "10.1088/1126-6708/2007/09/126",
      year           = "2007",
      eprint         = "0707.3088",
      archivePrefix  = "arXiv",
      primaryClass   = "hep-ph",
      SLACcitation   = "%%CITATION = ARXIV:0707.3088;%%",
}

@Article{Hoeche:2009rj,
      author         = "H{\"o}che, Stefan and Krauss, Frank and Schumann, Steffen and Siegert, Frank",
      title          = "{QCD matrix elements and truncated showers}",
      journal        = "JHEP",
      volume         = "05",
      pages          = "053",
      doi            = "10.1088/1126-6708/2009/05/053",
      year           = "2009",
      eprint         = "0903.1219",
      archivePrefix  = "arXiv",
      primaryClass   = "hep-ph",
}

@Article{Schumann:2007mg,
      author         = "Schumann, Steffen and Krauss, Frank",
      title          = "{A parton shower algorithm based on Catani--Seymour dipole factorisation}",
      journal        = "JHEP",
      volume         = "03",
      pages          = "038",
      doi            = "10.1088/1126-6708/2008/03/038",
      year           = "2008",
      eprint         = "0709.1027",
      archivePrefix  = "arXiv",
      primaryClass   = "hep-ph",
}

@article{Hoeche:2012yf,
      author         = "H{\"o}che, Stefan and Krauss, Frank and Sch{\"o}nherr, Marek and
                        Siegert, Frank",
      title          = "{QCD matrix elements + parton showers. The NLO case}",
      journal        = "JHEP",
      volume         = "04",
      year           = "2013",
      pages          = "027",
      doi            = "10.1007/JHEP04(2013)027",
      eprint         = "1207.5030",
      archivePrefix  = "arXiv",
      primaryClass   = "hep-ph",
      reportNumber   = "SLAC-PUB-15191, IPPP-12-52, DCPT-12-104, LPN12-081,
                        FR-PHENO-2012-017, MCNET-12-09, --FR-PHENO-2012-017",
      SLACcitation   = "%%CITATION = ARXIV:1207.5030;%%"
}

@article{Bothmann:2019yzt,
      author = "Bothmann, Enrico and others",
      title = "{Event generation with Sherpa 2.2}",
      journal = "SciPost Phys.",
      volume = "7",
      year = "2019",
      number = "3",
      pages = "034",
      doi = "10.21468/SciPostPhys.7.3.034",
      reportNumber = "FERMILAB-PUB-19-218-T, SLAC-PUB-17433, IPPP/19/42, MCNET-19-11",
      eprint = "1905.09127",
      archivePrefix = "arXiv",
      primaryClass = "hep-ph",
}

@article{Hoeche:2011fd,
      author         = "H{\"o}che, Stefan and Krauss, Frank and Sch{\"o}nherr, Marek and
                        Siegert, Frank",
      title          = "{A critical appraisal of NLO+PS matching methods}",
      journal        = "JHEP",
      volume         = "09",
      year           = "2012",
      pages          = "049",
      doi            = "10.1007/JHEP09(2012)049",
      eprint         = "1111.1220",
      archivePrefix  = "arXiv",
      primaryClass   = "hep-ph",
      reportNumber   = "SLAC-PUB-14661, IPPP-11-67, DCPT-11-134, LPN11-58,
                        FR-PHENO-2011-019, MCNET-11-24",
      SLACcitation   = "%%CITATION = ARXIV:1111.1220;%%"
}

@article{Catani:2001cc,
      author         = "Catani, S. and Krauss, F. and Webber, B. R. and Kuhn, R.",
      title          = "{QCD Matrix Elements + Parton Showers}",
      journal        = "JHEP",
      volume         = "11",
      year           = "2001",
      pages          = "063",
      doi            = "10.1088/1126-6708/2001/11/063",
      eprint         = "hep-ph/0109231",
      archivePrefix  = "arXiv",
      reportNumber   = "CERN-TH-2000-367, CAVENDISH-HEP-00-03",
      SLACcitation   = "%%CITATION = HEP-PH/0109231;%%"
}

@article{Davidson:2010ew,
      author         = "Davidson, N. and Przedzinski, T. and Was, Z.",
      title          = "{PHOTOS interface in C++: Technical and physics documentation}",
      journal        = "Comput. Phys. Commun.",
      volume         = "199",
      year           = "2016",
      pages          = "86-101",
      doi            = "10.1016/j.cpc.2015.09.013",
      eprint         = "1011.0937",
      archivePrefix  = "arXiv",
      primaryClass   = "hep-ph",
      reportNumber   = "CERN-PH-TH-2010-261, IFJPAN-IV-2010-6",
      SLACcitation   = "%%CITATION = ARXIV:1011.0937;%%",
}

@article{Catani:2007vq,
      author         = "Catani, Stefano and Grazzini, Massimiliano",
      title          = "{Next-to-Next-to-Leading-Order Subtraction Formalism in Hadron Collisions and
                        its Application to Higgs-Boson Production at the Large Hadron Collider}",
      journal        = "Phys. Rev. Lett.",
      volume         = "98",
      year           = "2007",
      pages          = "222002",
      doi            = "10.1103/PhysRevLett.98.222002",
      eprint         = "hep-ph/0703012",
      archivePrefix  = "arXiv",
      SLACcitation   = "%%CITATION = HEP-PH/0703012;%%"
}

@article{DAgostini:1994fjx,
      author         = "D'Agostini, G.",
      title          = "{A multidimensional unfolding method based on Bayes' theorem}",
      journal        = "Nucl. Instrum. Meth. A",
      volume         = "362",
      year           = "1995",
      pages          = "487-498",
      doi            = "10.1016/0168-9002(95)00274-X",
      reportNumber   = "DESY-94-099",
      SLACcitation   = "%%CITATION = NUIMA,A362,487;%%"
}

@Article{PERF-2007-01,
    author         = "{ATLAS Collaboration}",
    title          = "{The ATLAS Experiment at the CERN Large Hadron Collider}",
    journal        = "JINST",
    volume         = "3",
    year           = "2008",
    pages          = "S08003",
    doi            = "10.1088/1748-0221/3/08/S08003",
    primaryClass   = "hep-ex",
}

@Article{SOFT-2010-01,
    author         = "{ATLAS Collaboration}",
    title          = "{The ATLAS Simulation Infrastructure}",
    journal        = "Eur. Phys. J. C",
    volume         = "70",
    year           = "2010",
    pages          = "823",
    doi            = "10.1140/epjc/s10052-010-1429-9",
    eprint         = "1005.4568",
    archivePrefix  = "arXiv",
    primaryClass   = "physics.ins-det",
}

@Article{STDM-2011-41,
    author         = "{ATLAS Collaboration}",
    title          = "{Measurement of the low-mass Drell--Yan differential cross section at \(\sqrt{s} = 7\,\text{TeV}\) using the ATLAS detector}",
    journal        = "JHEP",
    volume         = "06",
    year           = "2014",
    pages          = "112",
    doi            = "10.1007/JHEP06(2014)112",
    reportNumber   = "CERN-PH-EP-2014-020",
    eprint         = "1404.1212",
    archivePrefix  = "arXiv",
    primaryClass   = "hep-ex",
}

@Article{STDM-2012-10,
    author         = "{ATLAS Collaboration}",
    title          = "{Measurement of the high-mass Drell--Yan differential cross-section in \(pp\) collisions at \(\sqrt{s} = 7\,\text{TeV}\) with the ATLAS detector}",
    journal        = "Phys. Lett. B",
    volume         = "725",
    year           = "2013",
    pages          = "223",
    doi            = "10.1016/j.physletb.2013.07.049",
    reportNumber   = "CERN-PH-EP-2013-064",
    eprint         = "1305.4192",
    archivePrefix  = "arXiv",
    primaryClass   = "hep-ex",
}

@Article{STDM-2012-20,
    author         = "{ATLAS Collaboration}",
    title          = "{Precision measurement and interpretation of inclusive \(W^+\), \(W^-\) and \(Z/\gamma^*\) production cross sections with the ATLAS detector}",
    journal        = "Eur. Phys. J. C",
    volume         = "77",
    year           = "2017",
    pages          = "367",
    doi            = "10.1140/epjc/s10052-017-4911-9",
    reportNumber   = "CERN-EP-2016-272",
    eprint         = "1612.03016",
    archivePrefix  = "arXiv",
    primaryClass   = "hep-ex",
}

@Article{STDM-2012-23,
    author         = "{ATLAS Collaboration}",
    title          = "{Measurement of the \(Z/\gamma^*\) boson transverse momentum distribution in \(pp\) collisions at \(\sqrt{s} = 7\,\text{TeV}\) with the ATLAS detector}",
    journal        = "JHEP",
    volume         = "09",
    year           = "2014",
    pages          = "145",
    doi            = "10.1007/JHEP09(2014)145",
    reportNumber   = "CERN-PH-EP-2014-075",
    eprint         = "1406.3660",
    archivePrefix  = "arXiv",
    primaryClass   = "hep-ex",
}

@Article{STDM-2014-06,
    author         = "{ATLAS Collaboration}",
    title          = "{Measurement of the double-differential high-mass Drell--Yan cross section in \(pp\) collisions at \(\sqrt{s} = 8\,\text{TeV}\) with the ATLAS detector}",
    journal        = "JHEP",
    volume         = "08",
    year           = "2016",
    pages          = "009",
    doi            = "10.1007/JHEP08(2016)009",
    reportNumber   = "CERN-EP-2016-079",
    eprint         = "1606.01736",
    archivePrefix  = "arXiv",
    primaryClass   = "hep-ex",
}

@Article{STDM-2014-12,
    author         = "{ATLAS Collaboration}",
    title          = "{Measurement of the transverse momentum and \(\phi^*_{\eta}\) distributions of Drell--Yan lepton pairs in proton--proton collisions at \(\sqrt{s} = 8\,\text{TeV}\) with the ATLAS detector}",
    journal        = "Eur. Phys. J. C",
    volume         = "76",
    year           = "2016",
    pages          = "291",
    doi            = "10.1140/epjc/s10052-016-4070-4",
    reportNumber   = "CERN-PH-EP-2015-275",
    eprint         = "1512.02192",
    archivePrefix  = "arXiv",
    primaryClass   = "hep-ex",
}

@Article{PERF-2015-10,
    author         = "{ATLAS Collaboration}",
    title          = "{Muon reconstruction performance of the ATLAS detector in proton--proton collision data at \(\sqrt{s} = 13\,\text{TeV}\)}",
    journal        = "Eur. Phys. J. C",
    volume         = "76",
    year           = "2016",
    pages          = "292",
    doi            = "10.1140/epjc/s10052-016-4120-y",
    reportNumber   = "CERN-EP-2016-033",
    eprint         = "1603.05598",
    archivePrefix  = "arXiv",
    primaryClass   = "hep-ex",
}

@Article{STDM-2015-03,
    author         = "{ATLAS Collaboration}",
    title          = "{Measurement of \(W^{\pm}\) and \(Z\)-boson production cross sections in \(pp\) collisions at \(\sqrt{s} = 13\,\text{TeV}\) with the ATLAS detector}",
    journal        = "Phys. Lett. B",
    volume         = "759",
    year           = "2016",
    pages          = "601",
    doi            = "10.1016/j.physletb.2016.06.023",
    reportNumber   = "CERN-EP-2016-069",
    eprint         = "1603.09222",
    archivePrefix  = "arXiv",
    primaryClass   = "hep-ex",
}

@Article{STDM-2016-04,
    author         = "{ATLAS Collaboration}",
    title          = "{Measurement of the Drell--Yan triple-differential cross section in \(pp\) collisions at \(\sqrt{s} = 8\,\text{TeV}\)}",
    journal        = "JHEP",
    volume         = "12",
    year           = "2017",
    pages          = "059",
    doi            = "10.1007/JHEP12(2017)059",
    reportNumber   = "CERN-EP-2017-152",
    eprint         = "1710.05167",
    archivePrefix  = "arXiv",
    primaryClass   = "hep-ex",
}

@Article{STDM-2016-13,
    author         = "{ATLAS Collaboration}",
    title          = "{Measurement of the exclusive \(\gamma \gamma \rightarrow \mu^{+} \mu^{-}\) process in proton--proton collisions at \(\sqrt{s} = 13\,\text{TeV}\) with the ATLAS detector}",
    journal        = "Phys. Lett. B",
    volume         = "777",
    year           = "2018",
    pages          = "303",
    doi            = "10.1016/j.physletb.2017.12.043",
    reportNumber   = "CERN-EP-2017-151",
    eprint         = "1708.04053",
    archivePrefix  = "arXiv",
    primaryClass   = "hep-ex",
}

@Article{TRIG-2016-01,
    author         = "{ATLAS Collaboration}",
    title          = "{Performance of the ATLAS trigger system in 2015}",
    journal        = "Eur. Phys. J. C",
    volume         = "77",
    year           = "2017",
    pages          = "317",
    doi            = "10.1140/epjc/s10052-017-4852-3",
    reportNumber   = "CERN-EP-2016-241",
    eprint         = "1611.09661",
    archivePrefix  = "arXiv",
    primaryClass   = "hep-ex",
}

@Article{STDM-2017-13,
    author         = "{ATLAS Collaboration}",
    title          = "{Measurement of the cross-section and charge asymmetry of \(W\) bosons produced in proton--proton collisions at \(\sqrt{s} = 8\,\text{TeV}\) with the ATLAS detector}",
    journal        = "Eur. Phys. J. C",
    volume         = "79",
    year           = "2019",
    pages          = "760",
    doi            = "10.1140/epjc/s10052-019-7199-0",
    reportNumber   = "CERN-EP-2019-053",
    eprint         = "1904.05631",
    archivePrefix  = "arXiv",
    primaryClass   = "hep-ex",
}

@Article{MUON-2018-03,
    author         = "{ATLAS Collaboration}",
    title          = "{Muon reconstruction and identification efficiency in ATLAS using the full Run~2 \(pp\) collision data set at \(\sqrt{s} = 13\,\text{TeV}\)}",
    journal        = "Eur. Phys. J. C",
    volume         = "81",
    year           = "2021",
    pages          = "578",
    doi            = "10.1140/epjc/s10052-021-09233-2",
    reportNumber   = "CERN-EP-2020-199",
    eprint         = "2012.00578",
    archivePrefix  = "arXiv",
    primaryClass   = "hep-ex",
}

@Article{PIX-2018-001,
    author         = "Abbott, B. and others",
    title          = "{Production and integration of the ATLAS Insertable B-Layer}",
    journal        = "JINST",
    volume         = "13",
    year           = "2018",
    pages          = "T05008",
    doi            = "10.1088/1748-0221/13/05/T05008",
    eprint         = "1803.00844",
    archivePrefix  = "arXiv",
    primaryClass   = "physics.ins-det",
}

@Article{STDM-2018-05,
    author         = "{ATLAS Collaboration}",
    title          = "{A precise measurement of the \(Z\)-boson double-differential transverse momentum and rapidity distributions in the full phase space of the decay leptons with the ATLAS experiment at \(\sqrt{s} = 8\,\text{TeV}\)}",
    journal        = "Eur. Phys. J. C",
    volume         = "84",
    year           = "2024",
    pages          = "315",
    doi            = "10.1140/epjc/s10052-024-12438-w",
    reportNumber   = "CERN-EP-2023-171",
    eprint         = "2309.09318",
    archivePrefix  = "arXiv",
    primaryClass   = "hep-ex",
}

@Article{STDM-2018-06,
    author         = "{ATLAS Collaboration}",
    title          = "{Measurement of \(W^{\pm}\)-boson and \(Z\)-boson production cross-sections in \(pp\) collisions at \(\sqrt{s} = 2.76\,\text{TeV}\) with the ATLAS detector}",
    journal        = "Eur. Phys. J. C",
    volume         = "79",
    year           = "2019",
    pages          = "901",
    doi            = "10.1140/epjc/s10052-019-7399-7",
    reportNumber   = "CERN-EP-2019-095",
    eprint         = "1907.03567",
    archivePrefix  = "arXiv",
    primaryClass   = "hep-ex",
}

@Article{STDM-2018-14,
    author         = "{ATLAS Collaboration}",
    title          = "{Measurement of the transverse momentum distribution of Drell--Yan lepton pairs in proton--proton collisions at \(\sqrt{s} = 13\,\text{TeV}\) with the ATLAS detector}",
    journal        = "Eur. Phys. J. C",
    volume         = "80",
    year           = "2020",
    pages          = "616",
    doi            = "10.1140/epjc/s10052-020-8001-z",
    reportNumber   = "CERN-EP-2019-223",
    eprint         = "1912.02844",
    archivePrefix  = "arXiv",
    primaryClass   = "hep-ex",
}

@Article{STDM-2018-17,
    author         = "{ATLAS Collaboration}",
    title          = "{Precise measurements of \(W\)- and \(Z\)-boson transverse momentum spectra with the ATLAS detector using \(pp\) collisions at \(\sqrt{s} = 5.02\,\text{TeV}\) and \(13\,\text{TeV}\)}",
    journal        = "Eur. Phys. J. C",
    volume         = "84",
    year           = "2024",
    pages          = "1126",
    doi            = "10.1140/epjc/s10052-024-13414-0",
    reportNumber   = "CERN-EP-2024-080",
    eprint         = "2404.06204",
    archivePrefix  = "arXiv",
    primaryClass   = "hep-ex",
}

@Article{STDM-2018-41,
    author         = "{ATLAS Collaboration}",
    title          = "{Measurement of double-differential charged-current Drell--Yan cross-sections at high transverse masses in \(pp\) collisions at \(\sqrt{s} = 13\,\text{TeV}\) with the ATLAS detector}",
    journal        = "JHEP",
    volume         = "07",
    year           = "2025",
    pages          = "026",
    doi            = "10.1007/JHEP07(2025)026",
    reportNumber   = "CERN-EP-2025-032",
    eprint         = "2502.21088",
    archivePrefix  = "arXiv",
    primaryClass   = "hep-ex",
}

@Article{TRIG-2018-01,
    author         = "{ATLAS Collaboration}",
    title          = "{Performance of the ATLAS muon triggers in Run~2}",
    journal        = "JINST",
    volume         = "15",
    year           = "2020",
    pages          = "P09015",
    doi            = "10.1088/1748-0221/15/09/p09015",
    reportNumber   = "CERN-EP-2020-031",
    eprint         = "2004.13447",
    archivePrefix  = "arXiv",
    primaryClass   = "physics.ins-det",
}

@Article{STDM-2019-24,
    author         = "{ATLAS Collaboration}",
    title          = "{Measurement of the \(W\)-boson mass and width with the ATLAS detector using proton--proton collisions at \(\sqrt{s} = 7\,\text{TeV}\)}",
    journal        = "Eur. Phys. J. C",
    volume         = "84",
    year           = "2024",
    pages          = "1309",
    doi            = "10.1140/epjc/s10052-024-13190-x",
    reportNumber   = "CERN-EP-2024-074",
    eprint         = "2403.15085",
    archivePrefix  = "arXiv",
    primaryClass   = "hep-ex",
}

@Article{STDM-2020-32,
    author         = "{ATLAS Collaboration}",
    title          = "{Determination of the parton distribution functions of the proton using diverse ATLAS data from \(pp\) collisions at \(\sqrt{s} = 7, 8\) and \(13\,\text{TeV}\)}",
    journal        = "Eur. Phys. J. C",
    volume         = "82",
    year           = "2022",
    pages          = "438",
    doi            = "10.1140/epjc/s10052-022-10217-z",
    reportNumber   = "CERN-EP-2021-239",
    eprint         = "2112.11266",
    archivePrefix  = "arXiv",
    primaryClass   = "hep-ex",
}

@Article{DAPR-2021-01,
    author         = "{ATLAS Collaboration}",
    title          = "{Luminosity determination in \(pp\) collisions at \(\sqrt{s} = 13\,\text{TeV}\) using the ATLAS detector at the LHC}",
    journal        = "Eur. Phys. J. C",
    volume         = "83",
    year           = "2023",
    pages          = "982",
    doi            = "10.1140/epjc/s10052-023-11747-w",
    reportNumber   = "CERN-EP-2022-281",
    eprint         = "2212.09379",
    archivePrefix  = "arXiv",
    primaryClass   = "hep-ex",
}

@Article{MUON-2022-01,
    author         = "{ATLAS Collaboration}",
    title          = "{Studies of the muon momentum calibration and performance of the ATLAS detector with \(pp\) collisions at \(\sqrt{s} = 13\,\text{TeV}\)}",
    journal        = "Eur. Phys. J. C",
    volume         = "83",
    year           = "2023",
    pages          = "686",
    doi            = "10.1140/epjc/s10052-023-11584-x",
    reportNumber   = "CERN-EP-2022-274",
    eprint         = "2212.07338",
    archivePrefix  = "arXiv",
    primaryClass   = "hep-ex",
}

@Article{STDM-2023-01,
    author         = "{ATLAS Collaboration}",
    title          = "{A precise determination of the strong-coupling constant from the recoil of \(Z\) bosons with the ATLAS experiment at \(\sqrt{s} = 8\,\text{TeV}\)}",
    year           = "2023",
    eprint         = "2309.12986",
    archivePrefix  = "arXiv",
    primaryClass   = "hep-ex",
}

@Article{STDM-2023-16,
    author         = "{ATLAS Collaboration}",
    title          = "{Measurement of vector boson production cross sections and their ratios using \(pp\) collisions at \(\sqrt{s}=13.6\,\text{TeV}\) with the ATLAS detector}",
    journal        = "Phys. Lett. B",
    volume         = "854",
    year           = "2024",
    pages          = "138725",
    doi            = "10.1016/j.physletb.2024.138725",
    reportNumber   = "CERN-EP-2024-069",
    eprint         = "2403.12902",
    archivePrefix  = "arXiv",
    primaryClass   = "hep-ex",
}

@Booklet{ATL-SOFT-PUB-2021-001,
    author         = "{ATLAS Collaboration}",
    title          = "{The ATLAS Collaboration Software and Firmware}",
    howpublished   = "{ATL-SOFT-PUB-2021-001}",
    url            = "https://cds.cern.ch/record/2767187",
    year           = "2021",
}

@Booklet{ATL-SOFT-PUB-2026-001,
    author         = "{ATLAS Collaboration}",
    title          = "{ATLAS Computing Acknowledgements}",
    howpublished   = "{ATL-SOFT-PUB-2026-001}",
    url            = "https://cds.cern.ch/record/2952666",
    year           = "2026",
}

@Report{ATLAS-TDR-19,
    author         = "{ATLAS Collaboration}",
    title          = "{ATLAS Insertable B-Layer: Technical Design Report}",
    type           = "ATLAS-TDR-19; CERN-LHCC-2010-013",
    year           = "2010",
    url            = "https://cds.cern.ch/record/1291633",
    related        = "ATLAS-TDR-19-addm",
    relatedstring  = "Addendum:",
}

@Article{CMS-EWK-10-010,
    author         = "{CMS Collaboration}",
    title          = "{Measurement of the rapidity and transverse momentum distributions of \(Z\) bosons in \(pp\) collisions at \(\sqrt{(s)} = 7\,\text{TeV}\)}",
    journal        = "Phys. Rev. D",
    volume         = "85",
    year           = "2012",
    pages          = "032002",
    doi            = "10.1103/PhysRevD.85.032002",
    reportNumber   = "CERN-PH-EP-2011-169",
    eprint         = "1110.4973",
    archivePrefix  = "arXiv",
    primaryClass   = "hep-ex",
}

@Article{CMS-SMP-13-003,
    author         = "{CMS Collaboration}",
    title          = "{Measurement of the differential and double-differential Drell--Yan cross sections in proton--proton collisions at \(\sqrt{s} = 7\,\text{TeV}\)}",
    journal        = "JHEP",
    volume         = "12",
    year           = "2013",
    pages          = "030",
    doi            = "10.1007/JHEP12(2013)030",
    reportNumber   = "CERN-PH-EP-2013-168",
    eprint         = "1310.7291",
    archivePrefix  = "arXiv",
    primaryClass   = "hep-ex",
}

@Article{CMS-SMP-13-013,
    author         = "{CMS Collaboration}",
    title          = "{Measurement of the \(Z\) boson differential cross section in transverse momentum and rapidity in proton--proton collisions at \(8\,\text{TeV}\)}",
    journal        = "Phys. Lett. B",
    volume         = "749",
    year           = "2015",
    pages          = "187",
    doi            = "10.1016/j.physletb.2015.07.065",
    reportNumber   = "CERN-PH-EP-2015-059",
    eprint         = "1504.03511",
    archivePrefix  = "arXiv",
    primaryClass   = "hep-ex",
}

@Article{CMS-SMP-14-003,
    author         = "{CMS Collaboration}",
    title          = "{Measurements of differential and double-differential Drell--Yan cross sections in proton--proton collisions at \(\sqrt{s} = 8\,\text{TeV}\)}",
    journal        = "Eur. Phys. J. C",
    volume         = "75",
    year           = "2015",
    pages          = "147",
    doi            = "10.1140/epjc/s10052-015-3364-2",
    reportNumber   = "CERN-PH-EP-2014-289",
    eprint         = "1412.1115",
    archivePrefix  = "arXiv",
    primaryClass   = "hep-ex",
}

@Article{CMS-SMP-17-001,
    author         = "{CMS Collaboration}",
    title          = "{Measurement of the differential Drell--Yan cross section in proton--proton collisions at \(\sqrt{s} = 13\,\text{TeV}\)}",
    journal        = "JHEP",
    volume         = "12",
    year           = "2019",
    pages          = "059",
    doi            = "10.1007/JHEP12(2019)059",
    reportNumber   = "CERN-EP-2018-320",
    eprint         = "1812.10529",
    archivePrefix  = "arXiv",
    primaryClass   = "hep-ex",
}

@Article{CMS-SMP-17-010,
    author         = "{CMS Collaboration}",
    title          = "{Measurements of differential \(Z\) boson production cross sections in proton--proton collisions at \(\sqrt{s} = 13\,\text{TeV}\)}",
    journal        = "JHEP",
    volume         = "12",
    year           = "2019",
    pages          = "061",
    doi            = "10.1007/JHEP12(2019)061",
    reportNumber   = "CERN-EP-2019-175",
    eprint         = "1909.04133",
    archivePrefix  = "arXiv",
    primaryClass   = "hep-ex",
}

@Article{CMS-SMP-20-003,
    author         = "{CMS Collaboration}",
    title          = "{Measurement of the mass dependence of the transverse momentum of lepton pairs in Drell--Yan production in proton--proton collisions at \(\sqrt{s} = 13\,\text{TeV}\)}",
    journal        = "Eur. Phys. J. C",
    volume         = "83",
    year           = "2023",
    pages          = "628",
    doi            = "10.1140/epjc/s10052-023-11631-7",
    reportNumber   = "CERN-EP-2022-053",
    eprint         = "2205.04897",
    archivePrefix  = "arXiv",
    primaryClass   = "hep-ex",
}

@Article{CMS-SMP-20-004,
    author         = "{CMS Collaboration}",
    title          = "{Measurement of the inclusive cross sections for \(W\) and \(Z\) boson production in proton--proton collisions at \(\sqrt{s} = 5.02\) and \(13\,\text{TeV}\)}",
    journal        = "JHEP",
    volume         = "04",
    year           = "2024",
    pages          = "162",
    doi            = "10.1007/JHEP04(2025)162",
    reportNumber   = "CERN-EP-2024-134",
    eprint         = "2408.03744",
    archivePrefix  = "arXiv",
    primaryClass   = "hep-ex",
}

@Article{CMS-SMP-22-010,
    author         = "{CMS Collaboration}",
    title          = "{Measurement of the Drell--Yan forward-backward asymmetry and of the effective leptonic weak mixing angle in proton--proton collisions at \(\sqrt{s} = 13\,\text{TeV}\)}",
    journal        = "Phys. Lett. B",
    volume         = "866",
    year           = "2024",
    pages          = "139526",
    doi            = "10.1016/j.physletb.2025.139526",
    reportNumber   = "CERN-EP-2024-208",
    eprint         = "2408.07622",
    archivePrefix  = "arXiv",
    primaryClass   = "hep-ex",
}

@Article{CMS-SMP-22-017,
    author         = "{CMS Collaboration}",
    title          = "{Measurements of the inclusive \(W\) and \(Z\) boson production cross sections and their ratios in proton--proton collisions at \(\sqrt{s} = 13.6\,\text{TeV}\)}",
    journal        = "JHEP",
    volume         = "01",
    year           = "2025",
    pages          = "047",
    doi            = "10.1007/JHEP01(2026)047",
    reportNumber   = "CERN-EP-2025-013",
    eprint         = "2503.09742",
    archivePrefix  = "arXiv",
    primaryClass   = "hep-ex",
}

@Article{CMS-SMP-23-002,
    author         = "{CMS Collaboration}",
    title          = "{High-precision measurement of the \(W\) boson mass with the CMS experiment}",
    journal        = "Nature",
    volume         = "652",
    year           = "2024",
    pages          = "321--327",
    doi            = "10.1038/s41586-026-10168-5",
    reportNumber   = "CERN-EP-2024-308",
    eprint         = "2412.13872",
    archivePrefix  = "arXiv",
    primaryClass   = "hep-ex",
}

@Booklet{ATL-PHYS-PUB-2012-003,
    author         = "{ATLAS Collaboration}",
    title          = "{Summary of ATLAS Pythia 8 tunes}",
    howpublished   = "{ATL-PHYS-PUB-2012-003}",
    url            = "https://cds.cern.ch/record/1474107",
    year           = "2012",
}

@Booklet{ATL-PHYS-PUB-2014-021,
    author         = "{ATLAS Collaboration}",
    title          = "{ATLAS Pythia~8 tunes to \(7\,\text{TeV}\) data}",
    howpublished   = "{ATL-PHYS-PUB-2014-021}",
    url            = "https://cds.cern.ch/record/1966419",
    year           = "2014",
}

@Booklet{ATL-PHYS-PUB-2015-026,
    author         = "{ATLAS Collaboration}",
    title          = "{Vertex Reconstruction Performance of the ATLAS Detector at \(\sqrt{s} = 13\,\text{TeV}\)}",
    howpublished   = "{ATL-PHYS-PUB-2015-026}",
    url            = "https://cds.cern.ch/record/2037717",
    year           = "2015",
}

@Booklet{ATL-PHYS-PUB-2017-006,
    author         = "{ATLAS Collaboration}",
    title          = "{ATLAS simulation of boson plus jets processes in Run~2}",
    howpublished   = "{ATL-PHYS-PUB-2017-006}",
    url            = "https://cds.cern.ch/record/2261937",
    year           = "2017",
}

@Booklet{ATL-PHYS-PUB-2018-017,
    author         = "{ATLAS Collaboration}",
    title          = "{Determination of the parton distribution functions of the proton from ATLAS measurements of differential \(W\) and \(Z/\gamma^*\) boson and \(t\bar{t}\) cross sections}",
    howpublished   = "{ATL-PHYS-PUB-2018-017}",
    url            = "https://cds.cern.ch/record/2633819",
    year           = "2018",
}
\clearpage
 
\begin{flushleft}
\hypersetup{urlcolor=black}
{\Large The ATLAS Collaboration}

\bigskip

\AtlasOrcid[0000-0002-6665-4934]{G.~Aad}$^\textrm{\scriptsize 102}$,
\AtlasOrcid[0000-0001-7616-1554]{E.~Aakvaag}$^\textrm{\scriptsize 18}$,
\AtlasOrcid[0000-0002-5888-2734]{B.~Abbott}$^\textrm{\scriptsize 121}$,
\AtlasOrcid[0000-0002-0287-5869]{S.~Abdelhameed}$^\textrm{\scriptsize 83b}$,
\AtlasOrcid[0000-0002-1002-1652]{K.~Abeling}$^\textrm{\scriptsize 54}$,
\AtlasOrcid[0000-0001-5763-2760]{N.J.~Abicht}$^\textrm{\scriptsize 48}$,
\AtlasOrcid[0000-0002-8496-9294]{S.H.~Abidi}$^\textrm{\scriptsize 30}$,
\AtlasOrcid[0009-0003-6578-220X]{M.~Aboelela}$^\textrm{\scriptsize 44}$,
\AtlasOrcid[0000-0002-9987-2292]{A.~Aboulhorma}$^\textrm{\scriptsize 36e}$,
\AtlasOrcid[0000-0001-5329-6640]{H.~Abramowicz}$^\textrm{\scriptsize 154}$
% ...
\bigskip
\\

% ...
$^{18}$Department for Physics and Technology, University of Bergen, Bergen; Norway.\\
% ...
$^{30}$Physics Department, Brookhaven National Laboratory, Upton NY; United States of America.\\
% ...
$^{36}$$^{(a)}$Facult\'e des Sciences Ain Chock, Universit\'e Hassan II de Casablanca;$^{(b)}$Facult\'{e} des Sciences, Universit\'{e} Ibn-Tofail, K\'{e}nitra;$^{(c)}$Facult\'e des Sciences Semlalia, Universit\'e Cadi Ayyad, LPHEA-Marrakech;$^{(d)}$LPMR, Facult\'e des Sciences, Universit\'e Mohamed Premier, Oujda;$^{(e)}$Facult\'e des sciences, Universit\'e Mohammed V, Rabat;$^{(f)}$Institute of Applied Physics, Mohammed VI Polytechnic University, Ben Guerir; Morocco.\\
% ...
$^{44}$Physics Department, Southern Methodist University, Dallas TX; United States of America.\\
% ...
$^{48}$Fakult\"{a}t Physik, Technische Universit{\"a}t Dortmund, Dortmund; Germany.\\
% ...
$^{54}$II. Physikalisches Institut, Georg-August-Universit\"{a}t G\"ottingen, G\"ottingen; Germany.\\
% ...
$^{83}$$^{(a)}$Khalifa University of Science and Technology, Abu Dhabi;$^{(b)}$New York University Abu Dhabi, Abu Dhabi;$^{(c)}$United Arab Emirates University, Al Ain;$^{(d)}$University of Sharjah, Sharjah; United Arab Emirates.\\
% ...
$^{102}$CPPM, Aix-Marseille Universit\'e, CNRS/IN2P3, Marseille; France.\\
% ...
$^{121}$Homer L. Dodge Department of Physics and Astronomy, University of Oklahoma, Norman OK; United States of America.\\
% ...
$^{154}$Raymond and Beverly Sackler School of Physics and Astronomy, Tel Aviv University, Tel Aviv; Israel.\\
% ...
$^{a}$ Also at Affiliated with an institute formerly covered by a cooperation agreement with CERN.\\
$^{b}$ Also at An-Najah National University, Nablus; Palestine.\\
$^{c}$ Also at Borough of Manhattan Community College, City University of New York, New York NY; United States of America.\\
$^{d}$ Also at Center for Interdisciplinary Research and Innovation (CIRI-AUTH), Thessaloniki; Greece.\\
$^{e}$ Also at Centre of Physics of the Universities of Minho and Porto (CF-UM-UP); Portugal.\\
$^{f}$ Also at CERN, Geneva; Switzerland.\\
% ...

\end{flushleft}


%

%
%

%

%
%
%
%

\end{document}